\documentclass[aps,prl,twocolumn,superscriptaddress,footinbib,notitlepage,longbibliography,amsmath,amssymb,floatfix]{revtex4-2}
\usepackage{times}
\usepackage{bm,graphicx,booktabs,mathtools,amsthm,multirow}
\usepackage{xcolor}
\usepackage[colorlinks=true,linkcolor=blue!45!black,citecolor=blue!45!black,urlcolor=blue!45!black]{hyperref}
\usepackage[expansion=false]{microtype}
\usepackage{array}[=2016-10-06]
\usepackage{enumitem}
\setlist{leftmargin=*}
\graphicspath{{Figures/}}
 
\newcommand{\Trans}{\operatorname{Trans}}
\newcommand{\Auto}{\operatorname{Auto}}

\newcommand{\Lq}[1]{\mathrm{Lq}_{#1}}
\newcommand{\ket}[1]{\lvert #1\rangle}

\makeatletter
\newcounter{headingbookmark}
\newcommand{\@headingmark}[2]{\stepcounter{headingbookmark}\pdfbookmark[#1]{#2}{heading.\theheadingbookmark}}
\newcommand{\majorheading}[1]{\par\addvspace{2.2ex}\@headingmark{1}{#1}\noindent{\large\bfseries #1\par}\nobreak\vspace{0.6ex}\@afterheading}
\makeatother

\begin{document}
\renewcommand{\figurename}{Fig.}
\renewcommand{\tablename}{Tab.}

\title{Demonstration of low-overhead logical operations on a bivariate bicycle code}

\newcommand{\affZJU}{\affiliation{School of Physics, ZJU-Hangzhou Global Scientific and Technological Innovation Center, \\and Zhejiang Key Laboratory of Micro-nano Quantum Chips and Quantum Control, Zhejiang University, Hangzhou, China}}
\newcommand{\affSQZ}{\affiliation{Shanghai Qi Zhi Institute, Shanghai 200232, China}}
\newcommand{\affIIIS}{\affiliation{Center for Quantum Information, IIIS, Tsinghua University, Beijing 100084, China}}
\newcommand{\affHFNL}{\affiliation{Hefei National Laboratory, Hefei 230088, China}}
\newcommand{\affTHUAI}{\affiliation{College of Artificial Intelligence, Tsinghua University, Beijing 100084, China}}

\affZJU
\affSQZ
\affIIIS
\affHFNL
\affTHUAI

\author{Gongyu Liu}\thanks{These authors contributed equally to this work.}\affZJU\affHFNL
\author{Zhide Lu}\thanks{These authors contributed equally to this work.}\affSQZ\affIIIS
\author{Yiren Zou}\affZJU\affHFNL
\author{Zitian Zhu}\affZJU\affHFNL
\author{Zhengyi Cui}\affZJU\affHFNL
\author{Yaozu Wu}\affZJU\affHFNL
\author{Fanhao Shen}\affZJU\affHFNL
\author{Yanzhe Wang}\affZJU\affHFNL
\author{Jinfeng Deng}\affZJU\affHFNL
\author{Aosai Zhang}\affZJU\affHFNL
\author{Ning Wang}\affZJU\affHFNL
\author{Zehang Bao}\affZJU\affHFNL
\author{Jiarun Zhong}\affZJU\affHFNL
\author{Jia-Nan Yang}\affZJU\affHFNL
\author{Yihang Han}\affZJU\affHFNL
\author{Han Wang}\affZJU\affHFNL
\author{Jiayuan Shen}\affZJU\affHFNL
\author{Yiyang He}\affZJU\affHFNL
\author{Jiahua Huang}\affZJU\affHFNL
\author{Xinrong Zhang}\affZJU\affHFNL
\author{Sailang Zhou}\affZJU\affHFNL
\author{Hongyu Zhu}\affZJU\affHFNL
\author{Hanlin Wang}\affZJU\affHFNL
\author{Yangshuo Liu}\affZJU\affHFNL
\author{Jingfan Chen}\affZJU\affHFNL
\author{Zixuan Song}\affZJU\affHFNL
\author{Hang Dong}\affZJU\affHFNL
\author{Weikang Li}\affIIIS\affHFNL
\author{Zheng-Zhi Sun}\affIIIS\affHFNL
\author{Yixuan Ma}\affIIIS\affHFNL
\author{Si Jiang}\affIIIS\affHFNL
\author{Qi Ye}\affIIIS\affHFNL
\author{Hanyu Yan}\affTHUAI\affHFNL
\author{Yinghao Ma}\affIIIS\affHFNL
\author{Shuangyue Geng}\affIIIS\affHFNL
\author{Dong Yuan}\affIIIS

\author{Pengfei Zhang}\affZJU\affHFNL
\author{Hekang Li}\affZJU\affHFNL
\author{Chao Song}\affZJU\affHFNL
\author{Dong-Ling Deng}\email{dldeng@tsinghua.edu.cn}\affIIIS\affSQZ\affHFNL
\author{H. Wang}\email{hhwang@zju.edu.cn}\affZJU\affHFNL
\author{Qiujiang Guo}\email{qguo@zju.edu.cn}\affZJU\affHFNL

\begin{abstract}\noindent
\bfseries\boldmath
High-rate quantum low-density parity-check codes encode many logical qubits in a single block, offering a route to fault-tolerant quantum computation with lower overhead than that for surface codes. Bivariate bicycle codes, a leading family of such codes, have been demonstrated as quantum memories, but logical operations on their encoded qubits have yet to be reported. 
Here we use a 36-qubit superconducting quantum processor to demonstrate three families of logical gates on a distance-4 bivariate bicycle code encoding four logical qubits.
In particular, we implement six distinct transversal logical Clifford operations.
We also demonstrate shift automorphisms and the fold-Hadamard logical gate by permuting data qubits through the check qubits. 
We achieve a memory error rate of 5.83\% per logical qubit per cycle.
Using logical randomized benchmarking, we find that transversal Clifford gates introduce an additional error of 1.17\% per logical qubit per gate.
The shift automorphisms and fold-Hadamard logical gate yield an average effective error rate of 6.69\% per logical qubit per gate. 
We further prepare logical Greenberger--Horne--Zeilinger and Bell states and certify their entanglement. Our results extend bivariate bicycle codes from quantum memories to logical processing on a long-range-coupled superconducting processor, paving the way toward low-overhead fault-tolerant quantum computation.
\end{abstract}

\maketitle
 
\noindent
Quantum computers promise to solve certain problems believed to be intractable for classical computers~\cite{Shor1997PolynomialTime}.
However, solving many problems of practical significance is expected to require billions of reliable quantum operations~\cite{Beverland2022Practical,Gidney2025How}, demanding error rates orders of magnitude lower than those achievable with current physical hardware~\cite{Preskill2018Quantum}.
Quantum error correction (QEC) bridges this performance gap by encoding logical information across multiple physical qubits and performing non-destructive parity checks to detect and correct errors without disturbing the protected state~\cite{Shor1995Scheme,Gottesman1997Stabilizer,Terhal2015Quantum}.
Repeated QEC and logical operations have been demonstrated with superconducting circuits~\cite{Krinner2022Realizing,GoogleQuantumAI2023Suppressing,GoogleQuantumAIandCollaborators2025Quantum,He2025Experimental,Lacroix2025Scaling,Wang2025Demonstration,Wang2026Superconducting,Lin2026Surface,Hofele2026Teleportation}, trapped ions~\cite{Dasu2026Computing,Berthusen2026Experimental,Tham2026Breakeven,Lavasani2026Quantum}, and neutral atoms~\cite{Bluvstein2024Logical,SalesRodriguez2025Experimental,Bluvstein2026Faulttolerant}, achieving below-threshold suppression of logical errors with increasing code distance in both the surface code~\cite{GoogleQuantumAIandCollaborators2025Quantum} and the color code~\cite{Lavasani2026Quantum}.
Most of these experiments encode a single logical qubit per code block.
Constrained by two-dimensional geometric locality~\cite{Bravyi2010Tradeoffs}, the planar surface code has a low encoding rate, with the number of physical qubits per logical qubit scaling quadratically with the code distance~\cite{Fowler2012Surface}, making large-scale fault-tolerant quantum computing prohibitively resource-intensive.

High-rate quantum low-density parity-check (qLDPC) codes~\cite{Breuckmann2021Quantum,Zhou2025Opportunities} encode many logical qubits into a single code block with parity checks of bounded weight.
Among them, bivariate bicycle (BB) codes~\cite{Bravyi2024Highthreshold,Liang2025Planar,Liang2025Generalized} typically combine weight-$6$ checks and a high circuit-level error threshold with roughly an order-of-magnitude lower physical-qubit overhead than the surface code, and support modular fault-tolerant architectures~\cite{Yoder2025Tour}.
Small BB codes have recently been demonstrated as logical memories on both a superconducting processor~\cite{Wang2025Demonstration} and a trapped-ion device~\cite{Tham2026Breakeven}.
Moving beyond a logical memory requires executing operations on the encoded logical qubits.
Several native logical operations act on the code block as a whole: transversal gates apply the same single-qubit gate to every data qubit~\cite{Liang2026Selfdual}, code automorphisms permute the data qubits~\cite{Bravyi2024Highthreshold,Yoder2025Tour}, and fold-transversal gates combine physical gates with an involution permutation of the data qubits~\cite{Breuckmann2024Fold,Eberhardt2024Logical}.
To address individual logical qubits, qLDPC surgery performs logical measurements using additional ancilla systems~\cite{Cohen2022Lowoverhead,Cross2024Improved,Swaroop2024Universal,Ide2025Faulttolerant,He2025Extractors,Williamson2026Lowoverhead,Cowtan2026Parallel,Gu2026QGPU,Zhou2026Parallel,Bhardwaj2026Highrate,Zheng2026Logical,Maskara2026Efficient,Lu2026Modular}. 
Yet logical operations within a BB code block remain to be experimentally demonstrated.

\begin{figure*}[t]
\centering\includegraphics[width=\textwidth]{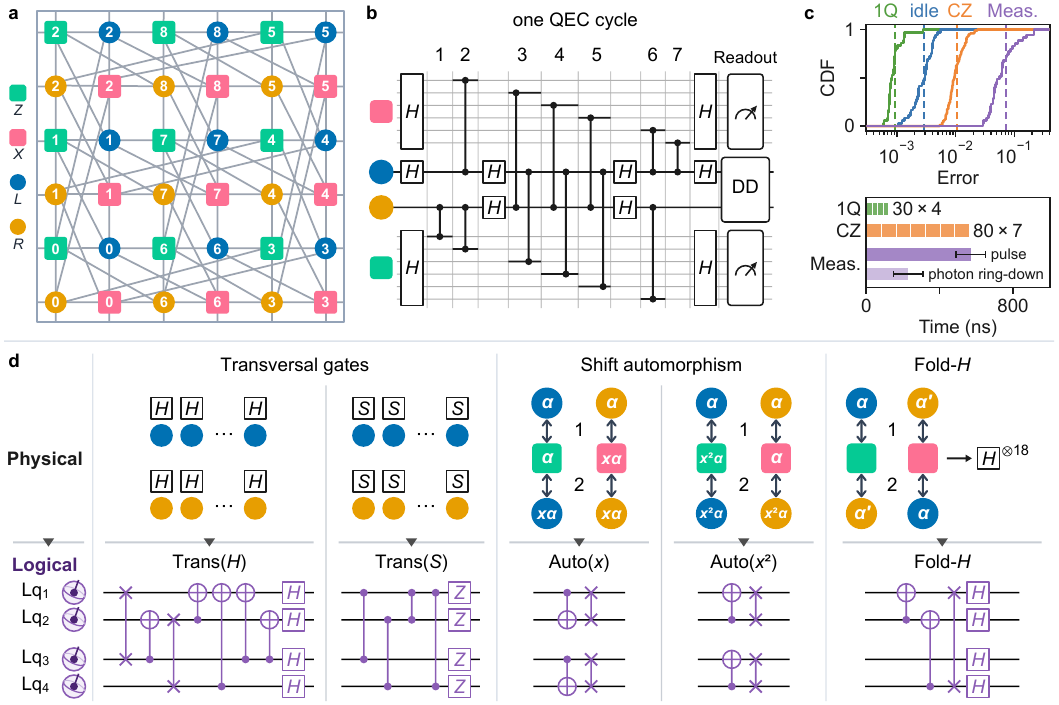}
\caption{
\textbf{\boldmath Implementation of the $[[18,4,4]]$ BB code and its logical operations.}
\textbf{a},~Tanner graph of the $[[18,4,4]]$ BB code.
The code comprises $18$ data qubits (circles) categorized into $L$-type (blue) and $R$-type (orange), and $18$ check qubits (squares) for the $X$-type (red) and $Z$-type (green) check measurements. Data qubits and check qubits are connected by nearest-neighbor couplers and long-range couplers (gray lines).
\textbf{b},~Local circuit diagram for syndrome extraction involving one $L$-type and one $R$-type data qubit. One QEC cycle relies on seven layers of parallel CZ gates to simultaneously extract $X$-type and $Z$-type stabilizer checks,
and concludes with the measurement of the $X$-type and $Z$-type check qubits while the data qubits undergo dynamical decoupling (DD).
\textbf{c},~Top: Cumulative distributions of error probabilities for parallel single-qubit gates, idling, parallel CZ gates, and readout errors in simultaneous three-state measurements; dashed vertical lines denote the mean values.
Bottom: Operation times for quantum operations within a single QEC cycle. The total cycle duration is $1{,}480$~ns, comprising four $30$-ns single-qubit gate layers, seven $80$-ns CZ gate layers, and an $800$-ns check-qubit measurement layer (including readout pulse and photon ring-down times).
For the measurement layer, error bars denote one standard deviation across the $17$ measured check qubits.
\textbf{d},~Implementation of three types of logical operations (Methods). Transversal logical gates apply the identical single-qubit Clifford gate (illustrated for $H$ and $S$) to all data qubits.
Shift automorphisms $\Auto(x)$ and $\Auto(x^2)$ map every data qubit labeled by $\alpha$ to $x\alpha$ and $x^2\alpha$, respectively, via two layers of SWAP gates through the check qubits.
The fold-Hadamard (fold-$H$) gate exchanges six pairs of $L$ and $R$ data qubits, labeled by $\alpha$ and $\alpha'$, via two layers of SWAP gates through the check qubits, followed by transversal Hadamard gates.  
Bottom: Equivalent logical circuits on the four encoded logical qubits, labeled by $\Lq{1}$--$\Lq{4}$.
}
\label{fig:overview}
\end{figure*}

\begin{figure*}[t]
\centering\includegraphics[width=\textwidth]{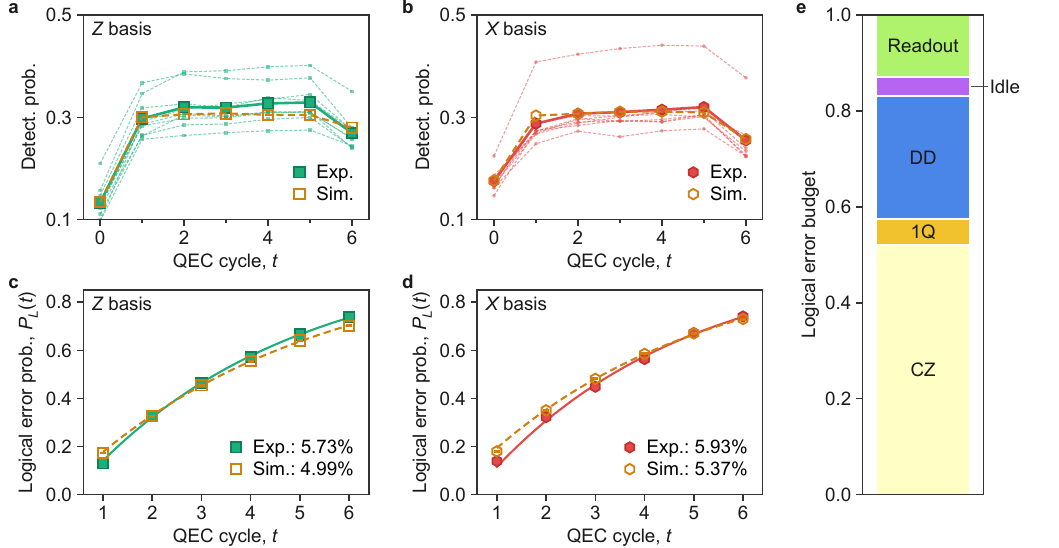}
\caption{
\textbf{Performance of the BB code as a logical memory.}
\textbf{a},\textbf{b}, Error detection probability versus QEC cycle $t$ for the logical $Z$-basis (\textbf{a}) and logical $X$-basis (\textbf{b}) in six-cycle memory experiments. Thin dashed lines represent individual $Z$-type (\textbf{a}) and $X$-type (\textbf{b}) stabilizer checks, thick solid lines with filled symbols denote their averages, and thick dashed lines with open symbols represent circuit-level Pauli noise simulations.
\textbf{c},\textbf{d}, Logical error probability $P_L(t)$, defined as the probability that at least one of the four logical qubits is flipped, versus the number of executed QEC cycles $t$ for logical $Z$-basis (\textbf{c}) and $X$-basis (\textbf{d}) state preservation. Filled symbols, experiment; open symbols, simulation. Each data point is obtained from at least $40{,}000$ experimental or simulated shots. Error bars denote one standard error and are smaller than the symbol size. Solid curves are fits to the experimental data from $t=2$ to $t=6$, yielding logical error rates per logical qubit per cycle of $5.73\%$ in \textbf{c} and $5.93\%$ in \textbf{d}; dashed curves are fits to the simulation data ($4.99\%$ and $5.37\%$, respectively).
\textbf{e}, Logical error budget averaged over the $Z$ and $X$ bases from Pauli simulations. CZ, parallel CZ gate errors; 1Q, parallel single-qubit gates; DD, dynamical decoupling; Idle, non-DD idle gates; Readout, measurement errors.
}
\label{fig:memory}
\end{figure*}

\begin{figure*}[t]
\centering\includegraphics[width=\textwidth]{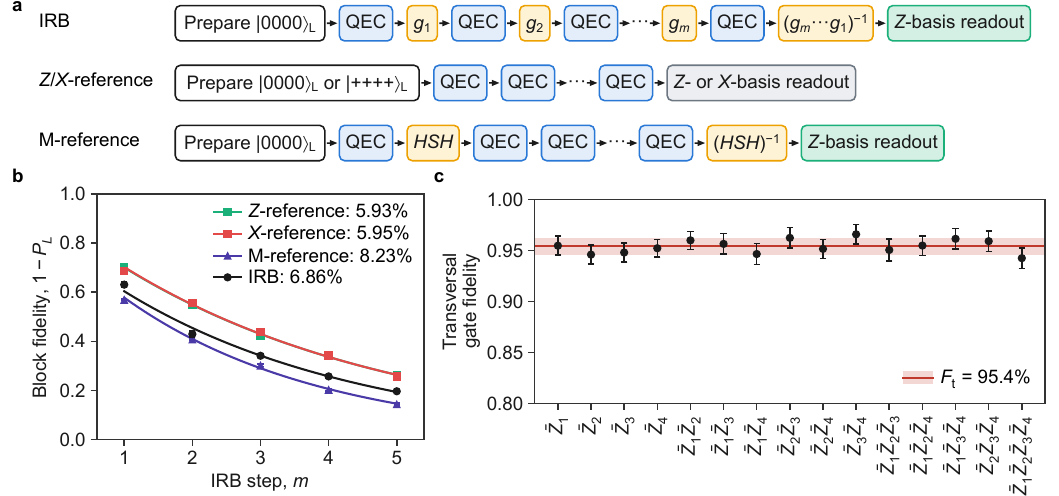}
\caption{
\textbf{Logical randomized benchmarking of transversal gates.}
\textbf{a},~Experimental sequences. Interleaved randomized benchmarking (IRB): after preparing the initial logical state $\ket{0000}_{\rm L}$ and running one QEC cycle, each of the $m$ subsequent steps applies a logical gate $g_k$ ($k=1,\ldots,m$), drawn uniformly from the $24$ transversal single-qubit Clifford gates, followed by a QEC cycle; a recovery gate $(g_m\cdots g_1)^{-1}$ and a $Z$-basis readout of all data qubits complete the sequence.
$Z$/$X$-reference: repeated QEC cycles are performed on the initial logical states $\ket{0000}_{\rm L}$ or $\ket{{+}{+}{+}{+}}_{\rm L}$, followed by a $Z$- or $X$-basis readout, respectively.
M-reference: after preparing $\ket{0000}_{\rm L}$ and running one QEC cycle, repeated QEC cycles are executed between $\Trans(HSH)$ and its inverse, followed by a $Z$-basis readout; during these QEC cycles, each logical $Z$-parity operator $\bar{Z}^{(J)}$ is mapped to and stored in its mixed-type image $\bar{M}^{(J)}$.
These three experiments serve as references for IRB.
\textbf{b},~Measured block fidelity $1-P_{L}$ (symbols) and exponential fits (solid lines) versus the IRB step $m$ for IRB (black, averaged over $20$ random Clifford sequences) and for the $Z$-reference (green), $X$-reference (red), and M-reference (purple).
The fitted logical error rates per logical qubit per cycle are shown in the legend. Error bars denote one standard error (across the $20$ sequences for IRB and across experimental shots for the reference experiments) and are smaller than or comparable to the symbol size.
\textbf{c},~Transversal gate fidelity $f_J/f_J^{\rm ref}$ for the $15$ logical $Z$-parity operators $\bar{Z}^{(J)}=\prod_{i\in J}\bar{Z}_i$, where $J$ runs over the nonempty subsets of $\{1,2,3,4\}$. 
Error bars are propagated from the fit uncertainties. Red line: average over the $15$ parities, $F_{\rm t}=95.4\%$; shaded band: its bootstrap standard error ($\pm0.8\%$).
}
\label{fig:transversal}
\end{figure*}

\begin{figure*}[t]
\centering\includegraphics[width=\textwidth]{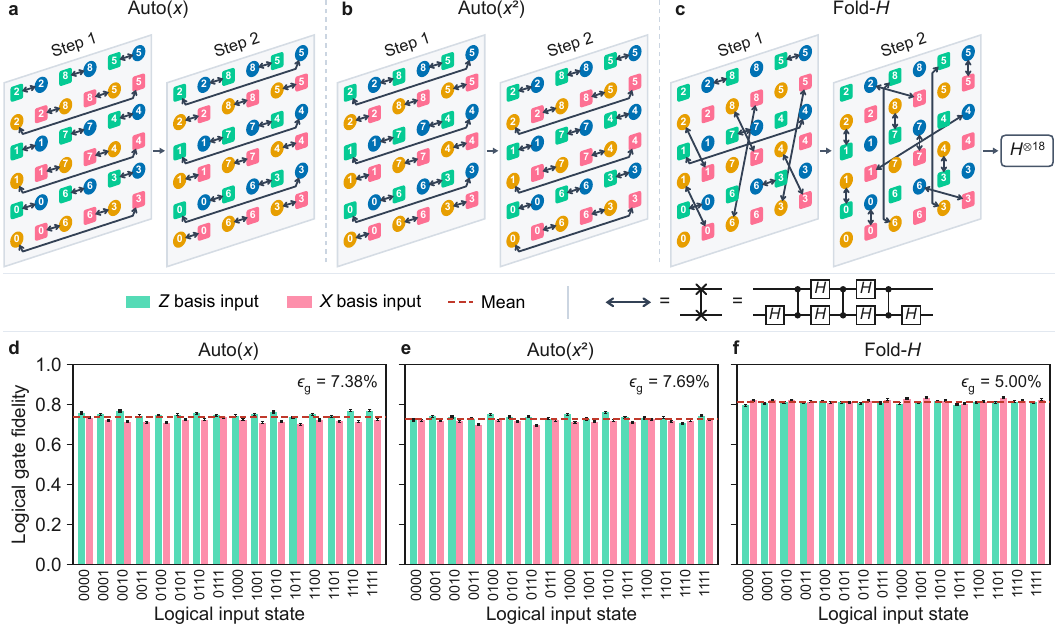}
\caption{
\textbf{\protect\boldmath Benchmarking of shift-automorphism and fold-$H$ logical gates.}
\textbf{a},\textbf{b},~Circuits for implementing shift-automorphism logical gates via a length-$2$ walk. Each step simultaneously swaps all data qubits with all check qubits based on a specific rule.
\textbf{a} and \textbf{b} correspond to shift automorphisms $\Auto(x)$ and $\Auto(x^2)$, respectively. Each double-headed arrow connecting a check qubit and a data qubit represents a SWAP gate, decomposed into three CZ gates interleaved with Hadamard gates. Qubit labels and colors are as in Fig.~\ref{fig:overview}\textbf{a}.
\textbf{c},~Circuit for implementing the fold-$H$ logical gate via a length-$2$ walk, with $12$ parallel SWAP gates per step exchanging six pairs of $L$- and $R$-type data qubits through intermediate check qubits while the remaining six data qubits idle, followed by a transversal Hadamard gate.
\textbf{d}--\textbf{f},~Reference-corrected fidelities $F_{\mu}(\mathbf{s})=p_{\mu}(\mathbf{s})/p_{{\rm ref},\mu}(\mathbf{s})$ ($\mu\in\{Z,X\}$), where $p_{\mu}(\mathbf{s})$ and $p_{{\rm ref},\mu}(\mathbf{s})$ are the probabilities that all four decoded logical outcomes agree with the ideal outputs with and without the gate, respectively, for each of the $16$ logical $Z$-basis (green) and $16$ logical $X$-basis (red) input states, where $0/1$ denotes $\ket{0}_{\rm L}/\ket{1}_{\rm L}$ in the $Z$ basis and $\ket{+}_{\rm L}/\ket{-}_{\rm L}$ in the $X$ basis. 
Results are shown for $\Auto(x)$ (\textbf{d}), $\Auto(x^2)$ (\textbf{e}), and fold-$H$ (\textbf{f}). Error bars denote one standard error propagated from the gate and reference experiments. Dashed red lines denote the effective gate fidelity $F_{\rm g}$ averaged over all $32$ logical input states; the corresponding effective logical error per logical qubit, $\epsilon_{\rm g}=1-F_{\rm g}^{1/4}$, is indicated in each panel.
}
\label{fig:autofold}
\end{figure*}

\begin{figure}[t]
\centering\includegraphics[width=\columnwidth]{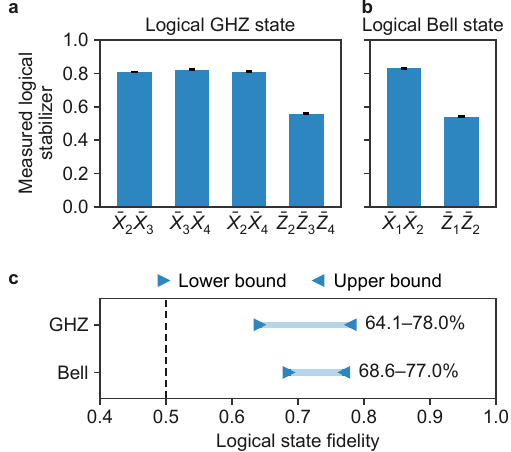}
\caption{
\textbf{\protect\boldmath Benchmarking of logical GHZ and Bell states.}
\textbf{a},\textbf{b},~Decoded logical stabilizer expectation values (blue bars) of the logical GHZ state on $\Lq{2}$--$\Lq{4}$ (\textbf{a}) and the logical Bell state on $\Lq{1}$ and $\Lq{2}$ (\textbf{b}). Error bars denote one standard error.
\textbf{c},~Lower bounds (right-pointing triangles) and upper bounds (left-pointing triangles) on the fidelity of the two logical states. A lower bound exceeding $0.5$ (dashed line) certifies logical entanglement. Error bars denote one standard error propagated from the $X$- and $Z$-basis measurements and are smaller than the symbol size.
}
\label{fig:ghz_bell}
\end{figure}

Here, we experimentally demonstrate logical operations on four logical qubits encoded within an $[[18,4,4]]$ BB code block on a long-range-coupled superconducting processor (Fig.~\ref{fig:overview}\textbf{a}).
The processor comprises $36$ frequency-tunable transmon qubits interconnected by $108$ tunable transmon-based couplers, providing both nearest-neighbor and long-range interactions to meet the degree-six connectivity requirements for implementing the BB code and its logical operations.
We first characterize the code as a logical memory by executing repeated QEC cycles (Fig.~\ref{fig:overview}\textbf{b}) and decoding the resulting error syndromes.
We then implement three distinct families of logical gates (Fig.~\ref{fig:overview}\textbf{d}) on the encoded logical qubits: transversal Clifford gates, shift automorphisms, and the fold-$H$ gate.
Finally, we leverage transversal Hadamard gates to prepare logical Greenberger--Horne--Zeilinger (GHZ) and Bell states.
Our results pave the way toward resource-efficient, fault-tolerant logical operations in qLDPC codes on superconducting quantum processors with long-range connectivity.

\vspace{.2cm}
\noindent\textbf{\large{}Experimental framework} \\
\noindent
BB codes are Calderbank--Shor--Steane (CSS) codes with translation symmetry, where physical qubits sit on a periodic two-dimensional grid, and all checks of one type are shifted copies of a single check~\cite{Bravyi2024Highthreshold}.
Here we focus on the $[[18,4,4]]$ BB code, which encodes four logical qubits (labeled as $\Lq{1}$--$\Lq{4}$, see Methods) in $18$ data qubits with a code distance of four and a circuit distance of three.
The data qubits are partitioned into two nine-qubit groups, labeled $L$ and $R$, with errors detected through nine $X$-type and nine $Z$-type stabilizer checks.
Each check acts on six data qubits; when the Tanner graph is embedded on a torus, four of these six connections are nearest-neighbor and two are long-range (Fig.~\ref{fig:overview}\textbf{a}).
Each $X$-type check shares its six-qubit support with a corresponding $Z$-type check, making the code self-dual and providing the foundation for the transversal Clifford gates.

To implement the $[[18,4,4]]$ BB code and its logical operations, we design and fabricate a flip-chip superconducting quantum processor (Extended Data Fig.~\ref{fig:device}) comprising $144$ transmon elements, with $18$ data qubits and $18$ check qubits interconnected by $108$ tunable couplers of varying lengths, realizing the toric connectivity illustrated in Fig.~\ref{fig:overview}\textbf{a} on a planar chip.
Despite the high connectivity, the qubits exhibit average coherence times $T_1$ of about $52~{\rm\mu}$s and $T_{\phi,\mathrm{CPMG}}$ of about $62~{\rm\mu}$s (Supplementary Fig.~S2\textbf{c},\textbf{d}).
Although only $14$ of the $18$ checks are independent, we retain all $18$ check qubits because the automorphism and fold-$H$ gates also route data qubits through the redundant four check qubits.
Owing to a non-functional coupler between the $X$-type check qubit $q(X;6)$ and the $L$-type data qubit $q(L;8)$, the corresponding stabilizer check is excluded from syndrome extraction. Nevertheless, $q(X;6)$ remains available as an intermediate routing qubit for implementing shift automorphisms.

As shown in Fig.~\ref{fig:overview}\textbf{b}, each QEC cycle lasts $1{,}480$~ns and comprises four $30$-ns layers of single-qubit gates, seven $80$-ns layers of two-qubit CZ gates, and an $800$-ns check-qubit measurement, during which dynamical decoupling pulses are applied to the data qubits. 
Using simultaneous cross-entropy benchmarking, we obtain average physical gate fidelities of $99.94\%$ and $99.16\%$ for single-qubit and CZ gates, respectively. The distributions of physical operation errors and the corresponding pulse durations are summarized in Fig.~\ref{fig:overview}\textbf{c}. 
As our experimental setup lacks fast qubit reset, the check qubits are not reinitialized after readout, and each stabilizer value is thus inferred from the parity of two consecutive readouts~\cite{Wang2025Demonstration}.
To suppress the effect of leakage errors, we perform three-state readout distinguishing $\ket{0}$, $\ket{1}$, and $\ket{2}$, and discard shots in which any qubit is assigned to $\ket{2}$.
We execute repeated QEC cycles on the processor for the logical memory and transversal-gate experiments, and decode the resulting detection events using the relay-belief-propagation (relay-BP) decoder~\cite{Muller2025Improved}, supplemented by an exact decoding fallback. 
For single-cycle experiments, such as the automorphism, fold-$H$, and logical entangled-state experiments, we apply an exact maximum-likelihood decoder. 
Both decoders use a circuit-level noise model that retains correlations between $X$- and $Z$-type syndromes (Methods).

\vspace{.2cm}
\noindent\textbf{\large{}BB code as a four-logical-qubit memory} \\
\noindent
We first benchmark the code as a logical quantum memory by storing four encoded logical qubits over repeated QEC cycles.
At the beginning of each experimental run, every data qubit is randomly initialized in either $\ket{0}$ or $\ket{1}$ ($\ket{+}$ or $\ket{-}$) for logical $Z$-basis ($X$-basis) memory experiments. 
The first QEC cycle then projects the initial product state onto a logical eigenstate.
We subsequently perform up to five additional QEC cycles, followed by a final readout of all data qubits in the preparation basis. 
Together, the check-qubit readouts from each cycle and the final data-qubit readout provide the error syndromes and the four logical outcomes.

Figure~\ref{fig:memory}\textbf{a},\textbf{b} shows the measured error detection probabilities over QEC cycles.
The data points are obtained from more than $40{,}000$ shots that survive leakage rejection.
The average error detection probability is $0.285$ for $Z$-type checks and $0.281$ for $X$-type checks. The lower values in the initial and final cycles arise from boundary effects~\cite{GoogleQuantumAI2021Exponential}.
We perform circuit-level Pauli noise simulations incorporating experimentally measured errors from single-qubit gates, parallel CZ gates, readout, idling, and dynamical decoupling.
These simulations yield average detection probabilities of $0.277$ for $Z$-type checks and $0.282$ for $X$-type checks, closely matching the corresponding experimental values.

To evaluate logical memory performance, we decode the error syndromes with the relay-BP decoder and apply the inferred corrections to the measured logical outcomes in post-processing.
We register a logical error whenever at least one of the four corrected outcomes differs from its prepared value.
Figure~\ref{fig:memory}\textbf{c},\textbf{d} shows the resulting logical error probability $P_{L}$ versus the number of QEC cycles $t$.
We fit the decay model $1-P_{L}\propto(1-\epsilon_{L})^{4t}$ over $t=2$ to $6$ and obtain a logical error rate per logical qubit per cycle of $\epsilon_{L}=(5.73\pm0.07)\%$ for the $Z$ basis and $(5.93\pm0.18)\%$ for the $X$ basis, averaging $(5.83\pm0.09)\%$.
This is lower than the $(8.91\pm0.17)\%$ reported in our previous experiment~\cite{Wang2025Demonstration}.

To quantify the relative contribution of each physical error mechanism, we perform a logical error budget analysis (Methods). 
The results (Fig.~\ref{fig:memory}\textbf{e}) indicate that parallel CZ gate errors ($52.0\%$) and errors during dynamical decoupling ($25.7\%$) are the dominant error sources.
These errors could be substantially reduced in future devices through improved qubit coherence and suppressed parasitic crosstalk.

\vspace{.2cm}
\noindent\textbf{\large{}Transversal logical gates} \\
\noindent
Fault-tolerant quantum computation requires logical operations that prevent error propagation within a code block. Transversal logical operations achieve this by acting independently on each data qubit using a single layer of physical gates.

Because the implemented BB code is self-dual, transversal Clifford gates preserve the code space and realize valid logical operations~\cite{Liang2026Selfdual}.
For instance, applying a Hadamard gate transversally to all data qubits, denoted $\Trans(H)$, exchanges the $X$- and $Z$-type checks and maps the code onto itself; similarly, the transversal phase gate $\Trans(S)$ maps each weight-six $X$-type check onto the negative product of the corresponding $X$- and $Z$-type checks, preserving the code up to a deterministic Pauli-frame update (Methods).
There are $24$ distinct transversal single-qubit Clifford operations $\Trans(U)$, with $U$ generated by $H$, $S$, and the Pauli gates. 
Because the transversal Pauli gates belong to the stabilizer group (up to a global phase) and thus act as the logical identity, these $24$ transversal operations induce six distinct logical operations.
For the implemented BB code, nontrivial transversal operations cannot be decomposed into products of single-qubit logical gates;
for example, $\Trans(H)$ is equivalent to a logical circuit of logical SWAP and CNOT gates followed by logical Hadamard gates (Fig.~\ref{fig:overview}\textbf{d}), enabling a single layer of physical single-qubit gates to entangle all four logical qubits.

We experimentally implement all $24$ transversal single-qubit Clifford operations. 
To characterize their average error, we employ a logical interleaved randomized benchmarking (IRB) protocol (Fig.~\ref{fig:transversal}\textbf{a}).
Each IRB sequence starts with a $\ket{0000}_{\rm L}$ initial state and a subsequent QEC cycle, and then executes $m$ steps ($m=1,\ldots,5$), each consisting of a uniformly sampled transversal single-qubit Clifford operation $g_k$ ($k=1,\ldots,m$) followed by a QEC cycle; a recovery gate $(g_m\cdots g_1)^{-1}$ and a $Z$-basis readout of all data qubits complete the sequence.
We fit the measured expectation values of all $15$ nontrivial logical $Z$-parity operators $\bar{Z}^{(J)}=\prod_{i\in J}\bar{Z}_i$, with $J$ running over the nonempty subsets of $\{1,2,3,4\}$, to the exponential decay model $\langle\bar{Z}^{(J)}\rangle=A_J f_J^m$.
Because the randomly sampled transversal gates uniformly map each $\bar{Z}^{(J)}$ onto a three-element orbit of logical Pauli operators comprising $\bar{Z}^{(J)}$ itself, an $X$-type image $\bar{X}^{(J)}$, and a mixed-type image $\bar{M}^{(J)}$, the fitted decay parameter $f_J$ characterizes the average Pauli fidelity per step over these three operators (Methods). 

To disentangle logical gate errors from QEC-cycle errors, we also perform three reference experiments that store logical information in $\bar{Z}^{(J)}$ ($Z$-reference), $\bar{X}^{(J)}$ ($X$-reference), and $\bar{M}^{(J)}$ (M-reference), respectively (Fig.~\ref{fig:transversal}\textbf{a}).
Averaging the fitted three decay parameters from these reference experiments yields the reference decay parameter $f_J^{\rm ref}$. 
We then define the average transversal gate fidelity as $F_{\rm t}=\frac{1}{15}\sum_J f_J/f_J^{\rm ref}$, which averages over the $45$ logical Pauli operators accessible through fault-tolerant state preparation and transversal gates (Methods).

Figure~\ref{fig:transversal}\textbf{b} shows the block fidelity $1-P_L$ extracted from the IRB and reference experiments.
All four curves exhibit exponential decay with increasing $m$.
Notably, the IRB fidelity decays faster than the $Z$- and $X$-references, but more slowly than the M-reference.
This hierarchy follows directly from the orbit structure of the transversal Clifford gates: $\bar{Z}^{(J)}$ is sensitive only to logical errors with an $X$ component and $\bar{X}^{(J)}$ only to those with a $Z$ component, whereas $\bar{M}^{(J)}$ contains both $X$- and $Z$-type factors and is susceptible to both error types, leading to the fastest decay for the M-reference.
Fitting all $15$ logical parities individually yields reference-corrected decay ratios $f_J/f_J^{\rm ref}$ ranging from $0.943$ to $0.966$ (Fig.~\ref{fig:transversal}\textbf{c}).
Their average gives a transversal gate fidelity of $F_{\rm t}=(95.4\pm0.8)\%$, corresponding to an effective logical error of $1-F_{\rm t}^{1/4}=(1.17\pm0.21)\%$ per logical qubit per transversal gate.
This error rate is substantially lower than the average memory error of $5.83\%$ per logical qubit per cycle, highlighting the efficiency of transversal logical gates.

\vspace{.2cm}
\noindent\textbf{\large\boldmath Automorphism and fold-$H$ gates} \\
\noindent
Beyond transversal gates, BB codes also support logical operations based on data-qubit permutations, including shift automorphisms and the fold-$H$ gate, which entangle the encoded logical qubits (Fig.~\ref{fig:overview}\textbf{d}).
Following the notation of ref.~\cite{Bravyi2024Highthreshold}, we label each $L$- and $R$-type data qubit by its lattice coordinate $\alpha=x^iy^j$ ($i,j=0,1,2$), where $x$ and $y$ represent unit shifts along the two lattice directions. We denote by $\Auto(x)$ the shift automorphism that maps each data qubit at position $\alpha$ to position $x\alpha$ within the same qubit type.
Because all checks of a given type are the shifted copies of a single check, this permutation maps every check onto another check of the same type, preserving the stabilizer group and thereby realizing a logical gate (Fig.~\ref{fig:overview}\textbf{d}). 
As shown in Fig.~\ref{fig:autofold}\textbf{a},\textbf{b}, $\Auto(x)$ and $\Auto(x^2)$ are realized via a length-$2$ walk on the Tanner graph~\cite{Bravyi2024Highthreshold}: a first layer of SWAP gates transfers each data qubit onto a connected check qubit, and a second layer routes it onto its shifted position, with the check qubits serving as intermediate routing sites.
The implemented BB code also supports logical operations involving permutations of subsets of data qubits. In particular, the fold-$H$ gate (Fig.~\ref{fig:autofold}\textbf{c}) swaps six pairs of $L$- and $R$-type data qubits while leaving the remaining six data qubits in place, followed by a transversal Hadamard gate applied to all data qubits. 
Like $\Auto(x)$, fold-$H$ is also realized via a length-$2$ walk, in which each pair is exchanged through the $X$- and $Z$-type check qubits that share a common six-qubit support containing the pair.

We experimentally implement the shift automorphisms $\Auto(x)$ and $\Auto(x^2)$, as well as the fold-$H$ gate. Each SWAP gate in these circuits is further decomposed into three CZ gates interleaved with Hadamard gates.
To estimate the logical fidelities of these logical operations, we prepare each of the $16$ logical $Z$-basis states and $16$ logical $X$-basis states, perform one QEC cycle, apply the logical gate, and measure all data qubits in the preparation basis for $\Auto(x)$ and $\Auto(x^2)$, or in the complementary basis for the fold-$H$ gate.
For each logical basis $\mu\in\{Z,X\}$ and input state $\mathbf{s}$, we measure the probability $p_{\mu}(\mathbf{s})$ that all four decoded logical outcomes agree with the ideal values.
To extract the gate-induced error, we also perform a reference experiment without the logical gate and obtain $p_{{\rm ref},\mu}(\mathbf{s})$ for each input state.
We then compute the reference-corrected fidelity $F_{\mu}(\mathbf{s})=p_{\mu}(\mathbf{s})/p_{{\rm ref},\mu}(\mathbf{s})$ (Fig.~\ref{fig:autofold}\textbf{d}--\textbf{f}), and average it over all $32$ logical basis inputs to obtain the effective gate fidelity $F_{\rm g}$.
The corresponding effective logical error per logical qubit, $\epsilon_{\rm g}=1-F_{\rm g}^{1/4}$, is $(7.38\pm0.03)\%$, $(7.69\pm0.03)\%$, and $(5.00\pm0.02)\%$ for $\Auto(x)$, $\Auto(x^2)$, and the fold-$H$ gate, respectively.
These values average to $6.69\%$, only modestly higher than the logical memory error rate of $\epsilon_{L}=(5.83\pm0.09)\%$ per logical qubit per QEC cycle.

\vspace{.2cm}
\noindent\textbf{\large{}Logical GHZ and Bell states} \\
\noindent
All three demonstrated families of logical gates can generate multi-qubit logical entanglement within the code block (Fig.~\ref{fig:overview}\textbf{d}).
Here we use the transversal Hadamard gate $\Trans(H)$ to prepare a logical GHZ state and a logical Bell state.
Applying $\Trans(H)$ to the initial logical state $\ket{{+}000}_{\rm L}$ generates a three-logical-qubit GHZ state
$(\ket{{+}{+}{+}}_{\rm L}+\ket{{-}{-}{-}}_{\rm L})/\sqrt{2}$ across $\Lq{2}$, $\Lq{3}$, and $\Lq{4}$, while leaving $\Lq{1}$ in the $\ket{+}_{\rm L}$ state.
Similarly, applying $\Trans(H)$ to the initial logical state $\ket{000{+}}_{\rm L}$ generates a logical Bell state $(\ket{00}_{\rm L}+\ket{11}_{\rm L})/\sqrt{2}$ between $\Lq{1}$ and $\Lq{2}$, with $\Lq{3}$ and $\Lq{4}$ left in the product state $\ket{{+}{+}}_{\rm L}$.
The initial logical states $\ket{{+}000}_{\rm L}$ and $\ket{000{+}}_{\rm L}$ are prepared by initializing the data qubits in single-qubit product states together with two physical Bell pairs, followed by one QEC cycle. This preparation procedure is not fault-tolerant (Methods).

We characterize each entangled logical state through its $X$-type and $Z$-type logical stabilizers.
For the GHZ state, these nontrivial $X$- and $Z$-type stabilizers are $\bar{X}_2\bar{X}_3$, $\bar{X}_3\bar{X}_4$, $\bar{X}_2\bar{X}_4$, and $\bar{Z}_2\bar{Z}_3\bar{Z}_4$; for the Bell state, they are $\bar{X}_1\bar{X}_2$ and $\bar{Z}_1\bar{Z}_2$.
We quantify each prepared state via its state fidelity $F=\langle\psi\vert\rho\vert\psi\rangle$, where $\ket{\psi}$ is the ideal logical GHZ or Bell state, and $\rho$ is the decoded reduced density matrix of the entangled logical qubits.
Measuring $F$ directly would require stabilizers containing logical $\bar{Y}$ operators, which are inaccessible with our current experimental protocol.
Instead, we measure the probability $p_X$ ($p_Z$) that all $X$-type ($Z$-type) stabilizers simultaneously equal $+1$ via the $X$-basis ($Z$-basis) readout of all data qubits.
These probabilities follow directly from the decoded stabilizer expectation values (Fig.~\ref{fig:ghz_bell}\textbf{a},\textbf{b}): $p_X=(1+\langle\bar{X}_2\bar{X}_3\rangle+\langle\bar{X}_3\bar{X}_4\rangle+\langle\bar{X}_2\bar{X}_4\rangle)/4$ and $p_Z=(1+\langle\bar{Z}_2\bar{Z}_3\bar{Z}_4\rangle)/2$ for the GHZ state, and $p_X=(1+\langle\bar{X}_1\bar{X}_2\rangle)/2$ and $p_Z=(1+\langle\bar{Z}_1\bar{Z}_2\rangle)/2$ for the Bell state.
From $p_X$ and $p_Z$, we bound the logical state fidelity via $p_X+p_Z-1\le F\le\min(p_X,p_Z)$ (Methods).
As shown in Fig.~\ref{fig:ghz_bell}\textbf{c}, we obtain the decoded logical fidelity bounds of $64.1\%\le F\le78.0\%$ for the logical GHZ state and $68.6\%\le F\le77.0\%$ for the logical Bell state.
Both lower bounds exceed $0.5$, certifying the logical entanglement of the prepared logical states~\cite{Toth2005Detecting,Guhne2009Entanglement}.

\vspace{.2cm}
\noindent\textbf{\large{}Discussion} \\
\noindent
In this work, we experimentally demonstrate transversal Clifford gates, shift automorphisms, and a fold-$H$ gate in a single $[[18,4,4]]$ BB code block, and use transversal Hadamard gates to prepare logical GHZ and Bell states.
Both the automorphism and fold-$H$ gates leverage the check qubits as intermediate routing sites, requiring only two layers of SWAP gates along existing physical couplers.

Several experimental and theoretical challenges remain.
On the experimental side, our current implementation lacks rapid multilevel reset of check qubits and relies on post-selection against leakage, motivating the integration of fast reset and dedicated data-qubit leakage-reduction protocols in future devices~\cite{Magnard2018Fast,McEwen2021Removing,Miao2023Overcoming,Kim2025Fast}.
On the theoretical side, the demonstrated gates do not generate the full logical Clifford group. Achieving universal fault-tolerant quantum computation with BB codes will therefore require additional capabilities, including fault-tolerant logical measurements via qLDPC surgery and magic-state preparation~\cite{Campbell2017Roads,Gidney2024Magic}.
In addition, although length-$2$ walks enable shift automorphisms in general BB codes, including the $[[144,12,12]]$ gross code~\cite{Bravyi2024Highthreshold,Yoder2025Tour}, the transversal Clifford gates are restricted to self-dual BB codes~\cite{Liang2026Selfdual}, and fold-transversal gates must be designed individually for each code.

Looking ahead, further improvements in device fabrication and low-crosstalk processor design could suppress dominant physical error sources, particularly two-qubit CZ gate errors and errors associated with dynamical decoupling, thereby enhancing logical memory lifetimes and logical gate fidelities.
Combining the in-block logical gates demonstrated here with inter-block qLDPC surgery and fault-tolerant magic-state protocols offers a promising route toward scalable, low-overhead, universal fault-tolerant quantum processors.

\vspace{.1cm}
\bibliography{qldpc}

@unpublished{Beverland2022Practical,
  author = {Beverland, Michael E. and others},
  year = 2022,
  month = nov,
  eprint = {2211.07629},
  archiveprefix = {arXiv},
  title = {Assessing requirements to scale to practical quantum advantage}
}

@article{Zhou2025Opportunities,
  title = {Opportunities in Full-Stack Design of Low-Overhead Fault-Tolerant Quantum Computation},
  author = {Zhou, Hengyun and Cain, Madelyn and Lukin, Mikhail D.},
  year = 2025,
  volume = {5},
  number = {12},
  pages = {1110--1119},
  issn = {2662-8457},
  doi = {10.1038/s43588-025-00895-6},
  journal = {Nat. Comput. Sci.}
}

@article{Breuckmann2021Quantum,
  title = {Quantum Low-Density Parity-Check Codes},
  author = {Breuckmann, Nikolas P. and Eberhardt, Jens Niklas},
  year = 2021,
  journal = {PRX Quantum},
  volume = {2},
  number = {4},
  pages = {040101},
  issn = {2691-3399},
  doi = {10.1103/PRXQuantum.2.040101}
}

@article{Shor1997PolynomialTime,
  title = {Polynomial-Time Algorithms for Prime Factorization and Discrete Logarithms on a Quantum Computer},
  author = {Shor, Peter W.},
  year = 1997,
  volume = {26},
  number = {5},
  pages = {1484--1509},
  doi = {10.1137/S0097539795293172},
  journal = {SIAM J. Comput.}
}

@unpublished{Gidney2025How,
  title = {How to Factor 2048 Bit {{RSA}} Integers with Less than a Million Noisy Qubits},
  author = {Gidney, Craig},
  year = 2025,
  eprint = {2505.15917},
  archiveprefix = {arXiv}
}

@unpublished{Berthusen2026Experimental,
  title = {Experimental Validation of a Compact Fault-Tolerant Architecture for Trapped Ions},
  year = 2026,
  eprint = {2609.03194},
  archiveprefix = {arXiv},
  author = {Berthusen, Noah and others}
}

@unpublished{Dasu2026Computing,
  title = {Computing with Many Encoded Logical Qubits beyond Break-Even},
  year = 2026,
  eprint = {2602.22211},
  archiveprefix = {arXiv},
  author = {Dasu, Shival and others}
}

@article{SalesRodriguez2025Experimental,
  title = {Experimental Demonstration of Logical Magic State Distillation},
  author = {{Sales Rodriguez}, Pedro and others},
  year = 2025,
  volume = {645},
  number = {8081},
  pages = {620--625},
  doi = {10.1038/s41586-025-09367-3},
  journal = {Nature}
}

@article{Bluvstein2026Faulttolerant,
  title = {A Fault-Tolerant Neutral-Atom Architecture for Universal Quantum Computation},
  author = {Bluvstein, Dolev and others},
  year = 2026,
  volume = {649},
  number = {8095},
  pages = {39--46},
  doi = {10.1038/s41586-025-09848-5},
  journal = {Nature}
}

@article{He2025Experimental,
  title = {Experimental Quantum Error Correction below the Surface Code Threshold via All-Microwave Leakage Suppression},
  year = 2025,
  volume = {135},
  number = {26},
  pages = {260601},
  issn = {0031-9007, 1079-7114},
  doi = {10.1103/rqkg-dw31},
  author = {He, Tan and others},
  journal = {Phys. Rev. Lett.}
}

@article{Bravyi2024Highthreshold,
  title = {High-Threshold and Low-Overhead Fault-Tolerant Quantum Memory},
  author = {Bravyi, Sergey and others},
  year = 2024,
  volume = {627},
  number = {8005},
  pages = {778--782},
  doi = {10.1038/s41586-024-07107-7},
  journal = {Nature}
}

@article{GoogleQuantumAI2021Exponential,
  title = {Exponential Suppression of Bit or Phase Errors with Cyclic Error Correction},
  author = {{Google Quantum AI}},
  year = 2021,
  volume = {595},
  number = {7867},
  pages = {383--387},
  doi = {10.1038/s41586-021-03588-y},
  journal = {Nature}
}

@article{GoogleQuantumAI2023Suppressing,
  title = {Suppressing Quantum Errors by Scaling a Surface Code Logical Qubit},
  author = {{Google Quantum AI}},
  year = 2023,
  volume = {614},
  number = {7949},
  pages = {676--681},
  doi = {10.1038/s41586-022-05434-1},
  journal = {Nature}
}

@article{GoogleQuantumAIandCollaborators2025Quantum,
  title = {Quantum Error Correction below the Surface Code Threshold},
  author = {{Google Quantum AI and Collaborators}},
  year = 2025,
  volume = {638},
  number = {8052},
  pages = {920--926},
  doi = {10.1038/s41586-024-08449-y},
  journal = {Nature}
}

@article{Shor1995Scheme,
  title = {Scheme for Reducing Decoherence in Quantum Computer Memory},
  author = {Shor, Peter W.},
  year = 1995,
  volume = {52},
  number = {4},
  pages = {R2493--R2496},
  doi = {10.1103/PhysRevA.52.R2493},
  journal = {Phys. Rev. A}
}

@article{Campbell2017Roads,
  title = {Roads towards Fault-Tolerant Universal Quantum Computation},
  author = {Campbell, Earl T. and Terhal, Barbara M. and Vuillot, Christophe},
  year = 2017,
  volume = {549},
  number = {7671},
  pages = {172--179},
  doi = {10.1038/nature23460},
  journal = {Nature}
}

@phdthesis{Gottesman1997Stabilizer,
  title = {Stabilizer Codes and Quantum Error Correction},
  author = {Gottesman, Daniel},
  year = 1997,
  school = {California Institute of Technology},
  doi = {10.7907/rzr7-dt72}
}

@article{Krinner2022Realizing,
  title = {Realizing Repeated Quantum Error Correction in a Distance-Three Surface Code},
  author = {Krinner, Sebastian and others},
  year = 2022,
  volume = {605},
  number = {7911},
  pages = {669--674},
  doi = {10.1038/s41586-022-04566-8},
  journal = {Nature}
}

@article{Bluvstein2024Logical,
  title = {Logical Quantum Processor Based on Reconfigurable Atom Arrays},
  author = {Bluvstein, Dolev and others},
  year = 2024,
  volume = {626},
  number = {7997},
  pages = {58--65},
  doi = {10.1038/s41586-023-06927-3},
  journal = {Nature}
}

@article{Lacroix2025Scaling,
  title = {Scaling and Logic in the Colour Code on a Superconducting Quantum Processor},
  author = {Lacroix, N. and others},
  year = 2025,
  volume = {645},
  number = {8081},
  pages = {614--619},
  doi = {10.1038/s41586-025-09061-4},
  journal = {Nature}
}

@article{Cohen2022Lowoverhead,
  title = {Low-Overhead Fault-Tolerant Quantum Computing Using Long-Range Connectivity},
  author = {Cohen, Lawrence Z. and Kim, Isaac H. and Bartlett, Stephen D. and Brown, Benjamin J.},
  year = 2022,
  volume = {8},
  number = {20},
  pages = {eabn1717},
  doi = {10.1126/sciadv.abn1717},
  journal = {Sci. Adv.}
}

@unpublished{Cross2024Improved,
  author = {Cross, Andrew W. and He, Zhiyang and Rall, Patrick J. and Yoder, Theodore J.},
  year = 2024,
  month = jul,
  eprint = {2407.18393},
  archiveprefix = {arXiv},
  title = {Improved {{QLDPC}} Surgery: {{Logical}} Measurements and Bridging Codes}
}

@article{Swaroop2024Universal,
  title = {Universal Adapters between Quantum Low-Density Parity Check Codes},
  author = {Swaroop, Esha and Jochym-O'Connor, Tomas and Yoder, Theodore J.},
  year = 2026,
  volume = {7},
  number = {1},
  pages = {010324},
  doi = {10.1103/1g44-jp62},
  journal = {PRX Quantum}
}

@article{Ide2025Faulttolerant,
  title = {Fault-Tolerant Logical Measurements via Homological Measurement},
  author = {Ide, Benjamin and Gowda, Manoj G. and Nadkarni, Priya J. and Dauphinais, Guillaume},
  year = 2025,
  volume = {15},
  number = {2},
  pages = {021088},
  doi = {10.1103/PhysRevX.15.021088},
  journal = {Phys. Rev. X}
}

@unpublished{He2025Extractors,
  author = {He, Zhiyang and Cowtan, Alexander and Williamson, Dominic J. and Yoder, Theodore J.},
  year = 2025,
  month = mar,
  eprint = {2503.10390},
  archiveprefix = {arXiv},
  title = {Extractors: {{QLDPC}} Architectures for Efficient {{Pauli}}-Based Computation}
}

@article{Cowtan2026Parallel,
  title = {Parallel Logical Measurements via Quantum Code Surgery},
  author = {Cowtan, Alexander and He, Zhiyang and Williamson, Dominic J. and Yoder, Theodore J.},
  year = 2026,
  volume = {7},
  number = {2},
  pages = {020325},
  doi = {10.1103/gj8x-n5gg},
  journal = {PRX Quantum}
}

@unpublished{Gu2026QGPU,
  author = {Gu, Boren and others},
  year = 2026,
  month = mar,
  eprint = {2603.05398},
  archiveprefix = {arXiv},
  title = {{{QGPU}}: {{Parallel}} Logic in Quantum {{LDPC}} Codes}
}

@article{Williamson2026Lowoverhead,
  title = {Low-Overhead Fault-Tolerant Quantum Computation by Gauging Logical Operators},
  author = {Williamson, Dominic J. and Yoder, Theodore J.},
  year = 2026,
  volume = {22},
  number = {4},
  pages = {598--603},
  doi = {10.1038/s41567-026-03220-8},
  journal = {Nat. Phys.}
}

@unpublished{Zhou2026Parallel,
  title = {Parallel Algebraic Surgery for {{qLDPC}} Codes with Constant Shuttling Depth},
  author = {Zhou, Tian-Gang and Gu, Boren and Eisert, Jens and Zhao, Chen},
  year = 2026,
  eprint = {2609.39874},
  archiveprefix = {arXiv}
}

@unpublished{Bhardwaj2026Highrate,
  author = {Bhardwaj, Aditya and others},
  year = 2026,
  month = jul,
  eprint = {2607.28795},
  archiveprefix = {arXiv},
  title = {High-Rate {{qLDPC}} Processors}
}

@unpublished{Zheng2026Logical,
  author = {Zheng, Han and Zheng, Guo and Jiang, Liang and Xu, Qian},
  year = 2026,
  month = jul,
  eprint = {2607.28605},
  archiveprefix = {arXiv},
  title = {Logical Computation with Canonical Lifted Product Codes}
}

@unpublished{Lu2026Modular,
  title = {A Modular Quantum Computer Based on {{Cornucopia}} Codes},
  year = 2026,
  eprint = {2610.19073},
  archiveprefix = {arXiv},
  author = {Lu, Zhide and others}
}

@unpublished{Maskara2026Efficient,
  author = {Maskara, Nishad and others},
  year = 2026,
  month = oct,
  eprint = {2610.06749},
  archiveprefix = {arXiv},
  title = {Efficient Logic with Ultra-High-Rate Quantum Codes}
}

@article{McEwen2021Removing,
  title = {Removing Leakage-Induced Correlated Errors in Superconducting Quantum Error Correction},
  author = {McEwen, M. and others},
  year = 2021,
  volume = {12},
  number = {1},
  pages = {1761},
  doi = {10.1038/s41467-021-21982-y},
  journal = {Nat. Commun.}
}

@article{Miao2023Overcoming,
  title = {Overcoming Leakage in Quantum Error Correction},
  author = {Miao, Kevin C. and others},
  year = 2023,
  volume = {19},
  number = {12},
  pages = {1780--1786},
  doi = {10.1038/s41567-023-02226-w},
  journal = {Nat. Phys.}
}

@article{Terhal2015Quantum,
  title = {Quantum Error Correction for Quantum Memories},
  author = {Terhal, Barbara M.},
  year = 2015,
  volume = {87},
  number = {2},
  pages = {307--346},
  doi = {10.1103/RevModPhys.87.307},
  journal = {Rev. Mod. Phys.}
}

@article{Fowler2012Surface,
  title = {Surface Codes: {{Towards}} Practical Large-Scale Quantum Computation},
  author = {Fowler, Austin G. and Mariantoni, Matteo and Martinis, John M. and Cleland, Andrew N.},
  year = 2012,
  volume = {86},
  number = {3},
  pages = {032324},
  doi = {10.1103/PhysRevA.86.032324},
  journal = {Phys. Rev. A}
}

@article{Wang2025Demonstration,
  title = {Demonstration of Low-Overhead Quantum Error Correction Codes},
  author = {Wang, Ke and others},
  year = 2026,
  volume = {22},
  number = {2},
  pages = {308--314},
  doi = {10.1038/s41567-025-03157-4},
  journal = {Nat. Phys.}
}

@unpublished{Yoder2025Tour,
  author = {Yoder, Theodore J. and others},
  year = 2025,
  month = jun,
  eprint = {2506.03094},
  archiveprefix = {arXiv},
  title = {Tour de {Gross}: {{A}} Modular Quantum Computer Based on Bivariate Bicycle Codes}
}

@unpublished{Zhou2025Louvre,
  author = {Zhou, Runshi and others},
  year = 2025,
  month = aug,
  eprint = {2508.20858},
  archiveprefix = {arXiv},
  title = {Louvre: {{Relaxing}} Hardware Requirements of Quantum {{LDPC}} Codes by Routing with Expanded Quantum Instruction Set}
}

@unpublished{Muller2025Improved,
  author = {M{\"u}ller, Tristan and others},
  year = 2025,
  month = jun,
  eprint = {2506.01779},
  archiveprefix = {arXiv},
  title = {Improved Belief Propagation Is Sufficient for Real-Time Decoding of Quantum Memory}
}

@inproceedings{Grassl2013Leveraging,
  title = {Leveraging Automorphisms of Quantum Codes for Fault-Tolerant Quantum Computation},
  booktitle = {2013 {{IEEE International Symposium}} on {{Information Theory}}},
  author = {Grassl, Markus and Roetteler, Martin},
  year = 2013,
  pages = {534--538},
  doi = {10.1109/ISIT.2013.6620283}
}

@unpublished{Gidney2024Magic,
  author = {Gidney, Craig and Shutty, Noah and Jones, Cody},
  year = 2024,
  month = sep,
  eprint = {2409.17595},
  archiveprefix = {arXiv},
  title = {Magic State Cultivation: Growing {$T$} States as Cheap as {{CNOT}} Gates}
}

@article{Magesan2011Scalable,
  title = {Scalable and Robust Randomized Benchmarking of Quantum Processes},
  author = {Magesan, Easwar and Gambetta, J. M. and Emerson, Joseph},
  year = 2011,
  volume = {106},
  number = {18},
  pages = {180504},
  doi = {10.1103/PhysRevLett.106.180504},
  journal = {Phys. Rev. Lett.}
}

@article{Beale2018Quantum,
  title = {Quantum Error Correction Decoheres Noise},
  author = {Beale, Stefanie J. and Wallman, Joel J. and Guti{\'e}rrez, Mauricio and Brown, Kenneth R. and Laflamme, Raymond},
  year = 2018,
  volume = {121},
  number = {19},
  pages = {190501},
  doi = {10.1103/PhysRevLett.121.190501},
  journal = {Phys. Rev. Lett.}
}

@article{Breuckmann2024Fold,
  title = {Fold-Transversal {{Clifford}} Gates for Quantum Codes},
  author = {Breuckmann, Nikolas P. and Burton, Simon},
  year = 2024,
  volume = {8},
  pages = {1372},
  doi = {10.22331/q-2024-06-13-1372},
  journal = {Quantum}
}

@article{Eberhardt2024Logical,
  author = {Eberhardt, Jens Niklas and Steffan, Vincent},
  year = 2025,
  volume = {71},
  number = {2},
  pages = {1140--1152},
  doi = {10.1109/TIT.2024.3521638},
  journal = {IEEE Trans. Inf. Theory},
  title = {Logical Operators and Fold-Transversal Gates of Bivariate Bicycle Codes}
}

@article{Gidney2021Stim,
  title = {Stim: A Fast Stabilizer Circuit Simulator},
  author = {Gidney, Craig},
  year = 2021,
  volume = {5},
  pages = {497},
  doi = {10.22331/q-2021-07-06-497},
  journal = {Quantum}
}

@article{Guhne2009Entanglement,
  title = {Entanglement Detection},
  author = {G{\"u}hne, Otfried and T{\'o}th, G{\'e}za},
  year = 2009,
  volume = {474},
  pages = {1--75},
  doi = {10.1016/j.physrep.2009.02.004},
  journal = {Phys. Rep.}
}

@article{Toth2005Detecting,
  title = {Detecting Genuine Multipartite Entanglement with Two Local Measurements},
  author = {T{\'o}th, G{\'e}za and G{\"u}hne, Otfried},
  year = 2005,
  volume = {94},
  pages = {060501},
  doi = {10.1103/PhysRevLett.94.060501},
  journal = {Phys. Rev. Lett.}
}

@article{Bombin2006Topological,
  title = {Topological Quantum Distillation},
  author = {Bombin, H. and Martin-Delgado, M. A.},
  year = 2006,
  volume = {97},
  number = {18},
  pages = {180501},
  doi = {10.1103/PhysRevLett.97.180501},
  journal = {Phys. Rev. Lett.}
}

@unpublished{Lavasani2026Quantum,
  author = {Lavasani, Ali and others},
  year = 2026,
  eprint = {2610.24077},
  archiveprefix = {arXiv},
  title = {Quantum Error Correction Well below the Color Code Threshold}
}

@article{Liang2025Planar,
  title = {Planar Quantum Low-Density Parity-Check Codes with Open Boundaries},
  author = {Liang, Zijian and Eberhardt, Jens Niklas and Chen, Yu-An},
  year = 2025,
  journal = {PRX Quantum},
  volume = {6},
  number = {4},
  pages = {040330},
  issn = {2691-3399},
  doi = {10.1103/qv65-vmzr}
}

@unpublished{Tham2026Breakeven,
  title = {Breakeven Demonstration of Quantum Low-Density Parity-Check Codes},
  year = 2026,
  eprint = {2606.06455},
  archiveprefix = {arXiv},
  author = {Tham, Edwin and others}
}

@article{Liang2025Generalized,
  title = {Generalized Toric Codes on Twisted Tori for Quantum Error Correction},
  author = {Liang, Zijian and Liu, Ke and Song, Hao and Chen, Yu-An},
  year = 2025,
  journal = {PRX Quantum},
  volume = {6},
  number = {2},
  pages = {020357},
  issn = {2691-3399},
  doi = {10.1103/rmy6-9n89}
}

@article{Liang2026Selfdual,
  title = {Self-Dual Bivariate Bicycle Codes with Transversal {{Clifford}} Gates},
  author = {Liang, Zijian and Chen, Yu-An},
  year = 2026,
  volume = {12},
  number = {1},
  pages = {180},
  issn = {2056-6387},
  doi = {10.1038/s41534-026-01303-1},
  journal = {npj Quantum Inf.}
}

@article{Preskill2018Quantum,
  title = {Quantum Computing in the {{NISQ}} Era and Beyond},
  author = {Preskill, John},
  year = 2018,
  volume = {2},
  pages = {79},
  doi = {10.22331/q-2018-08-06-79},
  journal = {Quantum}
}

@unpublished{Wang2026Superconducting,
  author = {Wang, Yanzhe and others},
  year = 2026,
  month = jun,
  eprint = {2606.06598},
  archiveprefix = {arXiv},
  title = {A Superconducting Surface-Code Processor with Lattice-Surgery Logical Operations}
}

@unpublished{Lin2026Surface,
  author = {Lin, Weiping and others},
  year = 2026,
  month = jul,
  eprint = {2607.01473},
  archiveprefix = {arXiv},
  title = {Surface Code Logical Operations on a Superconducting Quantum Processor}
}

@unpublished{Hofele2026Teleportation,
  author = {Hofele, Luca and others},
  year = 2026,
  month = nov,
  eprint = {2611.23165},
  archiveprefix = {arXiv},
  title = {Teleportation of Logical Qubits Using Lattice Surgery with Superconducting Circuits}
}

@article{Bravyi2010Tradeoffs,
  title = {Tradeoffs for Reliable Quantum Information Storage in {{2D}} Systems},
  author = {Bravyi, Sergey and Poulin, David and Terhal, Barbara},
  year = 2010,
  volume = {104},
  number = {5},
  pages = {050503},
  doi = {10.1103/PhysRevLett.104.050503},
  journal = {Phys. Rev. Lett.}
}

@unpublished{Lu2026Quantum,
  author = {Lu, Zhide and Li, Weikang and Deng, Dong-Ling},
  year = 2026,
  month = aug,
  eprint = {2608.02773},
  archiveprefix = {arXiv},
  title = {Quantum Error Correction at Ultra-Low Overhead}
}

@article{Gottesman2014Faulttolerant,
  title = {Fault-Tolerant Quantum Computation with Constant Overhead},
  author = {Gottesman, Daniel},
  year = 2014,
  volume = {14},
  number = {15--16},
  pages = {1338--1372},
  doi = {10.26421/QIC14.15-16-5},
  journal = {Quantum Inf. Comput.}
}

@article{Xu2024Constantoverhead,
  title = {Constant-Overhead Fault-Tolerant Quantum Computation with Reconfigurable Atom Arrays},
  author = {Xu, Qian and others},
  year = 2024,
  volume = {20},
  number = {7},
  pages = {1084--1090},
  doi = {10.1038/s41567-024-02479-z},
  journal = {Nat. Phys.}
}

@unpublished{Liu2026LargeLanguageModel,
  author = {Liu, Zidu and Marquardt, Florian},
  year = 2026,
  month = jun,
  eprint = {2606.24808},
  archiveprefix = {arXiv},
  title = {Large-Language-Model Discovery of Quantum {{LDPC}} Codes through Structured Concept Evolution}
}

@unpublished{Choe2026Barbell,
  author = {Choe, Shin Ho and others},
  year = 2026,
  month = jun,
  eprint = {2606.06062},
  archiveprefix = {arXiv},
  title = {Barbell Codes: {{qLDPC}} Codes for Superconducting Quantum Hardware}
}

@unpublished{Nixon2026Vine,
  author = {Nixon, Georgia M. and McLauchlan, Campbell K. and van Rest, Charles C. L.},
  year = 2026,
  month = jun,
  eprint = {2606.20263},
  archiveprefix = {arXiv},
  title = {Vine Codes: Low-Overhead Quantum {{LDPC}} Codes on a Planar Square Grid}
}

@unpublished{Gu2026Nearestneighbour,
  author = {Gu, Boren and others},
  year = 2026,
  month = jun,
  eprint = {2606.19482},
  archiveprefix = {arXiv},
  title = {Nearest-Neighbour Gates Are All You Need: High-Rate Quantum Low-Density Parity-Check Codes on a Planar Grid}
}

@unpublished{Khesin2026Mirror,
  author = {Khesin, Andrey Boris and Lu, Jonathan Z.},
  year = 2026,
  month = mar,
  eprint = {2603.05496},
  archiveprefix = {arXiv},
  title = {Mirror Codes: High-Threshold Quantum {{LDPC}} Codes beyond the {{CSS}} Regime}
}

@unpublished{Lee2026Logical,
  title = {Logical Spectroscopy: Lifted-Product Codes with Addressable Bases},
  shorttitle = {Logical Spectroscopy},
  author = {Lee, Jong Yeon},
  year = 2026,
  eprint = {2607.05386},
  archiveprefix = {arXiv}
}

@unpublished{Zhao2026UltraHighRate,
  author = {Zhao, Chen and Duckering, Casey and Gu, Andi and Maskara, Nishad and Zhou, Hengyun},
  year = 2026,
  month = apr,
  eprint = {2604.16209},
  archiveprefix = {arXiv},
  title = {Towards Ultra-High-Rate Quantum Error Correction with Reconfigurable Atom Arrays}
}

@article{Kim2025Fast,
  title = {Fast Unconditional Reset and Leakage Reduction of a Tunable Superconducting Qubit via an Engineered Dissipative Bath},
  author = {Kim, Gihwan and others},
  year = 2025,
  volume = {24},
  number = {1},
  pages = {014013},
  doi = {10.1103/6wc6-78y3},
  journal = {Phys. Rev. Appl.}
}

@article{Magnard2018Fast,
  title = {Fast and Unconditional All-Microwave Reset of a Superconducting Qubit},
  author = {Magnard, P. and others},
  year = 2018,
  volume = {121},
  number = {6},
  pages = {060502},
  doi = {10.1103/PhysRevLett.121.060502},
  journal = {Phys. Rev. Lett.}
}

\clearpage
\majorheading{Methods}

\noindent\textbf{Code construction and logical operators} \\
Let $C_l$ be the $l\times l$ cyclic shift matrix (see Supplementary Eq.~(S1) for its definition), and define $x=C_l\otimes I_m$ and $y=I_l\otimes C_m$, where $I_l$ and $I_m$ denote identity matrices. A BB code specified by polynomials $A(x,y)$ and $B(x,y)$ has parity-check matrices $H_X=[A\mid B]$ and $H_Z=[B^{\top}\mid A^{\top}]$~\cite{Bravyi2024Highthreshold}.
We label the qubits of each register $r\in\{L,R,X,Z\}$ as $q(r;\alpha)$ using monomials $\alpha=x^iy^j$ ($i\in\{0,\ldots,l-1\}$, $j\in\{0,\ldots,m-1\}$), or equivalently using the integer index $mi+j$.
The $X$-type check associated with check qubit $q(X;\alpha)$ is $X(\alpha A,\alpha B)$ and the $Z$-type check associated with $q(Z;\alpha)$ is $Z(\alpha B^{\top},\alpha A^{\top})$, where $X(P,Q)$ ($Z(P,Q)$) acts with Pauli $X$ ($Z$) on the $L$-type data qubits corresponding to the monomials in $P$ and on the $R$-type data qubits corresponding to the monomials in $Q$.
For $l=m=3$, choosing $A=x+1+y^2$ and $B=y+1+x^2$ (so that the integer label is $3i+j$) yields a self-dual $[[18,4,4]]$ BB code with $H_X=H_Z$. Both check matrices have rank $7$, meaning that two of the nine checks of each type are redundant. This code is equivalent to a toric color code~\cite{Bombin2006Topological}.
We construct the logical Pauli operators as (see Supplementary Sec.~1.2 for the polynomial representation and definitions):
\begin{align}
\bar{X}_1&=X(q(L;[0,2,4,5,6,7])),\notag\\
\bar{X}_2&=X(q(L;[1,2,3,4,6,8])),\notag\\
\bar{X}_3&=X(q(L;0),q(R;[0,1,4,6,8])),\notag\\
\bar{X}_4&=X(q(L;2),q(R;[0,2,3,7,8])),\notag\\
\bar{Z}_1&=Z(q(L;[0,2,3,4,8]),q(R;0)),\notag\\
\bar{Z}_2&=Z(q(L;[0,1,4,5,6]),q(R;1)),\notag\\
\bar{Z}_3&=Z(q(R;[0,1,3,5,7,8])),\notag\\
\bar{Z}_4&=Z(q(R;[1,2,3,4,6,8])),
\label{eq:logicals}
\end{align}
where $q(r;[\dots])$ denotes the set of qubits in register $r$ with the listed integer indices.

\vspace{2mm}
\noindent\textbf{Error decoding} \\
Each experimental run yields an error syndrome, which is the collection of all check measurement outcomes. The error syndrome is then fed into a decoder to infer the most likely physical errors that occurred.
Formally, a decoding problem is defined by a check matrix $\mathbf{H} \in \mathbb{F}_2^{n_{\rm c} \times n_{\rm e}}$, a logical action matrix $\mathbf{L} \in \mathbb{F}_2^{K \times n_{\rm e}}$, and a probability vector $\mathbf{p}=\left(p_0, \ldots, p_{n_{\rm e}-1}\right)\in(0,1)^{n_{\rm e}}$.
The $n_{\rm c}$ rows of $\mathbf{H}$ correspond to $n_{\rm c}$ checks, while the $K$ rows of $\mathbf{L}$ correspond to the $K$ logical checks. The $n_{\rm e}$ columns of $\mathbf{H}$ and $\mathbf{L}$ correspond to the $n_{\rm e}$ possible physical error modes. 
We assume an error vector $\mathbf{e}\in\mathbb{F}_2^{n_{\rm e}}$ is drawn randomly, where each error mode $j$ occurs independently with probability $p_j$.
The decoder's goal, given the observed syndrome $\boldsymbol{\sigma}=\left(\sigma_0, \ldots, \sigma_{n_{\rm c}-1}\right)=\mathbf{H}\mathbf{e}$, is to infer a correction vector $\mathbf{e}^\prime=\left(e^\prime_0, \ldots, e^\prime_{n_{\rm e}-1}\right)$ such that $\mathbf{H}\mathbf{e}^\prime=\boldsymbol{\sigma}$. The decoding is deemed successful if $\mathbf{L}(\mathbf{e}^\prime+\mathbf{e})=0$. 

The check matrix $\mathbf{H}$ can be visualized as a bipartite decoding graph $\mathcal{G}$, which contains $n_{\rm e}$ error nodes (corresponding to the error modes) and $n_{\rm c}$ check nodes (corresponding to the checks).
An edge connects the $i$-th check node to the $j$-th error node if and only if $\mathbf{H}[i,j]=1$. 
For a code-capacity noise model, which assumes perfect syndrome extraction and errors only on data qubits, the code's Tanner graph is its decoding graph. For instance, the Tanner graph shown in Fig.~\ref{fig:overview}\textbf{a} is the decoding graph for the $[[18,4,4]]$ BB code under a code-capacity noise model.

In this work, we use the relay-BP decoder~\cite{Muller2025Improved} and mixed-integer programming (MIP).
Relay-BP returns an error estimate only when it converges, that is, when the estimate reproduces the observed syndrome. For the shots on which it does not converge, we use an exact minimum-weight decoder formulated as a MIP that minimizes $\sum_j w_j e^\prime_j$ with $w_j=\log[(1-p_j)/p_j]$. Its solution is therefore the most likely error configuration consistent with the syndrome.

For the relay-BP decoder, we consider two decoding strategies based on different noise model assumptions: XZ-decoding and XYZ-decoding.
XZ-decoding is designed for CSS codes under an independent noise model, where $X$- and $Z$-type errors are assumed to be uncorrelated. For a CSS code, the full check matrix $\mathbf{H}$ naturally decouples into two independent sub-matrices: the $X$-check matrix $\mathbf{H}_X$ (which detects $Z$-type errors) and the $Z$-check matrix $\mathbf{H}_Z$ (which detects $X$-type errors). This strategy partitions the full syndrome $\boldsymbol{\sigma}$ into $\boldsymbol{\sigma}_Z$ (outcomes from $X$-checks) and $\boldsymbol{\sigma}_X$ (outcomes from $Z$-checks).
The decoder then solves two smaller, independent problems: it uses $\mathbf{H}_X$ to decode $\boldsymbol{\sigma}_Z$ and find the correction $\mathbf{e}^\prime_Z$; it uses $\mathbf{H}_Z$ to decode $\boldsymbol{\sigma}_X$ and find the correction $\mathbf{e}^\prime_X$. These two partial corrections are then combined to construct $\mathbf{e}^\prime$.
XYZ-decoding directly uses the full $\mathbf{H}$ and $\boldsymbol{\sigma}$ to infer the most likely correction $\mathbf{e}^\prime$.
While XZ-decoding simplifies the problem and reduces computational cost, its assumption of independent noise may degrade performance if error correlations (like those caused by $Y$-type errors) are significant. XYZ-decoding is more computationally expensive but models the physical noise more accurately, potentially leading to better decoding performance.

To construct the check matrix $\mathbf{H}$, we assume a linear circuit-level noise model where Pauli noise is applied independently to each component operation in the syndrome measurement circuit.
The description of this noise model is detailed in Supplementary Sec.~I.C of ref.~\cite{Wang2025Demonstration}. We summarize the main components here.
Specifically, we consider errors on the following quantum operations: single-qubit gates, idle gates, CZ gates, dynamical decoupling, readout of check qubits, and readout of data qubits in the final cycle. 
Each single-qubit gate, idle gate and dynamical decoupling operation\textemdash with error probability $p_\text{s}$, $p_\text{i}$, and $p_\text{D}$, respectively\textemdash is followed by a single-qubit Pauli error. The Pauli error is randomly sampled from $\{X,Y,Z\}$ with equal error probability $p_\text{s}/3$, $p_\text{i}/3$ or $p_\text{D}/3$, corresponding to the respective operation type.
Each CZ gate with error probability $p_{\text{cz}}$ is followed by one of the $15$ possible non-identity two-qubit Pauli errors, with each occurring with probability $p_{\text{cz}}/15$.
Readout errors occur with probability $p_{\text{M}}$ for check qubits and $p_{\text{F}}$ for data qubits. We split each of these probabilities equally between two error mechanisms. With probability $p_{\text{M}}/2$ ($p_{\text{F}}/2$), the readout is misclassified: the recorded outcome is flipped, while the post-measurement state is unchanged. We model this by inserting a Pauli $X$ operator both before and after the Pauli-$Z$ basis readout. With the other $p_{\text{M}}/2$ ($p_{\text{F}}/2$), a Pauli $X$ operator is inserted only before the readout, so that both the recorded outcome and the post-measurement state are flipped. Because the check qubits are not reset, such a flip of a check qubit persists into the following cycles and produces a different pattern of detection events than a misclassification. For the data qubits, which are read out only at the end, the two mechanisms have the same effect.
Each of the above error modes corresponds to a column in the check matrix $\mathbf{H}$ and the logical action matrix $\mathbf{L}$, with its probability encoded in the associated entry of the probability vector $\mathbf{p}$.

The probabilities $\{ p_\text{s}, p_\text{i}, p_{\text{cz}}, p_{\text{D}}, p_{\text{M}}, p_{\text{F}} \}$ are adopted from the experimentally characterized error rates (Fig.~\ref{fig:overview}\textbf{c} and Supplementary Figs.~S2--S4).
For the readout, because the circuit-level noise model is restricted to the computational qubit subspace, we approximate the effective readout error as half of the mean three-state assignment error for inputs $\ket{0}$ and $\ket{1}$ (Supplementary Fig.~S4\textbf{d},\textbf{e}), yielding $p_{\rm M}=2.53\%$ for the check qubits and $p_{\rm F}=3.04\%$ for the data qubits, assuming that the other half is assigned to $\ket{2}$ and discarded by leakage rejection.
For simplicity, we do not consider qubit-specific or gate-specific error rates; instead, we utilize the average error probability for each operation type.
All error probabilities are summarized in Extended Data Tab.~\ref{tab:error_rates}.

In our experiment, we decode the memory experiments and the IRB of the transversal gates, including its $Z$-, $X$-, and M-reference experiments, with relay-BP and the MIP fallback described above, using XYZ-decoding.
The $X$-type check $q(X;6)$ is not measured. 
In the memory experiments, its value from the final data-qubit readout is not used; in the IRB and its reference experiments, whose transversal gates exchange the $X$- and $Z$-type checks, we also leave the $Z$-type check $q(Z;6)$ out of the decoding.
The remaining experiments contain a single QEC cycle: the benchmarks of the automorphism and fold-$H$ gates, their reference experiment without a gate, and the preparation of the logical GHZ and Bell states. Their detector error models have at most $22$ detectors and logical observables in total, so we decode them with an exact maximum-likelihood decoder.

\vspace{2mm}
\noindent\textbf{Transversal logical gates} \\
As discussed in ref.~\cite{Liang2026Selfdual}, weight-$8$ self-dual BB codes admit a large set of transversal gates,
including all $24$ single-qubit Clifford gates.
For the weight-$6$ self-dual BB code, a transversal $H$ gate is still a valid logical operation because it simply exchanges the roles of $Z$-type and $X$-type stabilizers, thus preserving the stabilizer group. However, the implementation of a transversal $S$ gate is more subtle.
To illustrate this, we consider a weight-$r$ self-dual CSS code $\mathcal{C}$. We take a pair of stabilizers $\{ Z^{\otimes r},X^{\otimes r}\}$, with the corresponding $Y$-type stabilizer $(ZX)^{\otimes r}=i^r Y^{\otimes r}$.
\begin{itemize}
\item When $r$ is divisible by four (e.g., $r=8$), the $Y$-type stabilizer is $Y^{\otimes r}$. The transversal $S$ operation maps $X^{\otimes r}$ to $(SXS^{\dagger})^{\otimes r}=Y^{\otimes r}$ and leaves $Z^{\otimes r}$ invariant. The original stabilizer group is preserved.
\item When $r\equiv 2 \pmod{4}$ (e.g., $r=6$), the $Y$-type stabilizer is $-Y^{\otimes r}$, which is mapped into $-X^{\otimes r}$ by the transversal $S$. Because $Z^{\otimes r}$ is invariant, the new stabilizer pair is $\{ Z^{\otimes r},-X^{\otimes r}\}$. We denote the corresponding code with pairs of stabilizers of $\{ Z^{\otimes r},-X^{\otimes r}\}$ as $\mathcal{C}^{\prime}$.
Thus, the transversal $S$ is not a logical operation on $\mathcal{C}$ in the strict sense. Instead, it flips the signs of all $X$-type stabilizer generators and thereby maps $\mathcal{C}$ to $\mathcal{C}^{\prime}$. Crucially, $\mathcal{C}$ and $\mathcal{C}^{\prime}$ share the same set of logical operators. This is because the stabilizer pair $\{ Z^{\otimes r}, -X^{\otimes r}\}$ differs from the original one $\{ Z^{\otimes r}, X^{\otimes r}\}$ only by a $(-1)$ phase. This phase difference does not affect the commutation relations that define the logical Pauli operator.
Moreover, the two codes are related by a Pauli operator. Let $u$ be a binary vector, i.e., a set of data qubits, that overlaps every $X$-type check on an odd number of qubits, $H_X u=\mathbf{1}$; such a vector exists for the code studied here (see below). Then $\mathcal{C}^{\prime}=Z(u)\,\mathcal{C}$, where $Z(u)$ denotes Pauli $Z$ on the qubits in $u$. Consequently, $Z(u)\Trans(S)$ preserves the stabilizer group of $\mathcal{C}$ and is a logical gate in the strict sense, where $\Trans(U)=U^{\otimes n}$ denotes a single-qubit gate $U$ applied to all $n$ data qubits. The transversal $S$ is therefore this logical gate followed by $Z(u)$. The Pauli operator $Z(u)$ need not be applied physically; instead, it is recorded as an update of the Pauli frame, which is taken into account in decoding and in interpreting the logical measurement outcomes.
\end{itemize}

The $[[18,4,4]]$ weight-$6$ BB code demonstrated in our experiment is self-dual and thus supports the full set of $24$ transversal single-qubit Clifford gates. For this code, $H_X u=\mathbf{1}$ is satisfied by $u=\{q(R;1),q(R;3),q(R;8)\}$, because every check acts on exactly one of these three qubits. We use this choice throughout this work. Since $H_Z=H_X$, the code in which all $Z$-type checks have flipped signs is $\mathcal{C}^{\prime\prime}=X(u)\,\mathcal{C}$. A state $Z(u)\ket{\psi}\in\mathcal{C}^{\prime}$ or $X(u)\ket{\psi}\in\mathcal{C}^{\prime\prime}$ is assigned the same logical state as $\ket{\psi}\in\mathcal{C}$; that is, $Z(u)$ and $X(u)$ are treated as Pauli-frame operators. With this convention, every transversal single-qubit Clifford gate acts as a logical gate up to a Pauli-frame update, and its logical action does not depend on the current Pauli frame. We refer to these gates collectively as transversal logical gates. The Pauli frame enters the interpretation of the final logical measurement. Because $Z(u)$ commutes with all logical Pauli operators $\bar{X}_i$ and $\bar{Z}_i$, no correction is needed when the final code is $\mathcal{C}^{\prime}$. In contrast, $X(u)$ anticommutes with $\bar{Z}_2$, $\bar{Z}_3$, and $\bar{Z}_4$, so the values of these operators obtained from a $Z$-basis measurement are flipped when the final code is $\mathcal{C}^{\prime\prime}$.

We now analyze how the transversal Clifford gates act as logical gates on the $[[18,4,4]]$ BB code. Any single-qubit Clifford gate can be written as a product $R_1R_2$, where $R_1 \in\{I, H, S, HS, SH, HSH\}$ and $R_2\in\{I, X, Y, Z\}$.
We first analyze the action of the transversal $H$ and $S$ gates; the logical action of the remaining non-Pauli gates ($HS$, $SH$, and $HSH$) can then be derived by composition. Since the transversal $H$ and $S$ gates implement logical Clifford operations, their action is fully described by how they transform the logical Pauli operators. We summarize these transformations for the transversal $H$ and $S$ gates in a logical Pauli transformation table, as shown in Extended Data Tab.~\ref{tab:logical_pauli_transfer}.
For example, with $\bar{X}_1=X(f_1,0)$ and $\bar{Z}_1=Z(h_1^{\top},g_1^{\top})$ (see Supplementary Sec.~1.2 for the definitions of the polynomials $f_1$, $g_1$, $h_1$, the transposition $(\cdot)^{\top}$, and the polynomial forms of all logical Pauli operators), the action of transversal $H$ on $\bar{X}_1$ is given by:
\begin{equation}
\begin{aligned}
&\Trans(H)\bar{X}_1\Trans(H)^{\dagger}\\
&\quad= \Trans(H)X(f_1,0)\Trans(H)^{\dagger}\\
&\quad= Z(f_1,0) .
\end{aligned}
\end{equation}
We find that the resulting Pauli operator $Z(f_1,0)$ is logically equivalent to $\bar{Z}_2\bar{Z}_3\bar{Z}_4$ modulo the stabilizer group. 
Similarly, the action of transversal $S$ on $\bar{X}_1$ is given by: 
\begin{equation}
\begin{aligned}
&Z(u)\Trans(S)\,\bar{X}_1\,\big(Z(u)\Trans(S)\big)^{\dagger}\\
&\quad= \Trans(S)X(f_1,0)\Trans(S)^{\dagger}\\
&\quad= Y(f_1,0) \\
&\quad= -X(f_1,0)Z(f_1,0) .
\end{aligned}
\end{equation}
Here $Y(f_1,0)=i^{|f_1|}X(f_1,0)Z(f_1,0)$, and the minus sign arises from $|f_1|=6$.
Therefore, the resulting Pauli operator is logically equivalent to $-\bar{X}_1\bar{Z}_2\bar{Z}_3\bar{Z}_4$ modulo the stabilizer group. 
To explicitly illustrate the logical action of the transversal $H$ and $S$ gates, we present their equivalent logical quantum circuits in Fig.~\ref{fig:overview}\textbf{d}.
These logical circuits, composed of logical SWAP, logical CNOT, logical CZ, logical $H$, and logical $Z$ gates, implement the same logical action as $\Trans(H)$ and $Z(u)\Trans(S)$ (labeled $\Trans(S)$ in Fig.~\ref{fig:overview}\textbf{d}), respectively.

We find that the transversal $X$ and $Z$ gates are logical identity operations. This is because they commute with all logical Pauli operators $\bar{X}_i$ and $\bar{Z}_j$, as these logical operators all have even weight in the $[[18,4,4]]$ BB code. Consequently, the transversal $Y$ gate (equivalent to $-\Trans(X)\Trans(Z)$) also acts as a logical identity operation. Therefore, for the $[[18,4,4]]$ BB code, the $24$ distinct transversal Clifford gates (of the form $R_1R_2$) correspond to only $6$ distinct logical operations. These six logical operations form a group $G\cong S_3$, which is generated by the logical actions of $\Trans(H)$ and $Z(u)\Trans(S)$.

\vspace{2mm}
\noindent\textbf{Shift automorphisms} \\
For BB codes, a shift automorphism~\cite{Grassl2013Leveraging,Bravyi2024Highthreshold,Yoder2025Tour} is a global permutation of the physical qubits that utilizes the existing connectivity in the Tanner graph.
Such an operation maps any check operator to another check operator (a one-to-one mapping), thus preserving the stabilizer group. Crucially, it can map a logical Pauli operator to a product of other logical operators, thus forming a nontrivial logical gate.

We provide a formal description below. A shift automorphism is defined by a monomial $\delta$ in the set $\mathcal{M}=\{x^iy^j\}$ of monomials that implements a permutation on the data qubit registers: $q(L; \alpha) \rightarrow q(L; \delta \alpha)$ and $q(R; \alpha) \rightarrow q(R; \delta \alpha)$ simultaneously for all $\alpha\in\mathcal{M}$. Naturally, a BB code has $|\mathcal{M}|-1$ non-identity shift automorphisms.
Take the $[[18,4,4]]$ BB code as an example. It has $lm-1=8$ non-identity shift automorphisms. The basic ones among these permutations are physically implemented by ``length-$2$ walks'' on the Tanner graph (data $\to$ check $\to$ data). With $A=A_1+A_2+A_3$ and $B=B_1+B_2+B_3$ written as sums of monomials (Supplementary Eq.~(S2)), the circuit for one such permutation operates as follows:
\begin{itemize}
    \item For all $\alpha\in\mathcal{M}$, $q(L; \alpha)$ is moved to $q(X; \alpha A_j^{\top})$ along an $A_j$ edge, and then moved back to $q(L; \alpha A_j^{\top}A_i)$ along an $A_i$ edge with $i\neq j$;
    \item Simultaneously, $q(R; \alpha)$ is moved to $q(Z; \alpha A_i)$ and back to $q(R; \alpha A_iA_j^{\top})$.
\end{itemize}
This ``length-$2$ walk'' implements a set of permutations $\{A_i A_j^{\top}: i, j \in \{1,2,3\}, i \neq j \}$.
Alternatively, a walk utilizing the $B$-type edges can be performed as:
\begin{itemize}
    \item $q(L; \alpha)$ is moved to $q(Z; \alpha B_i)$ along a $B_i$ edge, and then back to $q(L; \alpha B_j^{\top}B_i)$ along a $B_j$ edge with $j\neq i$;
    \item Simultaneously, $q(R; \alpha)$ is moved to $q(X; \alpha B_j^{\top})$ and back to $q(R; \alpha B_iB_j^{\top})$ with $i\neq j$.
\end{itemize}
This ``length-$2$ walk'' implements a set of permutations $\{B_i B_j^{\top}: i, j \in \{1,2,3\}, i\neq j\}$.
For the $[[18,4,4]]$ BB code with parameters from Supplementary Eqs.~(S2) and~(S3), the $A$-type and $B$-type walks realize the same six shifts, $\{x,y,xy,x^2,y^2,x^2y^2\}$, which we call basic shift automorphisms. The remaining two non-identity shifts, $xy^2$ and $x^2y$, are products of two basic ones.

We also find redundancies in their logical actions. The logical action of $\Auto(x^iy^j)$ depends only on $i+j \bmod 3$: $\Auto(y)$ and $\Auto(x^2y^2)$ act identically to $\Auto(x)$, $\Auto(y^2)$ and $\Auto(xy)$ act identically to $\Auto(x^2)$, and $\Auto(xy^2)$ and $\Auto(x^2y)$ act as the logical identity. 
The eight non-identity shift automorphisms therefore implement only two distinct nontrivial logical gates, $\Auto(x)$ and $\Auto(x^2)$, which generate a cyclic group of order three.

For implementing $\Auto(x)$, we use the $B$-type walk with $B_i=B_2=1$ and $B_j=B_3=x^2$, so that $B_iB_j^{\top}=x$: the $L$ qubits first move along the $B_2$ edges and return along the $B_3$ edges, while the $R$ qubits first move along the $B_3$ edges and return along the $B_2$ edges (Fig.~\ref{fig:autofold}\textbf{a}).
For implementing $\Auto(x^2)$, we perform the same walk in reverse, i.e., $B_i=B_3=x^2$ and $B_j=B_2=1$ (Fig.~\ref{fig:autofold}\textbf{b}).
In our experiment, we decompose each SWAP gate into three layers of CZ gates interleaved with Hadamard gates for implementation.

We now analyze how $\Auto(x)$ and $\Auto(x^2)$ act as logical gates on the $[[18,4,4]]$ BB code.
For example, the action of $\Auto(x)$ on the logical operator $\bar{X}_1$ is given by:
\begin{equation}
\begin{aligned}
&\Auto(x)\bar{X}_1\Auto(x)^{\dagger}\\
&\quad=\Auto(x)X(f_1,0)\Auto(x)^{\dagger} \\
&\quad= X(xf_1,0),
\end{aligned}
\end{equation}
where $X(xf_1,0)$ is logically equivalent to $\bar{X}_1\bar{X}_2$ modulo the stabilizer group. The action of $\Auto(x)$ on $\bar{Z}_1$ is:
\begin{equation}
\begin{aligned}
&\Auto(x)\bar{Z}_1\Auto(x)^{\dagger}\\
&\quad=\Auto(x)Z(h_1^{\top},g_1^{\top})\Auto(x)^{\dagger} \\
&\quad= Z(xh_1^{\top},xg_1^{\top}),
\end{aligned}
\end{equation}
where $Z(xh_1^{\top},xg_1^{\top})$ is logically equivalent to $\bar{Z}_2$ modulo the stabilizer group.
The action of $\Auto(x^2)$ on the logical operator $\bar{X}_1$ is given by:
\begin{equation}
\begin{aligned}
&\Auto(x^2)\bar{X}_1\Auto(x^2)^{\dagger}\\
&\quad=\Auto(x^2)X(f_1,0)\Auto(x^2)^{\dagger} \\
&\quad= X(x^2f_1,0) \\
&\quad= \bar{X}_2 ,
\end{aligned}
\end{equation}
where we used $x^2f_1=y^2f_1$. The action of $\Auto(x^2)$ on $\bar{Z}_1$ is given by:
\begin{equation}
\begin{aligned}
&\Auto(x^2)\bar{Z}_1\Auto(x^2)^{\dagger}\\
&\quad=\Auto(x^2)Z(h_1^{\top},g_1^{\top})\Auto(x^2)^{\dagger} \\
&\quad= Z(x^2h_1^{\top},x^2g_1^{\top}),
\end{aligned}
\end{equation}
where $Z(x^2h_1^{\top},x^2g_1^{\top})$ is logically equivalent to $\bar{Z}_1\bar{Z}_2$ modulo the stabilizer group.
A similar analysis can be performed for the logical action on other logical Pauli operators. We summarize these transformations for $\Auto(x)$ and $\Auto(x^2)$ in the logical Pauli transformation table shown in Extended Data Tab.~\ref{tab:logical_pauli_transfer_automorphism}.

To explicitly illustrate the logical action of $\Auto(x)$ and $\Auto(x^2)$, we provide their equivalent logical quantum circuits in Fig.~\ref{fig:overview}\textbf{d}.
These logical circuits, composed of logical SWAP and logical CNOT gates, implement the same logical action as $\Auto(x)$ and $\Auto(x^2)$, respectively.

\vspace{2mm}
\noindent\textbf{\boldmath Fold-$H$ logical gate} \\
In ref.~\cite{Bravyi2024Highthreshold}, a logical gate based on the ZX duality of BB codes is constructed by swapping $q(L;\alpha)$ with $q(R;\alpha^{\top})$ for all $\alpha\in\mathcal{M}$ and then applying Hadamard gates to all data qubits. In general, a permutation of the data qubits that maps the $X$-type stabilizers onto the $Z$-type stabilizers is called a ZX duality, and combined with the transversal Hadamard gate it yields a logical gate. A ZX duality $\tau$ that is an involution, i.e., $\tau^2=\mathrm{id}$, so that it only exchanges pairs of data qubits and leaves the others unchanged, is called a fold, and the resulting gate is called a fold-transversal Hadamard gate~\cite{Breuckmann2024Fold,Eberhardt2024Logical}. For a fold $\tau$, we write
\begin{equation}
\text{fold-}H=\Trans(H)\,P_{\tau},
\label{eq:fold_gate}
\end{equation}
where $P_{\tau}$ exchanges the data qubits paired by $\tau$. The two factors commute. Since $P_{\tau}$ is implemented with SWAP gates, this gate is not transversal, and we call it the fold-$H$ gate.

In particular, the permutation $q(L;\alpha)\leftrightarrow q(R;\alpha^{\top})$ of ref.~\cite{Bravyi2024Highthreshold} is a fold. On the Tanner graph of the $[[18,4,4]]$ BB code, however, it is costly. For three of its nine pairs, $q(L;xy)\leftrightarrow q(R;x^2y^2)$, $q(L;x^2y^2)\leftrightarrow q(R;xy)$, and $q(L;xy^2)\leftrightarrow q(R;x^2y)$, the two data qubits share no check. Each of these qubits has to traverse four edges of the Tanner graph, so any implementation with SWAP gates between data and check qubits requires at least four layers of SWAP gates.

We use a different fold that can be implemented with a single length-$2$ walk.
Besides the $9$ check operators, the stabilizer group contains $9$ further stabilizers of weight $6$, for example $X(q(L;[0,4,8]),q(R;[0,4,8]))$. Every permutation of the data qubits that maps this set of $18$ weight-$6$ stabilizers to itself preserves the stabilizer group. We choose the involution $\tau$ that exchanges the six pairs
\begin{equation}
\begin{aligned}
&q(L;0)\leftrightarrow q(R;1), &\qquad& q(L;2)\leftrightarrow q(R;6),\\
&q(L;5)\leftrightarrow q(R;3), && q(L;4)\leftrightarrow q(R;2),\\
&q(L;7)\leftrightarrow q(R;8), && q(L;6)\leftrightarrow q(R;4),
\end{aligned}
\label{eq:fold_pairs}
\end{equation}
and leaves $q(L;[1,3,8])$ and $q(R;[0,5,7])$ unchanged. In the monomial notation, $\tau$ exchanges $q(L;\alpha)$ with $q(R;y\alpha)$ for $\alpha\in\{1,xy^2,x^2y\}$ (left column) and $q(L;\alpha)$ with $q(R;x^2y\alpha)$ for $\alpha\in\{y^2,xy,x^2\}$ (right column).
The two data qubits of each pair share a check; we assign the checks $0$, $5$, and $7$ to the pairs in the left column and the checks $8$, $1$, and $3$ to those in the right column. Each of these six checks contains two of the pairs, and its other two qubits are fixed by $\tau$, so it is mapped to itself. The checks $2$, $4$, and $6$ are mapped to the weight-$6$ stabilizers given by the products of the checks $\{2,5,8\}$, $\{1,4,7\}$, and $\{0,3,6\}$, respectively. Hence $\tau$ preserves the stabilizer group.

\textit{Physical implementation.}
For each check $f$ assigned to a pair in Eq.~\eqref{eq:fold_pairs}, we denote this pair by $(q(L;a_f),\allowbreak q(R;b_f))$. Both qubits of the pair are coupled to the check qubits $q(X;f)$ and $q(Z;f)$, so $P_{\tau}$ is realized by one length-$2$ walk that uses the check qubits of the checks $f\in\mathcal{F}=\{0,1,3,5,7,8\}$ as intermediate stations (Fig.~\ref{fig:autofold}\textbf{c}):
\begin{itemize}
\item Step $1$: for all $f\in\mathcal{F}$, swap $q(L;a_f)$ with $q(Z;f)$ and $q(R;b_f)$ with $q(X;f)$;
\item Step $2$: for all $f\in\mathcal{F}$, swap $q(Z;f)$ with $q(R;b_f)$ and $q(X;f)$ with $q(L;a_f)$.
\end{itemize}
Each step consists of $12$ parallel SWAP gates. The six fixed data qubits idle, and the check qubits of the checks $2$, $4$, and $6$ are not used. As for the shift automorphisms, we decompose each SWAP gate into three layers of CZ gates interleaved with Hadamard gates, so the walk takes six layers of CZ gates. Afterward, we apply the transversal Hadamard gate.

\textit{Decoding.}
The $X$-type ($Z$-type) check $f$ measured after the gate corresponds to the $Z$-type ($X$-type) stabilizer on the image of its support under $\tau$ before the gate. For $f\in\mathcal{F}$, this is the check $f$ itself. For $f=2$, $4$, and $6$, it is the product of the checks $\{2,5,8\}$, $\{1,4,7\}$, and $\{0,3,6\}$, respectively. As for the transversal $H$ gate, the corresponding detectors compare checks of different types.

We now analyze how fold-$H$ acts on the logical qubits of the $[[18,4,4]]$ BB code. For instance, $\tau$ maps the support of $\bar{X}_1$ onto that of $\bar{Z}_4$, so that
\begin{equation}
\begin{aligned}
&\text{fold-}H\,\bar{X}_1\,(\text{fold-}H)^{\dagger}\\
&\quad=\Trans(H)\,X(q(R;[1,2,3,4,6,8]))\Trans(H)^{\dagger}\\
&\quad=Z(q(R;[1,2,3,4,6,8]))\\
&\quad=\bar{Z}_4 .
\end{aligned}
\end{equation}
Since $\tau$ is an involution, fold-$H$ also maps $\bar{Z}_4$ to $\bar{X}_1$. The action on $\bar{Z}_1$ is given by
\begin{equation}
\begin{aligned}
&\text{fold-}H\,\bar{Z}_1\,(\text{fold-}H)^{\dagger}\\
&\quad=\Trans(H)\,Z(q(L;[3,8]),q(R;[0,1,2,6]))\\
&\qquad\;\Trans(H)^{\dagger}\\
&\quad=X(q(L;[3,8]),q(R;[0,1,2,6])),
\end{aligned}
\end{equation}
which is logically equivalent to $\bar{X}_1\bar{X}_2\bar{X}_4$ modulo the stabilizer group.
We summarize the complete set of transformations in the logical Pauli transformation table shown in Extended Data Tab.~\ref{tab:logical_pauli_transfer_fold}. In addition, we provide the equivalent logical quantum circuit in Fig.~\ref{fig:overview}\textbf{d}. It consists of a logical CNOT gate with control $\Lq{2}$ and target $\Lq{1}$, a logical CNOT gate with control $\Lq{4}$ and target $\Lq{2}$, a logical SWAP gate between $\Lq{1}$ and $\Lq{4}$, and logical $H$ gates on all four logical qubits.

Together with the transversal logical gates and $\Auto(x)$, it generates $144$ distinct logical Clifford operations up to logical Pauli operators. This order of $144$ arises from $6 \times 24$, as the transversal gates form a group of order $6$, while $\Auto(x)$ and $P_{\tau}$ generate a group isomorphic to $S_4$ that commutes with the former and intersects it trivially.

\vspace{2mm}
\noindent\textbf{Logical GHZ and Bell state preparation} \\
We can utilize the implementable logical gates on the $[[18,4,4]]$ BB code to prepare logical entangled states, such as logical GHZ states and logical Bell states.
For instance, the transversal $H$ gate can be employed to generate a logical GHZ state. We begin by initializing the four logical qubits into the state $\ket{{+}000}_{\rm L}$. Upon applying the transversal $H$ gate, we obtain:
\begin{equation}
\Trans(H)
\ket{{+}000}_{\rm L} = \ket{{+}}_{\rm L}\frac{\ket{{+}{+}{+}}_{\rm L}+\ket{{-}{-}{-}}_{\rm L}}{\sqrt{2}} ,
\end{equation}
thereby preparing a three-logical-qubit GHZ state $(\ket{{+}{+}{+}}_{\rm L}+\ket{{-}{-}{-}}_{\rm L})/\sqrt{2}$.
To prepare the logical state $\ket{{+}000}_{\rm L}$, we prepare the physical data qubits as follows:
\begin{itemize}
\item $q(L;2)$ and $q(L;7)$ are initialized in the $\ket{{+}}$ state;
\item The pairs $(q(L;0), q(L;6))$ and $(q(L;4), q(L;5))$ are each prepared in the Bell state $(\ket{00}+\ket{11})/\sqrt{2}$. Due to connectivity constraints, we first prepare $(q(Z;6), q(L;6))$ in the Bell state and then swap $q(Z;6)$ with $q(L;0)$; similarly, we prepare $(q(X;5), q(L;5))$ in the Bell state and then swap $q(X;5)$ with $q(L;4)$;
\item All remaining data qubits are initialized in the $\ket{0}$ state.
\end{itemize}
This configuration ensures that the initial data qubit state is stabilized by the logical Pauli operators $\bar{X}_1$, $\bar{Z}_2$, $\bar{Z}_3$, and $\bar{Z}_4$.
Subsequently, executing a single QEC cycle yields the target logical state $\ket{{+}000}_{\rm L}$.

The transversal $H$ gate can also be employed to generate a logical Bell state. We begin by initializing the four logical qubits into the state $\ket{000{+}}_{\rm L}$. Upon applying the transversal $H$ gate, we obtain:
\begin{equation}
\Trans(H)
\ket{000{+}}_{\rm L} = \frac{\ket{00}_{\rm L}+\ket{11}_{\rm L}}{\sqrt{2}}\ket{{+}{+}}_{\rm L} ,
\end{equation}
thereby preparing a Bell state on the first and second logical qubits. To prepare the logical state $\ket{000{+}}_{\rm L}$, we prepare
the physical data qubits as follows:
\begin{itemize}
\item $q(L;2)$ and $q(R;2)$ are initialized in the $\ket{{+}}$ state;
\item The pairs $(q(R;0), q(R;8))$ and $(q(R;3), q(R;7))$ are each prepared in the Bell state. Due to connectivity constraints, we first prepare $(q(X;2), q(R;8))$ in the Bell state and then swap $q(X;2)$ with $q(R;0)$; similarly, we prepare $({q(Z;6)}, q(R;3))$ in the Bell state and then swap ${q(Z;6)}$ with $q(R;7)$;
\item All remaining data qubits are initialized in the $\ket{0}$ state.
\end{itemize}
This configuration ensures that the initial data qubit state is stabilized by the logical Pauli operators $\bar{X}_4$, $\bar{Z}_2$, and $\bar{Z}_3$.
We note that the initial state is not stabilized by $\bar{Z}_1$; rather, it is stabilized by the product $\bar{Z}_1\cdot \mathcal{S}^{\prime}$, where $\mathcal{S}^{\prime}=Z(q(L;[0,2,3]), q(R;[0,1,6]))$ is a $Z$-type check operator. Specifically: 
\begin{equation} 
\bar{Z}_1 \cdot \mathcal{S}^{\prime} = Z(q(L;[4,8]), q(R;[1,6])) . 
\end{equation}
After executing a single QEC cycle, the check $\mathcal{S}^{\prime}$ is measured, yielding a random outcome $s^{\prime}=\pm1$. We account for this outcome in software: the data qubits used for $\bar{X}_1\bar{X}_2$ in Extended Data Tab.~\ref{tab:entangled_stabilizers} form the support of $\bar{Z}_1\mathcal{S}^{\prime}\bar{Z}_2\bar{Z}_3$, whose parity is $+1$ for either outcome.

The initializations of $\ket{{+}000}_{\rm L}$ and $\ket{000{+}}_{\rm L}$ are not fault-tolerant. No $X$-type check is deterministic in the first QEC cycle, so a single $Z$ error before the first cycle on any of the six data qubits in the support of $\bar{X}_1$ (for $\ket{{+}000}_{\rm L}$) or $\bar{X}_4$ (for $\ket{000{+}}_{\rm L}$) flips this logical operator without being detected.

\vspace{2mm} 
\noindent\textbf{Benchmarking of transversal logical gates} \\
The traditional method relying on logical process tomography to benchmark the logical error of transversal gates presents significant challenges. This method requires the ability to prepare and measure all Pauli basis states. However, our current experiment cannot fault-tolerantly prepare and measure $Y$-basis states for the $[[18,4,4]]$ BB code. Consequently, the logical state preparation and measurement errors may be comparable to the logical gate error itself, confounding the benchmark.
Ref.~\cite{Lacroix2025Scaling} utilized logical randomized benchmarking to characterize the average error of transversal Clifford gates for a distance-three color code.
The protocol generates sequences of $m$ randomly chosen Clifford gates, interleaved with QEC cycles, followed by a Clifford recovery gate that returns the logical qubit to the initial state $\ket{0}_{\rm L}$.
The additional error per Clifford gate is obtained by comparing the decay of the fidelity with $m$ to that of a reference experiment without Clifford gates. A single decay parameter suffices because, on the distance-three color code, the transversal gates realize the full single-qubit logical Clifford group, which is a unitary 2-design: averaging over random sequences reduces the noise to a depolarizing channel~\cite{Magesan2011Scalable}.

This argument does not carry over to the $[[18,4,4]]$ BB code. As shown above, the transversal Pauli gates act as the logical identity, and the $24$ transversal gates realize only the six logical operations of $G\cong S_3$. This group contains no nontrivial logical Pauli operator and is far from a unitary 2-design. In general, the survival probability of $\ket{0000}_{\rm L}$ contains $15$ exponentials with different decay rates. We therefore analyze the decay of each logical parity separately and use three reference experiments to remove the contribution of the QEC cycles.

\textit{Experiments.} All experiments use the same QEC cycle with the fixed CZ schedule of Supplementary Tab.~S1.
\begin{enumerate}[label=(\roman*),widest=iii]
\item \textit{Interleaved randomized benchmarking (IRB).} We prepare $\ket{0000}_{\rm L}$ and perform one QEC cycle (Fig.~\ref{fig:transversal}\textbf{a}). In each of the following $m$ steps, we apply a transversal gate $g_k$, drawn uniformly at random from the $24$ transversal single-qubit Clifford gates, followed by one QEC cycle. Finally, we apply the recovery gate $(g_m\cdots g_1)^{-1}$, which is itself one of the $24$ transversal gates, and measure all data qubits in the $Z$ basis immediately afterward. A sequence of length $m$ thus contains $m+1$ QEC cycles. We use $m=1,\dots,5$, with $20$ random sequences for each $m$ and more than $5{,}000$ shots per sequence after leakage rejection.
\item \textit{$Z$- and $X$-references.} We prepare $\ket{0000}_{\rm L}$ or $\ket{{+}{+}{+}{+}}_{\rm L}$, perform $N=2,\dots,6$ QEC cycles, and measure all data qubits in the $Z$ or $X$ basis, respectively (Fig.~\ref{fig:transversal}\textbf{a}).
\item \textit{M-reference.} We prepare $\ket{0000}_{\rm L}$, perform one QEC cycle (Fig.~\ref{fig:transversal}\textbf{a}), apply the transversal $HSH$ gate, perform $N$ QEC cycles, apply the inverse transversal gate $(HSH)^{-1}$, and measure all data qubits in the $Z$ basis immediately afterward ($N=1,\dots,5$). Here, M refers to the mixed member of each orbit defined below.
\end{enumerate}

\textit{Analysis.} 
We assume that the logical noise of each QEC cycle and of each transversal gate is a Pauli channel, which is a good approximation after error correction~\cite{Beale2018Quantum}, and that it is the same in every step.
For each experiment, we decode the four logical qubits and compute the expectation values of the $15$ logical parities $\bar{Z}^{(J)}=\prod_{i\in J}\bar{Z}_i$, where $J$ ranges over the nonempty subsets of $\{1,2,3,4\}$. For IRB, we average over the random sequences and fit
\begin{equation}
\langle\bar{Z}^{(J)}\rangle(m)=A_J f_J^{\,m}
\label{eq:rb_parity}
\end{equation}
separately for each $J$, instead of fitting the survival probability.
To see why each parity decays as a single exponential, let $h_k=g_k\cdots g_1$. After step $k$, the information on $\bar{Z}^{(J)}$ is stored in the logical Pauli operator $P_k=h_k\bar{Z}^{(J)} h_k^{\dagger}$, and only errors that anticommute with $P_k$ flip the final value of $\bar{Z}^{(J)}$. Under $G$, $P_k$ stays, up to a sign, within an orbit of three logical Pauli operators: $\bar{Z}^{(J)}$ itself, an $X$-type operator $\bar{X}^{(J)}$, and a mixed operator $\bar{M}^{(J)}$ that contains both $X$- and $Z$-type factors. The operators $\bar{X}^{(J)}$ and $\bar{M}^{(J)}$ are the images of $\bar{Z}^{(J)}$ under the transversal $H$ and $HSH$, respectively, and follow from Extended Data Tab.~\ref{tab:logical_pauli_transfer}; for example, the orbit of $\bar{Z}_1$ is $\{\bar{Z}_1,\bar{X}_3,\bar{Z}_1\bar{X}_3\}$. All $15$ orbits are listed in Extended Data Tab.~\ref{tab:orbits}. Because the gates are drawn uniformly at random, $P_1,\dots,P_m$ are independent and uniformly distributed over the orbit. Under this assumption, Eq.~\eqref{eq:rb_parity} therefore holds with
\begin{equation}
f_J=\frac{1}{3}\left[\lambda\big(\bar{Z}^{(J)}\big)+\lambda\big(\bar{X}^{(J)}\big)+\lambda\big(\bar{M}^{(J)}\big)\right],
\end{equation}
where $\lambda(P)=1-2p_P$ is the Pauli fidelity of the logical noise of one step (a transversal gate followed by a QEC cycle) and $p_P$ is the probability that this noise anticommutes with $P$. State-preparation and measurement errors enter only through $A_J$.

To remove the QEC-cycle contribution, we measure the per-cycle Pauli fidelities of all three members of each orbit: $a_J$ from the decay of $\bar{Z}^{(J)}$ in the $Z$-reference, $b_J$ from the decay of $\bar{X}^{(J)}$ in the $X$-reference, and $c_J$ from the decay of $\bar{Z}^{(J)}$ in the M-reference. In the M-reference, the transversal $HSH$ gate exchanges $\bar{Z}^{(J)}$ and $\bar{M}^{(J)}$ for every $J$, so that during the $N$ QEC cycles the information on $\bar{Z}^{(J)}$ is stored in $\bar{M}^{(J)}$ and $\langle\bar{Z}^{(J)}\rangle(N)\propto c_J^{N}$. If the gate noise has the same Pauli fidelity $\gamma_J$ for the three members of an orbit, then $f_J=\gamma_J f_J^{\rm ref}$ with $f_J^{\rm ref}=(a_J+b_J+c_J)/3$. We therefore define the logical fidelity and infidelity of the transversal gates as
\begin{equation}
F_{\rm t}=\frac{1}{15}\sum_{J}\frac{f_J}{f_J^{\rm ref}},\qquad r_{\rm t}=1-F_{\rm t}.
\label{eq:F_gate}
\end{equation}

The quantity $r_{\rm t}$ is the average Pauli infidelity of the transversal-gate noise over the $45$ logical Pauli operators in the $15$ orbits. With fault-tolerant preparation of $\ket{0000}_{\rm L}$ or $\ket{{+}{+}{+}{+}}_{\rm L}$, the transversal logical gates, and transversal $Z$- or $X$-basis readout, these $45$ operators are the only accessible logical Pauli operators among the $255$ non-identity ones. The average gate fidelity of the four-qubit logical channel, which depends on all $255$ Pauli fidelities, therefore cannot be measured. 

\textit{Decoding.} For the transversal gates that contain an $S$ factor ($S$, $HS$, $SH$ or $HSH$), the checks of one type measured after the gate correspond to products of $X$- and $Z$-type checks before the gate. For example, after the transversal $S$, each $X$-type check corresponds, up to a sign, to the product of the $X$- and $Z$-type checks on the same qubits before the gate. Because this couples the $X$- and $Z$-type syndromes, these experiments are decoded with XYZ-decoding. In addition, the $Z$-type checks obtained from the final data-qubit measurement are propagated back through the recovery gate and compared with the corresponding checks, or products of checks, of the last QEC cycle.

\vspace{2mm}
\noindent\textbf{\boldmath Benchmarking of automorphism and fold-$H$ gates} \\
For $\Auto(x)$, $\Auto(x^2)$, and fold-$H$, we use a simple benchmark in which each gate is applied once. Each of these gates maps logical Pauli operators of one type onto logical Pauli operators of a single type (Extended Data Tabs.~\ref{tab:logical_pauli_transfer_automorphism} and~\ref{tab:logical_pauli_transfer_fold}): the shift automorphisms preserve the $X$ and $Z$ types, and fold-$H$ exchanges them. Each of the $16$ logical $Z$-basis states and $16$ logical $X$-basis states of the four logical qubits is therefore mapped onto a logical basis state, which a transversal readout identifies deterministically in the absence of errors. We prepare all $32$ input states and compare the measured logical outputs with the ideal ones.

\textit{Experiments.} For a gate $U$ and a bit string $\mathbf{s}=(s_1,s_2,s_3,s_4)$, we
\begin{enumerate}[label=(\roman*),widest=iii]
\item initialize the data qubits in the product state that encodes the logical state with $\bar{Z}_i=(-1)^{s_i}$ ($Z$-basis input) or $\bar{X}_i=(-1)^{s_i}$ ($X$-basis input) for $i=1,\dots,4$, as described in Supplementary Sec.~2.2;
\item perform one QEC cycle;
\item apply $U$;
\item measure all data qubits immediately afterward, in the basis of the input for the shift automorphisms and in the other basis for fold-$H$.
\end{enumerate}

After decoding, we obtain the corrected logical outcomes $\mathbf{o}=(o_1,o_2,o_3,o_4)$, where $(-1)^{o_i}$ is the measured value of $\bar{Z}_i$ or $\bar{X}_i$. The ideal outcomes $\mathbf{t}=T_U(\mathbf{s})$ follow from Extended Data Tabs.~\ref{tab:logical_pauli_transfer_automorphism} and~\ref{tab:logical_pauli_transfer_fold} and are listed in Extended Data Tab.~\ref{tab:truth_tables}. 
As a reference, we perform the same experiment without step (iii), for which $\mathbf{t}=\mathbf{s}$.

\textit{Analysis.} For each gate $U$, input basis $\mu\in\{Z,X\}$, and $4$-bit input string $\mathbf{s}$, we compute the success probability $p_{\mu}(\mathbf{s})=\Pr\big(\mathbf{o}=T_U(\mathbf{s})\,\big|\,\mathbf{s},\mu\big)$ that all four decoded logical outcomes agree with the ideal output, and likewise $p_{{\rm ref},\mu}(\mathbf{s})=\Pr(\mathbf{o}=\mathbf{s}\mid \mathbf{s},\mu)$ for the reference experiment without a gate. To isolate the error introduced by the gate from state-preparation, QEC-cycle, and readout errors, we compute the reference-corrected fidelity for each input state:
\begin{equation}
F_{\mu}(\mathbf{s})=\frac{p_{\mu}(\mathbf{s})}{p_{{\rm ref},\mu}(\mathbf{s})}.
\label{eq:classical_fidelity}
\end{equation}

We define the effective gate fidelity $F_{\rm g}$ as the average of the reference-corrected fidelities over all $32$ logical basis inputs, and the corresponding effective logical error per logical qubit as $\epsilon_{\rm g}$:
\begin{equation}
F_{\rm g}=\frac{1}{32}\sum_{\mu\in\{Z,X\}}\sum_{\mathbf{s}} F_{\mu}(\mathbf{s}), \qquad \epsilon_{\rm g}=1-F_{\rm g}^{1/4}.
\label{eq:delta_gate}
\end{equation}
Uncertainties on $F_{\mu}(\mathbf{s})$, $F_{\rm g}$, and $\epsilon_{\rm g}$ are obtained by standard error propagation from the binomial standard errors of $p_{\mu}(\mathbf{s})$ and $p_{{\rm ref},\mu}(\mathbf{s})$.

For decoding, the checks computed from the final data-qubit outcomes are compared with the corresponding checks, or products of checks, of the QEC cycle before the gate. For $\Auto(x)$, the check $\beta$ after the gate corresponds to the check $x^2\beta$ of the same type; for  $\Auto(x^2)$, the check $\beta$ after the gate corresponds to the check $x\beta$ of the same type. The random values of the checks of the other type in the first QEC cycle correspond to a Pauli frame that commutes with the final readout and therefore do not affect the logical outcomes.

\vspace{2mm}
\noindent\textbf{Benchmarking of logical GHZ and Bell states} \\
We characterize the logical GHZ and Bell states by measuring their logical stabilizers. Each state is prepared as described above (``Logical GHZ and Bell state preparation''), and all data qubits are measured immediately after the logical gate. A transversal readout gives only logical operators of one type, so each state is measured in two settings, one with $Z$-basis readout and one with $X$-basis readout. The GHZ state $\Trans(H)\ket{{+}000}_{\rm L}$ is formed by the logical qubits $\Lq{2}$, $\Lq{3}$, and $\Lq{4}$, while $\Lq{1}$ is in $\ket{{+}}_{\rm L}$. We measure its logical stabilizers $\bar{X}_2\bar{X}_3$, $\bar{X}_3\bar{X}_4$, and their product $\bar{X}_2\bar{X}_4$ with the $X$-basis readout and $\bar{Z}_2\bar{Z}_3\bar{Z}_4$ with the $Z$-basis readout. The logical Bell state $\Trans(H)\ket{000{+}}_{\rm L}$ is formed by $\Lq{1}$ and $\Lq{2}$, and we measure $\bar{X}_1\bar{X}_2$ and $\bar{Z}_1\bar{Z}_2$.

After decoding, each logical stabilizer is evaluated as the parity of the corrected outcomes of the data qubits listed in Extended Data Tab.~\ref{tab:entangled_stabilizers}. The ideal value of each parity is $+1$, which we confirmed with noiseless simulations. 

In every shot, we record whether all logical stabilizers measured in the given setting equal $+1$; the resulting probabilities are $p_X=\langle P_X\rangle$ and $p_Z=\langle P_Z\rangle$ for the $X$- and $Z$-basis settings, where $P_X$ ($P_Z$) is the projector onto the $+1$ eigenspace of the $X$-type ($Z$-type) stabilizers of the target state. Since $P_X$ and $P_Z$ commute, the projector onto the target logical state is their product $P_XP_Z$, which satisfies $P_X+P_Z-1\le P_XP_Z\le P_X$ and $P_XP_Z\le P_Z$, where $A\leq B$ means that $B-A$ is positive semidefinite. The fidelity $F$ of the logical qubits that form the target state is therefore bounded by
\begin{equation}
p_X+p_Z-1\le F\le\min(p_X,p_Z).
\label{eq:entangled_fidelity}
\end{equation}
For the Bell state, $p_X=(1+\langle\bar{X}_1\bar{X}_2\rangle)/2$ and $p_Z=(1+\langle\bar{Z}_1\bar{Z}_2\rangle)/2$, so that the lower bound equals $(\langle\bar{X}_1\bar{X}_2\rangle+\langle\bar{Z}_1\bar{Z}_2\rangle)/2$. 
For the GHZ state, $p_Z=(1+\langle\bar{Z}_2\bar{Z}_3\bar{Z}_4\rangle)/2$, whereas $p_X=(1+\langle\bar{X}_2\bar{X}_3\rangle+\langle\bar{X}_3\bar{X}_4\rangle+\langle\bar{X}_2\bar{X}_4\rangle)/4$ has to be evaluated from the joint outcomes of each shot. 
The fidelity of any separable two-qubit state with a Bell state, and of any biseparable three-qubit state with a GHZ state, is at most $1/2$. 
A lower bound above $1/2$ thus certifies logical entanglement for the Bell state and three-partite logical entanglement for the GHZ state~\cite{Toth2005Detecting,Guhne2009Entanglement}. 
The exact fidelity also involves the stabilizers that contain $\bar{Y}$ factors, such as $-\bar{Y}_1\bar{Y}_2$ for the Bell state, which cannot be measured fault-tolerantly.

\vspace{2mm}
\noindent\textbf{Simulations and error budget}\par\nobreak
\noindent
We simulate the experimental memory circuits with Stim~\cite{Gidney2021Stim}, adopting the same circuit-level noise model and calibrated error probabilities used by the decoder. To construct the error budget, we remove one error source at a time from the noise model and recompute the logical error rate per logical qubit per cycle; the resulting reduction relative to the full model, normalized across all error sources, gives the relative contribution of each mechanism.
The logical error budget shown in Fig.~\ref{fig:memory}\textbf{e} is averaged over the logical $Z$ and $X$ bases.

\vspace{.6cm}
\noindent\textbf{\large{}Data availability} \\
The data presented in the figures and that support the other findings of this study will be made publicly available for download on Zenodo upon publication.

\vspace{.6cm}
\noindent\textbf{\large{}Code availability} \\
The data analysis and numerical simulation codes will be made publicly available for download on Zenodo upon publication.

\vspace{.6cm}
\noindent\textbf{\large{}Acknowledgments} \\
{The device was fabricated at the Micro-Nano Fabrication Center of Zhejiang University.  
We acknowledge support from the Quantum Science and Technology-National Science and Technology Major Project (grant nos.~2021ZD0300200 and 2021ZD0302203), 
the National Natural Science Foundation of China (grant nos.~12274368, 92565301, 92365301, 12404570, 12404574, 125B2097, T2225008, and T24B2002),
the Zhejiang Provincial Natural Science Foundation of China (grant no.~LR24A040002),
the Zhejiang Leading Goose (Lingyan) Project (grant no.~2026C02A2004) and the Zhejiang Pioneer (Jianbing) Project (grant no.~2025C01019), the Fundamental and Interdisciplinary Disciplines Breakthrough Plan of the Ministry of Education of China (grant no.~JYB2025XDXM112), the Shanghai Qi Zhi Institute Innovation Program SQZ202318, and the National Key R\&D Program of China (grant no.~2023YFB4502600).
Z.-Z.S., W.L., and D.-L.D. are supported in addition by the Tsinghua University Dushi Program. Z.-Z.S. acknowledges in addition support from the China Postdoctoral Science Foundation (grant no.~2025T180926).
}


\vspace{.3cm}
\noindent\textbf{\large{}Author contributions}  \\
G.L., Z.Z., and Y. Wu carried out the experiments under the supervision of Q.G. and H. Wang. 
G.L. and Y. Wang designed the device under the supervision of Q.G., H.L., and H. Wang.
Y.Z., Q.G., H.L., and Z.C. fabricated the device under the supervision of H. Wang. 
Z.L. provided the theoretical proposal and performed the numerical simulations under the supervision of D.-L.D.
Z.L., Z.-Z.S., W.L., Yixuan Ma, S.J., Q.Y., H.Y., Yinghao Ma, S.G., and D.Y. conducted the theoretical analysis.
All authors contributed to the discussions of the results and the writing of the manuscript.

\vspace{.3cm}
\noindent\textbf{\large{}Competing interests} \\
All authors declare no competing interests.

\clearpage
\onecolumngrid
\renewcommand{\figurename}{Extended Data Fig.}
\renewcommand{\thefigure}{\arabic{figure}}
\setcounter{figure}{0}
\renewcommand{\theHfigure}{ED.\arabic{figure}}
\renewcommand{\tablename}{Extended Data Tab.}
\renewcommand{\thetable}{\arabic{table}}
\setcounter{table}{0}
\renewcommand{\theHtable}{ED.\arabic{table}}
\makeatletter
\setlength{\@fptop}{0pt}\setlength{\@dblfptop}{0pt}
\makeatother

\begin{figure}[t]
\centering
\includegraphics[width=0.62\textwidth]{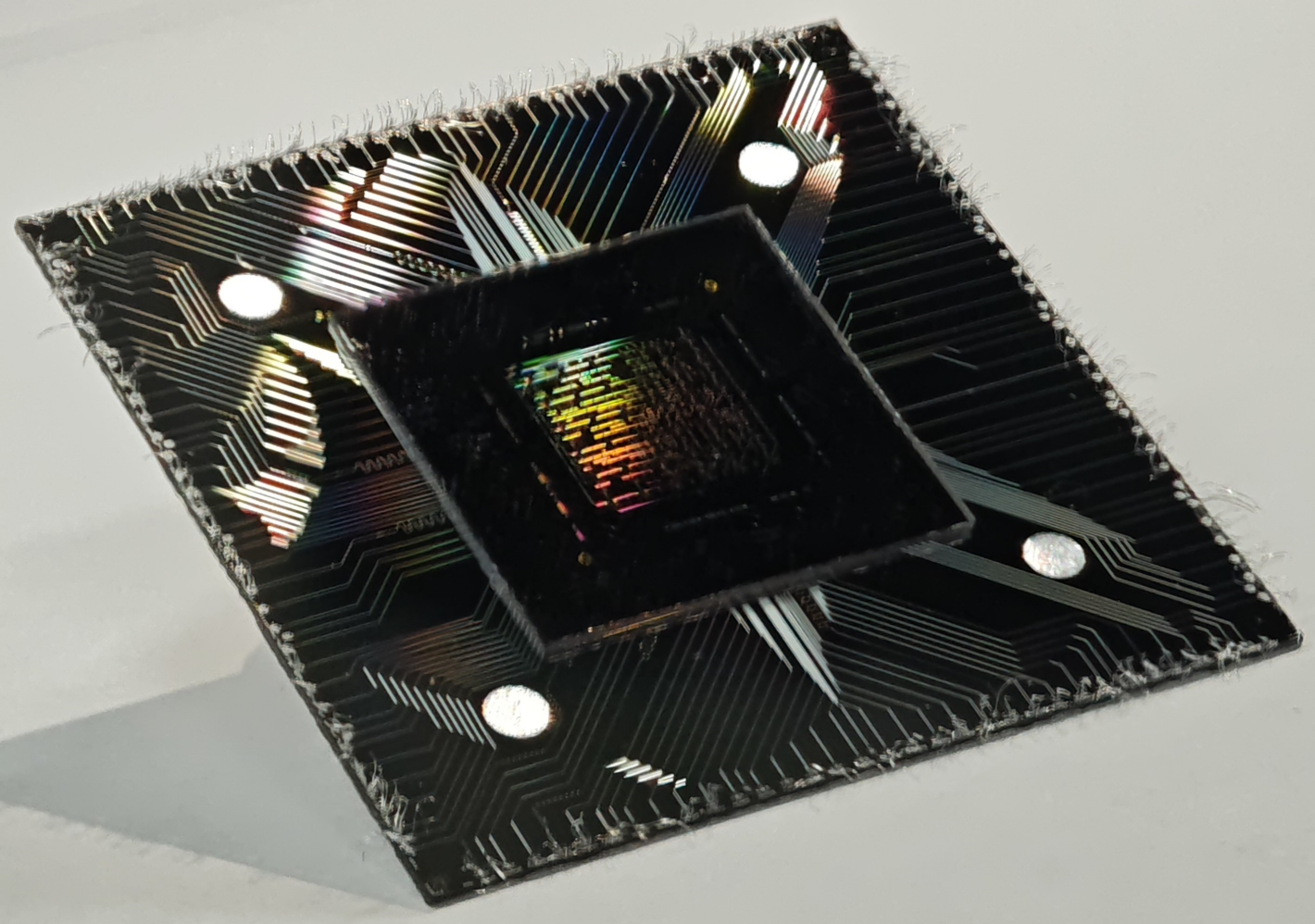}
\caption{\textbf{Photograph of the superconducting processor.}
The processor consists of two chips integrated through flip-chip bonding: the wiring chip, which carries the control lines and routes them to peripheral bond pads, and the qubit chip, which is bonded face down onto the wiring chip through indium bumps.}
\label{fig:device}
\end{figure}

\begin{table}
\centering
\caption{\textbf{Average error probabilities for all quantum operations used for decoding and Pauli simulation.}}
\label{tab:error_rates}
\renewcommand{\arraystretch}{1.8}  
\begin{tabular}{c|c|c}
\hline \hline
\textbf{Quantum operation} & \textbf{Symbol} & \textbf{Error probability} \\
\hline
$H$   & $p_{\text{s}}$ & $9.2 \times 10^{-4}$   \\ \hline
Idle   & $p_{\text{i}}$ & $2.9 \times 10^{-3}$   \\ \hline
DD  & $p_{\text{D}}$ &  $2.57 \times 10^{-2}$ \\ \hline
CZ  & $p_{\text{cz}}$ & $1.05 \times 10^{-2}$   \\ \hline
Readout (check)   & $p_{\text{M}}$ & $2.53 \times 10^{-2}$   \\ \hline
Readout (data)   & $p_{\text{F}}$ & $3.04 \times 10^{-2}$   \\
\hline \hline
\end{tabular}
\end{table}

\begin{table}
\centering
\caption{\textbf{Logical Pauli transformation table for transversal gates.}  Logical action of transversal $H$ and $S$ gates on the logical Pauli operators. For the transversal $S$, the table lists the action of $Z(u)\Trans(S)$ with $u=\{q(R;1),q(R;3),q(R;8)\}$, which preserves the code.}
\label{tab:logical_pauli_transfer}
\renewcommand{\arraystretch}{2}  
\begin{tabular}{
  >{\centering\arraybackslash}p{2.5cm} |
  >{\centering\arraybackslash}p{4cm} |
  >{\centering\arraybackslash}p{4cm}
}
\hline \hline
Logical Pauli & Action of $\Trans(H)$ & Action of $Z(u)\Trans(S)$\\
\hline
$\bar{X}_1$  & $\bar{Z}_2\bar{Z}_3\bar{Z}_4$ & $-\bar{X}_1\bar{Z}_2\bar{Z}_3\bar{Z}_4$   \\ \hline
$\bar{X}_2$  & $\bar{Z}_1\bar{Z}_4$ & $-\bar{X}_2\bar{Z}_1\bar{Z}_4$ \\ \hline
$\bar{X}_3$   & $\bar{Z}_1$ & $-\bar{X}_3\bar{Z}_1$    \\ \hline
$\bar{X}_4$   & $\bar{Z}_1\bar{Z}_2$ & $-\bar{X}_4\bar{Z}_1\bar{Z}_2$    \\ \hline
$\bar{Z}_1$   & $\bar{X}_3$ & $\bar{Z}_1$    \\ \hline
$\bar{Z}_2$   & $\bar{X}_3\bar{X}_4$ & $\bar{Z}_2$    \\ \hline
$\bar{Z}_3$   & $\bar{X}_1\bar{X}_2\bar{X}_4$ & $\bar{Z}_3$    \\ \hline
$\bar{Z}_4$   & $\bar{X}_2\bar{X}_3$ & $\bar{Z}_4$    \\
\hline \hline
\end{tabular}
\end{table}

\begin{table}
\centering
\caption{\textbf{Logical Pauli transformation table for shift-automorphism logical gates.} 
Actions of logical gates based on shift automorphisms $x$ and $x^2$, denoted as $\Auto(x)$ and $\Auto(x^2)$, on the logical Pauli operators.}
\label{tab:logical_pauli_transfer_automorphism}
\renewcommand{\arraystretch}{2}  
\begin{tabular}{
  >{\centering\arraybackslash}p{2.5cm} |
  >{\centering\arraybackslash}p{4cm} |
  >{\centering\arraybackslash}p{4cm}
}
\hline \hline
Logical Pauli & Action of $\Auto(x)$ & Action of $\Auto(x^2)$\\
\hline
$\bar{X}_1$  & $\bar{X}_1\bar{X}_2$ & $\bar{X}_2$   \\ \hline
$\bar{X}_2$  & $\bar{X}_1$ & $\bar{X}_1\bar{X}_2$ \\ \hline
$\bar{X}_3$   & $\bar{X}_3\bar{X}_4$ & $\bar{X}_4$   \\ \hline
$\bar{X}_4$   & $\bar{X}_3$ & $\bar{X}_3\bar{X}_4$    \\ \hline
$\bar{Z}_1$   & $\bar{Z}_2$ & $\bar{Z}_1\bar{Z}_2$    \\ \hline
$\bar{Z}_2$   & $\bar{Z}_1\bar{Z}_2$ & $\bar{Z}_1$    \\ \hline
$\bar{Z}_3$   & $\bar{Z}_4$ & $\bar{Z}_3\bar{Z}_4$    \\ \hline
$\bar{Z}_4$   & $\bar{Z}_3\bar{Z}_4$ & $\bar{Z}_3$    \\
\hline \hline
\end{tabular}
\end{table}

\begin{table}
\centering
\caption{{\textbf{\protect\boldmath Logical Pauli transformation table for the fold-$H$ gate.} Action of fold-$H$ on the logical Pauli operators of the $[[18,4,4]]$ code.}}
\label{tab:logical_pauli_transfer_fold}
\renewcommand{\arraystretch}{2}  
\begin{tabular}{
  >{\centering\arraybackslash}p{2.5cm} |
  >{\centering\arraybackslash}p{6cm} 
}
\hline \hline
Logical Pauli & {Action of fold-$H$} \\
\hline
$\bar{X}_1$  & {$\bar{Z}_4$}    \\ \hline
$\bar{X}_2$  & {$\bar{Z}_2\bar{Z}_4$}  \\ \hline
$\bar{X}_3$   & {$\bar{Z}_3$}    \\ \hline
$\bar{X}_4$   & {$\bar{Z}_1\bar{Z}_2$}   \\ \hline
$\bar{Z}_1$   & {$\bar{X}_1\bar{X}_2\bar{X}_4$}   \\ \hline
$\bar{Z}_2$   & {$\bar{X}_1\bar{X}_2$}  \\ \hline
$\bar{Z}_3$   & {$\bar{X}_3$}   \\ \hline
$\bar{Z}_4$   & {$\bar{X}_1$}   \\
\hline \hline
\end{tabular}
\end{table}

\begin{table}[t]
\centering
\caption{\textbf{Data qubits used to evaluate the logical stabilizers of the logical states.} For each logical stabilizer, the readout basis, the data qubits whose decoded outcomes are multiplied, and the stabilizer of the initial physical state are shown. $\mathcal{S}^{\prime}$ is the $Z$-type check operator defined in Methods.}
\label{tab:entangled_stabilizers}
\renewcommand{\arraystretch}{1.6}
\begin{tabular}{c|c|c|c|c}
\hline \hline
State & Readout & Stabilizer & Data qubits & Initial stabilizer\\
\hline
\multirow{3}{*}{$\Trans(H)\ket{{+}000}_{\rm L}$} & $X$ & $\bar{X}_2\bar{X}_3$ & $q(R;[1,2,3,4,6,8])$ & $\bar{Z}_4$\\
 & $X$ & $\bar{X}_3\bar{X}_4$ & $q(L;[0,1,4,5,6])$, $q(R;1)$ & $\bar{Z}_2$\\
 & $Z$ & $\bar{Z}_2\bar{Z}_3\bar{Z}_4$ & $q(L;[0,2,4,5,6,7])$ & $\bar{X}_1$\\
\hline
\multirow{2}{*}{$\Trans(H)\ket{000{+}}_{\rm L}$} & $X$ & $\bar{X}_1\bar{X}_2$ & $q(L;[0,1,5,6,8])$, $q(R;[0,1,3,5,6,7,8])$ & $\bar{Z}_1\mathcal{S}^{\prime}\bar{Z}_2\bar{Z}_3$\\
 & $Z$ & $\bar{Z}_1\bar{Z}_2$ & $q(L;2)$, $q(R;[0,2,3,7,8])$ & $\bar{X}_4$\\
\hline \hline
\end{tabular}
\end{table}

\begin{table}[t]
\centering
\caption{\textbf{\protect\boldmath Orbits of the $15$ logical parities under the transversal logical gates.} Each row lists, up to signs, the three logical Pauli operators of one orbit: $\bar{Z}^{(J)}$ and its images $\bar{X}^{(J)}$ and $\bar{M}^{(J)}$ under $\Trans(H)$ and $\Trans(HSH)$, which follow from Extended Data Tab.~\ref{tab:logical_pauli_transfer}. $\Trans(H)$ exchanges the first two columns, and $Z(u)\Trans(S)$ exchanges the last two.}
\label{tab:orbits}
\renewcommand{\arraystretch}{1.5}
\begin{tabular}{c|c|c}
\hline \hline
$Z$-type member $\bar{Z}^{(J)}$ & $X$-type member $\bar{X}^{(J)}$ & Mixed member $\bar{M}^{(J)}$\\
\hline
$\bar{Z}_1$ & $\bar{X}_3$ & $\bar{Z}_1\bar{X}_3$\\
$\bar{Z}_2$ & $\bar{X}_3\bar{X}_4$ & $\bar{Z}_2\bar{X}_3\bar{X}_4$\\
$\bar{Z}_3$ & $\bar{X}_1\bar{X}_2\bar{X}_4$ & $\bar{X}_1\bar{X}_2\bar{Z}_3\bar{X}_4$\\
$\bar{Z}_4$ & $\bar{X}_2\bar{X}_3$ & $\bar{X}_2\bar{X}_3\bar{Z}_4$\\
\hline
$\bar{Z}_1\bar{Z}_2$ & $\bar{X}_4$ & $\bar{Z}_1\bar{Z}_2\bar{X}_4$\\
$\bar{Z}_1\bar{Z}_3$ & $\bar{X}_1\bar{X}_2\bar{X}_3\bar{X}_4$ & $\bar{Y}_1\bar{X}_2\bar{Y}_3\bar{X}_4$\\
$\bar{Z}_1\bar{Z}_4$ & $\bar{X}_2$ & $\bar{Z}_1\bar{X}_2\bar{Z}_4$\\
$\bar{Z}_2\bar{Z}_3$ & $\bar{X}_1\bar{X}_2\bar{X}_3$ & $\bar{X}_1\bar{Y}_2\bar{Y}_3$\\
$\bar{Z}_2\bar{Z}_4$ & $\bar{X}_2\bar{X}_4$ & $\bar{Y}_2\bar{Y}_4$\\
$\bar{Z}_3\bar{Z}_4$ & $\bar{X}_1\bar{X}_3\bar{X}_4$ & $\bar{X}_1\bar{Y}_3\bar{Y}_4$\\
\hline
$\bar{Z}_1\bar{Z}_2\bar{Z}_3$ & $\bar{X}_1\bar{X}_2$ & $\bar{Y}_1\bar{Y}_2\bar{Z}_3$\\
$\bar{Z}_1\bar{Z}_2\bar{Z}_4$ & $\bar{X}_2\bar{X}_3\bar{X}_4$ & $\bar{Z}_1\bar{Y}_2\bar{X}_3\bar{Y}_4$\\
$\bar{Z}_1\bar{Z}_3\bar{Z}_4$ & $\bar{X}_1\bar{X}_4$ & $\bar{Y}_1\bar{Z}_3\bar{Y}_4$\\
$\bar{Z}_2\bar{Z}_3\bar{Z}_4$ & $\bar{X}_1$ & $\bar{X}_1\bar{Z}_2\bar{Z}_3\bar{Z}_4$\\
\hline
$\bar{Z}_1\bar{Z}_2\bar{Z}_3\bar{Z}_4$ & $\bar{X}_1\bar{X}_3$ & $\bar{Y}_1\bar{Z}_2\bar{Y}_3\bar{Z}_4$\\
\hline \hline
\end{tabular}
\end{table}

\begin{table}[t]
\centering
\caption{\textbf{\protect\boldmath Ideal logical outcomes in the benchmark of the automorphism and fold-$H$ gates.} The $Z$-basis ($X$-basis) input $\mathbf{s}$ is the logical state with $\bar{Z}_i=(-1)^{s_i}$ ($\bar{X}_i=(-1)^{s_i}$). Each entry gives the readout basis and the ideal outcomes $\mathbf{t}=T_U(\mathbf{s})$, where $(-1)^{t_i}$ is the ideal value of $\bar{Z}_i$ or $\bar{X}_i$ in that basis.}
\label{tab:truth_tables}
\renewcommand{\arraystretch}{1.8}
\begin{tabular}{c|c|c}
\hline \hline
Gate & $Z$-basis input & $X$-basis input\\
\hline
$\Auto(x)$ & $Z$: $(s_1\oplus s_2,\ s_1,\ s_3\oplus s_4,\ s_3)$ & $X$: $(s_2,\ s_1\oplus s_2,\ s_4,\ s_3\oplus s_4)$\\ \hline
$\Auto(x^2)$ & $Z$: $(s_2,\ s_1\oplus s_2,\ s_4,\ s_3\oplus s_4)$ & $X$: $(s_1\oplus s_2,\ s_1,\ s_3\oplus s_4,\ s_3)$\\ \hline
Fold-$H$ & $X$: $(s_4,\ s_2\oplus s_4,\ s_3,\ s_1\oplus s_2)$ & $Z$: $(s_1\oplus s_2\oplus s_4,\ s_1\oplus s_2,\ s_3,\ s_1)$\\ \hline
Reference & $Z$: $(s_1,\ s_2,\ s_3,\ s_4)$ & $X$: $(s_1,\ s_2,\ s_3,\ s_4)$\\
\hline \hline
\end{tabular}
\end{table}

\end{document}


\renewcommand{\tablename}{Tab.}
\renewcommand{\figurename}{Fig.}

\title{Supplementary Information for \texorpdfstring{\\}{} ``Demonstration of low-overhead logical operations on a bivariate bicycle code''}
\maketitle

\tableofcontents

\clearpage

\section{Theoretical details for the \texorpdfstring{$\boldsymbol{[[18,4,4]]}$}{[[18,4,4]]} code}
The realization of large-scale fault-tolerant quantum computing relies on quantum error correction~\cite{Shor1995Scheme,Gottesman1997Stabilizer,Terhal2015Quantum}.
In recent years, quantum low-density parity-check (qLDPC) codes have attracted considerable attention due to their high encoding efficiency~\cite{Gottesman2014Faulttolerant,Breuckmann2021Quantum,Zhou2025Opportunities,Xu2024Constantoverhead,Liang2025Generalized,Liang2025Planar,Liu2026LargeLanguageModel,Choe2026Barbell,Nixon2026Vine,Gu2026Nearestneighbour,Khesin2026Mirror,Lee2026Logical,Zhao2026UltraHighRate,Lu2026Quantum,Bhardwaj2026Highrate,Zheng2026Logical,Maskara2026Efficient}.
In particular, a special family known as bivariate bicycle (BB) codes~\cite{Bravyi2024Highthreshold} has emerged as a compelling candidate for practical implementation, notably underpinning a recently proposed scalable fault-tolerant bicycle architecture~\cite{Yoder2025Tour}.
As a logical quantum memory, an $[[18,4,4]]$ BB code has been demonstrated on the Kunlun superconducting processor using $32$ long-range-coupled transmon qubits~\cite{Wang2025Demonstration}. However, this implementation did not achieve logical gates on BB codes.
On our latest superconducting device featuring $36$ long-range-coupled transmon qubits, we have demonstrated logical gates on logical qubits encoded in the $[[18,4,4]]$ BB code.

In this section, we first describe the construction of the $[[18,4,4]]$ BB code and its syndrome extraction circuit, and then derive its logical Pauli operators.
The decoder, the implementation and benchmarking of the transversal, shift-automorphism, and fold-Hadamard (fold-$H$) logical gates, and the preparation and characterization of the logical GHZ and Bell states are described in the Methods of the main text.

\subsection{Code construction and syndrome extraction}
\label{subsection:Logical quantum memory}

\subsubsection{Bivariate bicycle code construction}
We follow the BB code construction detailed in ref.~\cite{Bravyi2024Highthreshold}.
Let $I_{m}$ be the $m \times m$ identity matrix and $C_{l}$ be the $l \times l$ cyclic shift matrix:
\begin{equation}
C_l=\sum_{i=0}^{l-1}|i\rangle\langle (i+1) \ \bmod \ l| .
\end{equation}
We then define two binary matrices, $x$ and $y$, which serve as generators for the polynomial construction: $x = C_{l} \otimes I_m $ and $y = I_{l} \otimes C_m$. 
A CSS-type BB code is defined by the parity-check matrices $H_X = [A|B]$ and $H_Z=\left[B^\top | A^\top \right]$.
The symbol ``$|$'' indicates horizontal stacking of matrices, corresponding to the partition of the data qubits into the $L$ and $R$ subsets.
The superscript ``$\top$'' denotes matrix transpose.
The matrices $A$ and $B$ are constructed from the polynomials $A(x, y)$ and $B(x, y)$ as follows:
\begin{equation}
\begin{aligned}
    A(x, y) &= A_1+A_2+A_3  \\
    B(x, y) &= B_1+B_2+B_3 \\
    A_1 &= x^{a_1}, A_2 = y^{a_2}, A_3 = y^{a_3} \\
    B_1 &= y^{b_1}, B_2 = x^{b_2}, B_3 = x^{b_3} .   
\end{aligned}
\label{eq:A_B}
\end{equation}
We note that all binary matrix and vector operations are performed modulo two, unless stated otherwise. 

We use the notation $[[n,k,d]]$ for a BB code that encodes $k$ logical qubits into $n$ data qubits with code distance $d$.
From the construction, it is clear that $n=2lm$.
The syndrome extraction also requires $n/2$ additional $X$-check qubits and $n/2$ $Z$-check qubits to measure the $X$- and $Z$-type checks, respectively.
Thus, the full implementation of the BB code uses $2n$ physical qubits.
These physical qubits are partitioned into four $n/2$-qubit registers: $L$, $R$, $X$, $Z$.
We denote the $i$-th qubit of the $X$-type as $q(X;i)$, with similar notations for the other types ($L$, $R$, $Z$), where $i=0,1,\ldots,n/2-1$.

We select the parameters
\begin{equation}
(l,m,a_1,a_2,a_3,b_1,b_2,b_3)=(3,3,1,0,2,1,0,2)
\label{eq:BB_params}
\end{equation}
and thus obtain the check matrices $H_X$ and $H_Z$.
This yields $k=4$ and $d=4$, constructing the $[[18,4,4]]$ BB code demonstrated in our experiment.
Notably, this choice of parameters results in $H_X=H_Z$, making the BB code self-dual.
The corresponding Tanner graph for the BB code is presented in Fig.~1\textbf{a} of the main text.
It is clear that the check operators are not geometrically local: each weight-$6$ check involves six data qubits and at least two long-range couplings.
We note that among the $n=18$ check operators, only $n-k=14$ are independent.
In ref.~\cite{Wang2025Demonstration}, the four check qubits corresponding to the four redundant check operators were removed to reduce experimental complexity.
In this work, we retain all $n=18$ check qubits.
These redundant check qubits can be utilized to assist in performing certain logical gates, as described in the Methods of the main text.

\subsubsection{Syndrome extraction circuit}
\begin{figure}[tbp]
\includegraphics[width=0.94\textwidth]{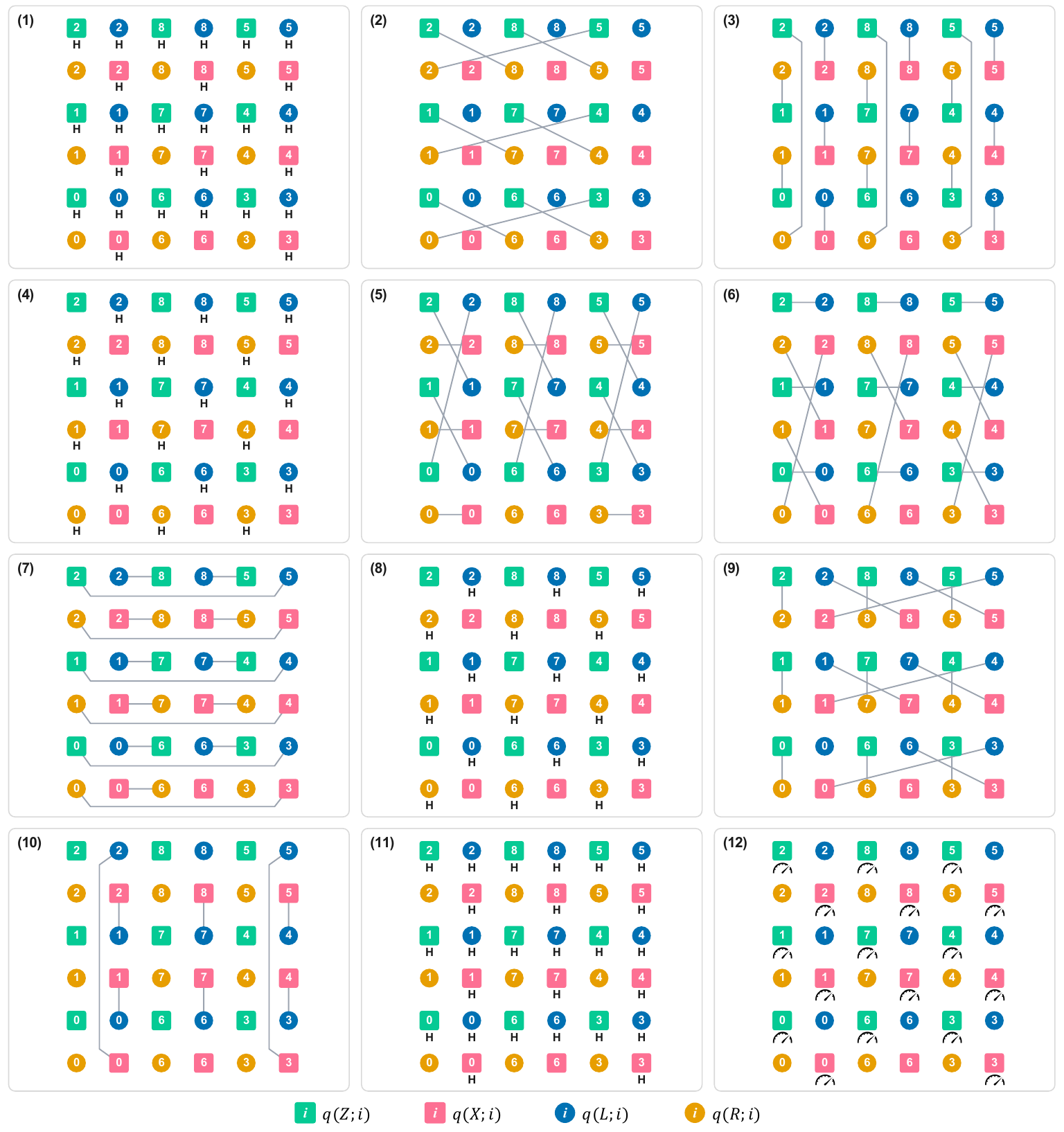}
\caption{\textbf{One full QEC cycle for the $\boldsymbol{[[18,4,4]]}$ BB code.}
Steps (1), (4), (8), and (11) apply single-qubit Hadamard ($H$) gates. Steps (2), (3), (5)--(7), (9), and (10) execute the seven layers of CZ gates listed in Tab.~\ref{tab:order_cz}, where each edge denotes a CZ gate applied to the connected data and check qubits. In the final step (12), the $17$ measured check qubits are read out in the Pauli-$Z$ basis; the check qubit $q(X;6)$ is excluded from syndrome extraction because its coupler to $q(L;8)$ is non-functional (Sec.~\ref{sec:device}).
}
\label{fig:2D_SM_circuit}
\end{figure}

To simultaneously extract all check values for the BB code, we implement an efficient syndrome extraction circuit consisting of seven layers of non-overlapping CZ gates.
The ordering of these seven layers is provided in Tab.~\ref{tab:order_cz}.
We note that the ordering is not unique, and alternative schedules can be employed provided they satisfy the required constraints~\cite{Zhou2025Louvre}.
The circuit for one full quantum error correction (QEC) cycle is shown in Fig.~\ref{fig:2D_SM_circuit}.

\begin{table}[t]
\centering
\setlength{\tabcolsep}{12pt}  
\renewcommand{\arraystretch}{2.8}  
\begin{tabular}{c|c|c|c|c|c|c|c}
\hline \hline
\textbf{Layer} & 1 & 2 & 3 & 4 & 5 & 6 & 7 \\
\hline
$X$-checks  &      & $A_2$ & $B_2$ & $B_1$ & $B_3$ & $A_1$ & $A_3$  \\ \hline
$Z$-checks  & $A^{\top}_1$ & $A^{\top}_3$ & $B^{\top}_1$ & $B^{\top}_2$ & $B^{\top}_3$ & $A^{\top}_2$ &     \\ 
\hline \hline
\end{tabular}
\caption{\textbf{Order of seven layers of CZ gates in one full QEC cycle for the BB code.}
Each check qubit is coupled to six data qubits, with each coupling labeled by $A_i$, $B_i$, $A_i^{\top}$, or $B_i^{\top}$, where $A_i$ and $B_i$ are defined in Eq.~\eqref{eq:A_B} and the monomial labeling of the qubit connectivity is detailed in Sec.~\ref{subsubsec:logical_pauli}.
}
\label{tab:order_cz}
\end{table}

\subsection{Logical Pauli operators}
\label{subsubsec:logical_pauli}
We follow ref.~\cite{Bravyi2024Highthreshold} and introduce the polynomial algebra representation for BB codes.
Recall the matrix definitions $x = C_{l} \otimes I_m $ and $y = I_{l} \otimes C_m$. These matrices commute and satisfy $x^l = y^m = I_{lm}$.
They thus generate a commutative algebra isomorphic to the polynomial ring $\mathcal{R}=\mathbb{F}_2[x, y] /\left(x^l-1, y^m-1\right)$. The matrices $A(x,y)$ and $B(x,y)$ (defined in Eq.~\eqref{eq:A_B}) can be regarded as elements in $\mathcal{R}$.
Since $x^{\top}=x^{-1}=x^{l-1}$ and $y^{\top}=y^{-1}=y^{m-1}$, matrix transposition induces an involution on $\mathcal{R}$ defined on monomials by $(x^i y^j)^{\top}=x^{-i}y^{-j}=x^{(l-i)\bmod l}y^{(m-j)\bmod m}$ and extended linearly to all polynomials in $\mathcal{R}$.
We recall the partition of physical qubits into four $n/2$-qubit registers: $L$, $R$, $X$, and $Z$ (where $n/2=lm$). 
The qubits within each register can be labeled using the monomial basis of $\mathcal{R}$, i.e., $\mathcal{M} = \{x^i y^j \mid i \in \mathbb{Z}_l, j \in \mathbb{Z}_m\}$. 
Here, $\mathbb{Z}_l=\{0,1,\ldots,l-1\}$ and similarly for $\mathbb{Z}_m$.
We establish a one-to-one correspondence between the integer label $(im+j) \in \mathbb{Z}_{lm}$ and the monomial label $x^i y^j \in \mathcal{M}$.

This monomial labeling simplifies the description of the code's connectivity (i.e., the non-zero entries in $H_X$ and $H_Z$) by replacing matrix-vector operations with multiplication within the ring $\mathcal{R}$. It is crucial to note that this is a different calculation. For example, the product of a monomial $B_2$ (a term in $B$) and a monomial $\alpha=x^iy^j$ (a qubit label) is a monomial multiplication (e.g., $B_2\alpha=(x^{b_2})(x^iy^j) = x^{b_2+i} y^j$), distinct from multiplying a vector (represented by $\alpha$) by the matrix $B_2$.
We can now define Pauli operators compactly. Let $P$ and $Q$ be polynomials in $\mathcal{R}$. We define $X(P, Q)$ as a Pauli $X$ operator whose support is on $q(L; \alpha)$ for $\alpha \in P$ and $q(R; \beta)$ for $\beta \in Q$. The notation $Z(P, Q)$ is defined analogously.
This allows for a simple expression of the checks. The $X$-type check associated with check qubit $q(X; \alpha)$ is $X(\alpha A, \alpha B)$, and the $Z$-type check associated with check qubit $q(Z; \alpha)$ is $Z\left(\alpha B^{\top}, \alpha A^{\top}\right)$.
Equivalently, this connectivity means that $q(L;\alpha)$ is coupled to $q(X;A_i^{\top}\alpha)$ and $q(Z;B_i\alpha)$ for $i=1,2,3$, and $q(R;\beta)$ is coupled to $q(X;B_i^{\top}\beta)$ and $q(Z;A_i \beta)$. 

We now define the four logical qubits by specifying their corresponding pairs of logical Pauli operators. We utilize the commutation condition derived in Lemma~2 of the supplemental material in ref.~\cite{Bravyi2024Highthreshold}, which states:
\begin{center}
\textit{$X(P_1, Q_1)$ anticommutes with $Z(P_2, Q_2)$ if and only if $1 \in P_1 P_2^{\top}+Q_1Q_2^{\top}$.} 
\end{center}
We first prove a general proposition: if $PB+QA=0$, the family of Pauli operators defined by $X(\alpha P,\alpha Q)$ and $Z(\beta Q^{\top},\beta P^{\top})$, for all $\alpha,\beta\in\mathcal{M}$, commutes with all stabilizers. Furthermore, any $X(\alpha P,\alpha Q)$ and $Z(\beta Q^{\top},\beta P^{\top})$ in this family commute with each other.
\begin{itemize}
\item \textbf{Proof.}
First, $X(\alpha P,\alpha Q)$ naturally commutes with all $X$-type stabilizers. It also commutes with every $Z$-type stabilizer $Z\left(\eta_1 B^{\top}, \eta_1 A^{\top}\right)$ ($\eta_1\in\mathcal{M}$), since
\begin{equation}
(\alpha P)(\eta_1 B^{\top})^{\top} + (\alpha Q)(\eta_1 A^{\top})^{\top}=\alpha\eta_1^{\top}(PB+QA)=0 ,
\end{equation}
which does not contain $1$.
Analogously, it can be shown that $Z(\beta Q^{\top},\beta P^{\top})$ commutes with all stabilizers.
Finally, $X(\alpha P,\alpha Q)$ commutes with $Z(\beta Q^{\top},\beta P^{\top})$, since
\begin{equation}
(\alpha P)(\beta Q^{\top})^{\top} + (\alpha Q)(\beta P^{\top})^{\top}=\alpha\beta^{\top}(PQ+QP)=0 ,
\end{equation}
which likewise does not contain $1$.
\end{itemize}
Thus, finding a solution $(P,Q)$ to $PB+QA=0$ yields a family of at most $2|\mathcal{M}|=2lm$ Pauli operators commuting with all stabilizers, which may include stabilizers or be linearly dependent.
However, since all operators within the same family commute with one another, we require at least two independent solutions to $PB+QA=0$ to construct anticommuting pairs of logical Pauli operators.

We now apply this formalism to the $[[18,4,4]]$ BB code, where $A=x+1+y^2$ and $B=y+1+x^2$.
We identify two solutions to $PB+QA=0$, denoted by $(f_1,0)$ and $(g_1,h_1)$, each generating a family of operators commuting with all stabilizers, where
\begin{equation}
\begin{aligned}
f_1 &= 1+y^2+xy+xy^2+x^2+x^2y, \\
g_1^{\top} &= 1, \\
h_1^{\top} &= 1+y^2+x+xy+x^2y^2 .
\end{aligned}
\end{equation}
It is straightforward to verify that $1\in f_1h_1 = 1+y^2+xy+xy^2+x^2+x^2y$. Consequently, $X(f_1,0)$ and $Z(h_1^{\top},g_1^{\top})$ anticommute, thereby constituting a valid pair of logical operators for the first logical qubit.
To define a second logical qubit independent of the first, we seek another pair $X(\alpha f_1,0)$ and $Z(\beta h_1^{\top},\beta g_1^{\top})$ satisfying two conditions:
\begin{enumerate}
\item \textbf{Anti-commutation:} The pair must define a valid logical qubit, requiring that $X(\alpha f_1,0)$ anticommute with $Z(\beta h_1^{\top},\beta g_1^{\top})$. This implies $1 \in \alpha\beta^{\top}(f_1h_1)$.
\item \textbf{Independence:} The logical operators of the second logical qubit must commute with those of the first logical qubit. Specifically, $X(\alpha f_1,0)$ must commute with $Z(h_1^{\top},g_1^{\top})$, and $X(f_1,0)$ must commute with $Z(\beta h_1^{\top},\beta g_1^{\top})$. This requires $1\notin\alpha(f_1h_1)$ and $1\notin\beta^{\top}(f_1h_1)$.
\end{enumerate}
We choose $\alpha=y^2$ and $\beta=y$ which satisfy the above conditions. This defines the first two logical qubits with the following pairs of logical operators:
\begin{equation}
\begin{aligned}
\bar{X}_1 &:= X(f_1,0),    & \bar{Z}_1 &:= Z(h_1^{\top},g_1^{\top}); \\
\bar{X}_2 &:= X(y^2f_1,0), & \bar{Z}_2 &:= Z(yh_1^{\top}, yg_1^{\top}).
\label{eq:unprimed}
\end{aligned}
\end{equation}

With these two pairs of logical operators, we construct the remaining two logical qubits with a symmetrical structure. Specifically, we define:
\begin{equation}
\begin{aligned}
\bar{X}_3&:=X(g_1,h_1), &\bar{Z}_3&:=Z(0,f_1^{\top}); \\
\bar{X}_4&:=X(y^2g_1,y^2h_1), & \bar{Z}_4&:=Z(0, yf_1^{\top}).
\label{eq:primed}
\end{aligned}
\end{equation}
It can be verified that $(\bar{X}_3,\bar{Z}_3)$ and $(\bar{X}_4,\bar{Z}_4)$ satisfy the required anticommutation and mutual commutation relations to form two independent logical qubits. Moreover, because $\bar{X}_1, \bar{X}_2, \bar{Z}_3, \bar{Z}_4$ all belong to the family generated by $(f_1,0)$ and $\bar{Z}_1, \bar{Z}_2, \bar{X}_3, \bar{X}_4$ all belong to the family generated by $(g_1,h_1)$, the general proposition above guarantees that $(\bar{X}_3,\bar{Z}_3)$ and $(\bar{X}_4,\bar{Z}_4)$ also commute with $(\bar{X}_1,\bar{Z}_1)$ and $(\bar{X}_2,\bar{Z}_2)$.
We have thus defined all four encoded logical qubits for the $[[18,4,4]]$ BB code.
Following ref.~\cite{Bravyi2024Highthreshold}, we call the logical qubits defined in Eq.~\eqref{eq:unprimed} the ``unprimed'' logical blocks and those in Eq.~\eqref{eq:primed} the ``primed'' logical blocks.
We transform the monomial label to the integer label and rewrite the four pairs of logical operators:
\begin{equation}
\begin{aligned}
\bar{X}_1&:=X(q(L;[0,2,4,5,6,7])), & \bar{Z}_1&:=Z(q(L;[0,2,3,4,8]),q(R;0)) \\
\bar{X}_2&:=X(q(L;[1,2,3,4,6,8])), & \bar{Z}_2&:=Z(q(L;[0,1,4,5,6]),q(R;1)) \\
\bar{X}_3&:=X(q(L;0),q(R;[0,1,4,6,8])), & \bar{Z}_3&:=Z(q(R;[0,1,3,5,7,8])) \\
\bar{X}_4&:=X(q(L;2),q(R;[0,2,3,7,8])), & \bar{Z}_4&:=Z(q(R;[1,2,3,4,6,8])) .
\end{aligned}
\label{eq:logical_support}
\end{equation}

\clearpage

\section{Experimental information}
\subsection{Device information}
\label{sec:device}

The experiments are performed on a superconducting processor with $144$ transmon elements, in which $36$ frequency-tunable transmon qubits are connected by $108$ transmon-based tunable couplers of lengths between $1.2$ and $6.5$~mm (Extended Data Fig.~1 of the main text).
Each qubit has a readout resonator and a dedicated control line, with the $36$ resonators distributed over six readout lines.
Flip-chip bonding with indium bumps provides the inter-chip crossovers needed to realize the toric connectivity of Fig.~1\textbf{a} of the main text in a planar layout.

The $36$ qubits are partitioned into $18$ data qubits ($L$- and $R$-type) and $18$ check qubits ($X$- and $Z$-type), with each check qubit coupled to six data qubits.
Owing to a non-functional coupler between $q(X;6)$ and $q(L;8)$, the corresponding $X$-type check is excluded from syndrome extraction. Nevertheless, $q(X;6)$ still serves as a routing qubit for the shift-automorphism gates.
Without an intervening check-qubit reset, each stabilizer value is inferred from the parity of two consecutive readouts.
To suppress the effect of leakage errors, we perform three-state readout and discard any shot in which any qubit is assigned to $\lvert 2\rangle$ (see Sec.~\ref{sec:rejection} for the retained fractions).

\subsection{Initial state preparation}
\label{subsec:init_state}
We prepare all $16$ logical $Z$-basis and $16$ logical $X$-basis product states by initializing the $18$ data qubits in the corresponding physical basis, followed by one QEC cycle to project the state onto the code space. 
In the $Z$ basis, initializing all data qubits in $\lvert 0\rangle$ corresponds to preparing $\lvert 0000\rangle_{\rm L}$. To set the $i$-th logical qubit to $\lvert 1\rangle_{\rm L}$, we apply the logical operator $\bar{X}_i$ in Eq.~\eqref{eq:logical_support}, initializing the data qubits in its support to $\lvert 1\rangle$ (for example, $q(L;[0,2,4,5,6,7])$ for $\bar{X}_1$).
More generally, preparing a target logical bitstring $\mathbf{s}=s_1s_2s_3s_4$ applies $\prod_{i:\,s_i=1}\bar{X}_i$, so each data qubit is initialized in $\lvert 1\rangle$ if it lies in an odd number of those supports and in $\lvert 0\rangle$ otherwise.
Logical $X$-basis states are prepared analogously by replacing $\lvert 0\rangle$, $\lvert 1\rangle$, and $\bar{X}_i$ with $\lvert +\rangle$, $\lvert -\rangle$, and $\bar{Z}_i$.
The data qubits initialized in $\lvert 1\rangle$ or $\lvert -\rangle$ for each of the $32$ inputs are listed in Tab.~\ref{tab:input_states}.

In the first QEC cycle of a $Z$-basis preparation, because every applied logical operator $\bar{X}_i$ commutes with all checks, the $Z$-type checks deterministically yield $+1$, whereas measuring the $X$-type checks projects the state onto the code space up to a Pauli operator determined by their random outcomes (with the roles of the $X$- and $Z$-type checks interchanged for $X$-basis states). 

\begin{table}[t]
\centering
\renewcommand{\arraystretch}{1.5}
\begin{tabular}{c|c|c}
\hline \hline
$s_1s_2s_3s_4$ & $Z$-basis input: data qubits in $\lvert 1\rangle$ & $X$-basis input: data qubits in $\lvert -\rangle$\\
\hline
$0000$ & --- & ---\\
$0001$ & $q(L;2)$, $q(R;[0,2,3,7,8])$ & $q(R;[1,2,3,4,6,8])$\\
$0010$ & $q(L;0)$, $q(R;[0,1,4,6,8])$ & $q(R;[0,1,3,5,7,8])$\\
$0011$ & $q(L;[0,2])$, $q(R;[1,2,3,4,6,7])$ & $q(R;[0,2,4,5,6,7])$\\
\hline
$0100$ & $q(L;[1,2,3,4,6,8])$ & $q(L;[0,1,4,5,6])$, $q(R;1)$\\
$0101$ & $q(L;[1,3,4,6,8])$, $q(R;[0,2,3,7,8])$ & $q(L;[0,1,4,5,6])$, $q(R;[2,3,4,6,8])$\\
$0110$ & $q(L;[0,1,2,3,4,6,8])$, $q(R;[0,1,4,6,8])$ & $q(L;[0,1,4,5,6])$, $q(R;[0,3,5,7,8])$\\
$0111$ & $q(L;[0,1,3,4,6,8])$, $q(R;[1,2,3,4,6,7])$ & $q(L;[0,1,4,5,6])$, $q(R;[0,1,2,4,5,6,7])$\\
\hline
$1000$ & $q(L;[0,2,4,5,6,7])$ & $q(L;[0,2,3,4,8])$, $q(R;0)$\\
$1001$ & $q(L;[0,4,5,6,7])$, $q(R;[0,2,3,7,8])$ & $q(L;[0,2,3,4,8])$, $q(R;[0,1,2,3,4,6,8])$\\
$1010$ & $q(L;[2,4,5,6,7])$, $q(R;[0,1,4,6,8])$ & $q(L;[0,2,3,4,8])$, $q(R;[1,3,5,7,8])$\\
$1011$ & $q(L;[4,5,6,7])$, $q(R;[1,2,3,4,6,7])$ & $q(L;[0,2,3,4,8])$, $q(R;[2,4,5,6,7])$\\
\hline
$1100$ & $q(L;[0,1,3,5,7,8])$ & $q(L;[1,2,3,5,6,8])$, $q(R;[0,1])$\\
$1101$ & $q(L;[0,1,2,3,5,7,8])$, $q(R;[0,2,3,7,8])$ & $q(L;[1,2,3,5,6,8])$, $q(R;[0,2,3,4,6,8])$\\
$1110$ & $q(L;[1,3,5,7,8])$, $q(R;[0,1,4,6,8])$ & $q(L;[1,2,3,5,6,8])$, $q(R;[3,5,7,8])$\\
$1111$ & $q(L;[1,2,3,5,7,8])$, $q(R;[1,2,3,4,6,7])$ & $q(L;[1,2,3,5,6,8])$, $q(R;[1,2,4,5,6,7])$\\
\hline \hline
\end{tabular}
\caption{\textbf{Data-qubit product-state preparation for the logical $\boldsymbol{Z}$- and $\boldsymbol{X}$-basis inputs.} For the $Z$-basis input $\mathbf{s}=s_1s_2s_3s_4$, with $\bar{Z}_i=(-1)^{s_i}$, the listed data qubits are initialized in $\lvert 1\rangle$ and all others in $\lvert 0\rangle$; for the $X$-basis input $\mathbf{s}$, with $\bar{X}_i=(-1)^{s_i}$, the listed data qubits are initialized in $\lvert -\rangle$ and all others in $\lvert +\rangle$.
Each set is the modulo-$2$ sum of the supports of the logical operators $\bar{X}_i$ (for the $Z$ basis) or $\bar{Z}_i$ (for the $X$ basis) in Eq.~\eqref{eq:logical_support} with $s_i=1$.}
\label{tab:input_states}
\end{table}

\begin{figure}[t]
\centering
\includegraphics[width=0.98\textwidth]{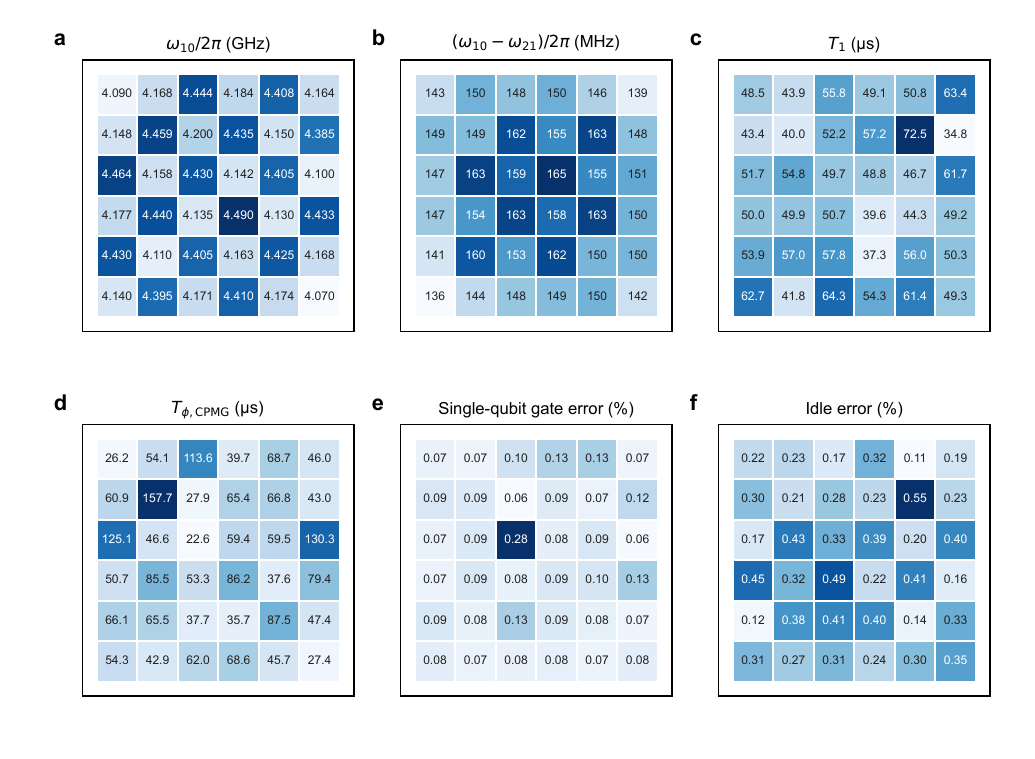}
\caption{\textbf{Heatmaps of single-qubit parameters and gate errors.}
Each panel is arranged on a $6\times 6$ grid whose entries correspond one-to-one to the qubit positions in Fig.~1\textbf{a} of the main text.
\textbf{a}, Qubit idle frequency $\omega_{10}/2\pi$.
\textbf{b}, Qubit anharmonicity magnitude $(\omega_{10}-\omega_{21})/2\pi$ at the idle frequency.
\textbf{c}, Qubit energy relaxation time $T_1$ at the idle frequency (mean $51.5$~$\mu$s).
\textbf{d}, Qubit pure dephasing time $T_{\phi,\mathrm{CPMG}}$ (mean $62.4$~$\mu$s), extracted from $T_1$ and the Carr--Purcell--Meiboom--Gill (CPMG) decay time $T_{2,\mathrm{CPMG}}$ via $1/T_{\phi,\mathrm{CPMG}} = 1/T_{2,\mathrm{CPMG}} - 1/(2T_1)$.
\textbf{e}, Pauli error of simultaneous single-qubit gates (mean $0.092\%$).
\textbf{f}, Idle error of each qubit (mean $0.29\%$), averaged over the CZ layers in which the qubit does not participate in interactions during a QEC cycle.}
\label{fig:calibration_qubit}
\end{figure}

\subsection{Quantum operations}
\subsubsection{Single- and two-qubit gates}
\label{sec:gates}

Arbitrary single-qubit gates are implemented as $30$-ns microwave XY rotations resonant with the $\lvert 0\rangle\leftrightarrow\lvert 1\rangle$ transition, combined with virtual-$Z$ gates. 
The idle frequency of each qubit is chosen based on its measured $T_1$ spectrum and its residual coupling to neighboring qubits.
Although operating near a flux sweet spot reduces first-order sensitivity to flux noise, we prioritize sufficient detuning between neighboring qubits to suppress coupler-mediated residual interactions.
The resulting single-qubit frequencies and coherence parameters are shown in Fig.~\ref{fig:calibration_qubit}\textbf{a}--\textbf{d}.
When single-qubit gates are applied in parallel, microwave crosstalk is suppressed by an active compensation scheme. 
The parallel single-qubit gates are characterized by driving all $36$ qubits simultaneously in cross-entropy benchmarking (XEB, Fig.~\ref{fig:calibration_qubit}\textbf{e}), giving a mean Pauli error of $0.092\%$ ($99.94\%$ average gate fidelity).
The Pauli errors of qubits during CZ layers in which they idle are measured alongside those of the active CZ gates (Fig.~\ref{fig:calibration_qubit}\textbf{f}), yielding a mean of $0.29\%$, which serves as the idle error in the noise model.

Two-qubit gates are implemented as CZ gates mediated by tunable couplers.
For each qubit pair, the $\lvert 11\rangle$ and $\lvert 20\rangle$ states are brought near resonance at the interaction frequency through flux tuning.
The effective interaction is switched on by a shaped coupler flux pulse that lasts $72$~ns, including its rising and falling edges.
With $4$-ns padding on each side, one CZ layer occupies exactly $80$~ns.
The gate duration depends on the effective qubit--qubit coupling strength, which is mediated by the qubit--coupler coupling $g_{qc}/2\pi\approx80$~MHz.

\begin{figure}[t]
\centering
\includegraphics[width=0.98\textwidth]{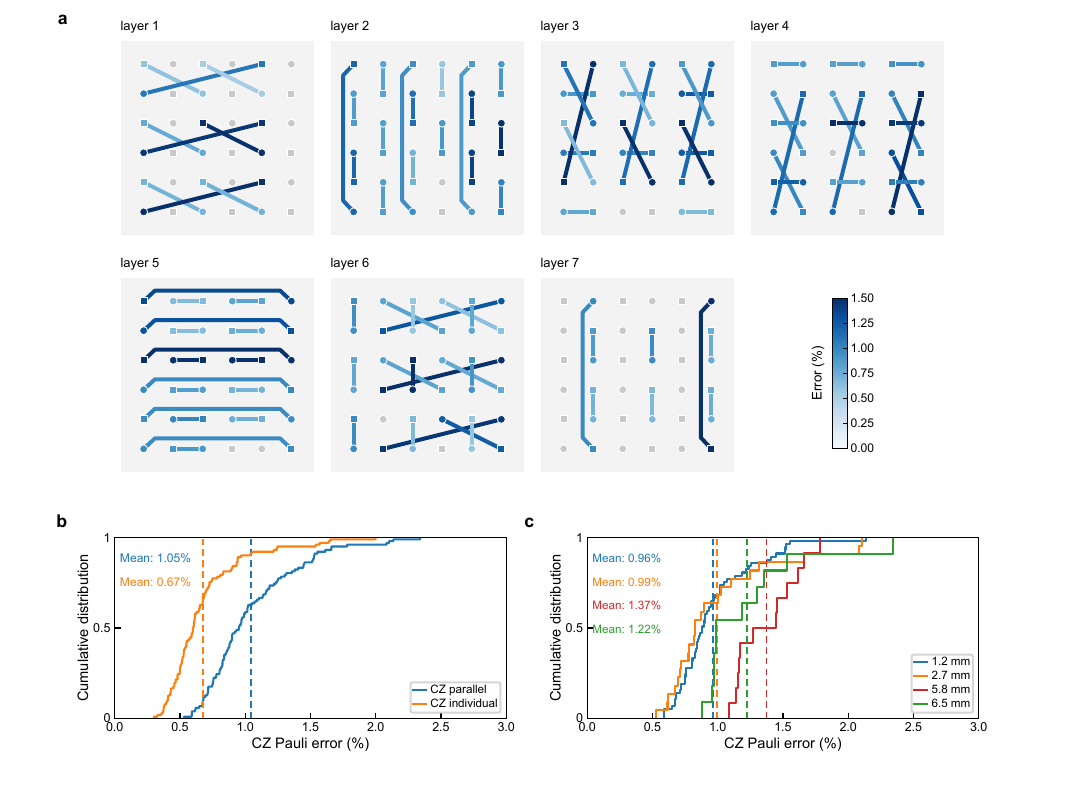}
\caption{\textbf{Parallel CZ gate errors for the seven layers of the QEC cycle.}
\textbf{a}, Each panel shows the physical layout of the active CZ gates in a given layer of the cycle.
Squares are $X$- and $Z$-type check qubits, circles are data qubits, and every active CZ gate is colored by its Pauli error, measured with simultaneous cross-entropy benchmarking (color scale $0\%$--$1.5\%$, saturated above $1.5\%$).
Qubits that idle in the layer are drawn in gray.
Long-range couplers are drawn with a lateral offset to avoid overlapping the short-range couplers.
\textbf{b}, Cumulative distributions of the CZ Pauli errors, measured with all CZ gates of a given layer operated in parallel (CZ parallel, mean $1.05\%$) and with each CZ gate operated individually (CZ individual, mean $0.67\%$).
Dashed lines mark the mean values.
Both distributions include the same $102$ couplers, omitting the six couplers connected to the check qubit $q(X;6)$, which is excluded from syndrome extraction.
\textbf{c}, Parallel CZ errors from panel~\textbf{b} grouped by coupler length ($1.2$, $2.7$, $5.8$, and $6.5$~mm, comprising $57$, $22$, $12$, and $11$ couplers, respectively).
Dashed lines mark the mean values of each group.}
\label{fig:cz}
\end{figure}

Since the seven CZ layers involve different subsets of qubits, each layer is calibrated separately.
For each layer, we sweep the interaction frequencies of the active CZ gates to map their CZ Pauli error spectra, and then select operating frequencies that minimize the CZ error subject to the residual coupling constraints on the spectator qubits.
The frequencies of these spectator qubits during the layer are optimized together with the interaction frequencies of the active CZ gates, and the single-qubit phases that the spectator qubits acquire are compensated with virtual-$Z$ gates.
Each layer is then characterized by simultaneous XEB (Fig.~\ref{fig:cz}\textbf{a}).

Averaged over all $102$ active CZ gates across the seven layers, the parallel CZ gates achieve a mean Pauli error of $1.05\%$ ($99.16\%$ average gate fidelity), compared with $0.67\%$ for individual CZ gates (Fig.~\ref{fig:cz}\textbf{b}).
With the same pulse shape and duration used in both cases, the higher Pauli error rate under parallel operation is consistent with residual crosstalk between simultaneously executed CZ gates.
Grouped by coupler length (Fig.~\ref{fig:cz}\textbf{c}), the parallel errors are $0.96\%$ ($1.2$~mm), $0.99\%$ ($2.7$~mm), $1.37\%$ ($5.8$~mm), and $1.22\%$ ($6.5$~mm).
The two shorter coupler groups ($1.2$ and $2.7$~mm) exhibit comparable error rates, whereas the longer couplers ($5.8$ and $6.5$~mm) show higher errors, with the highest mean error observed at $5.8$~mm. 

\begin{figure}[tbp]
\centering
\includegraphics[width=0.98\textwidth]{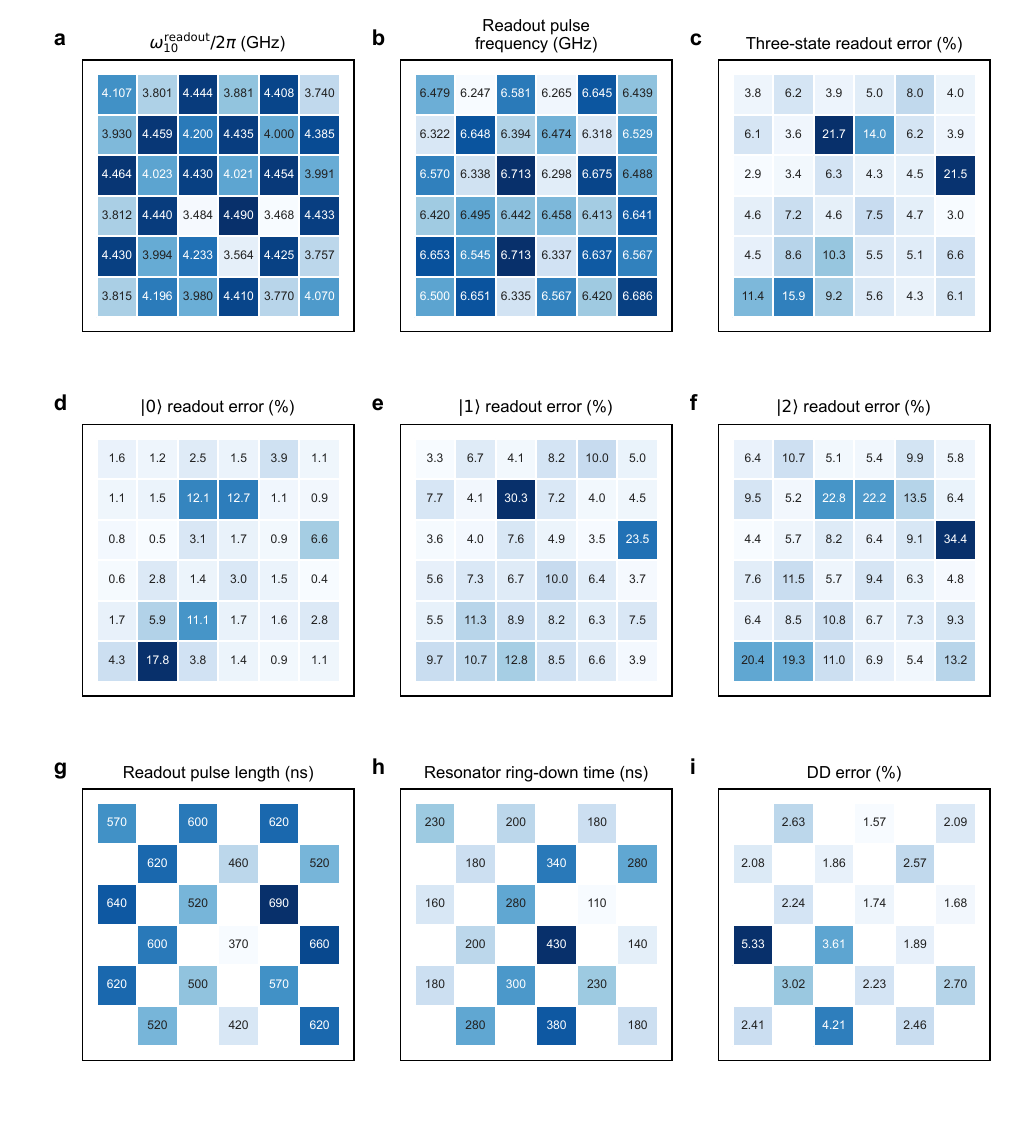}
\caption{\textbf{Heatmaps of readout and dynamical decoupling performance.}
Each panel is arranged on a $6\times 6$ grid whose entries correspond one-to-one to the qubit positions in Fig.~1\textbf{a} of the main text.
\textbf{a}, Qubit frequency during readout, $\omega_{10}^{\rm{readout}}/2\pi$ (in the absence of readout drive).
\textbf{b}, Readout pulse frequency.
\textbf{c}, Three-state readout error, defined as $1-\frac{1}{3}(\mathrm{MF}_0+\mathrm{MF}_1+\mathrm{MF}_2)$, with a mean of $7.06\%$ across all $36$ qubits [$7.10\%$ excluding $q(X;6)$].
Here, $\mathrm{MF}_i$ denotes the fraction of shots prepared in $\lvert i\rangle$ that are correctly classified during simultaneous readout, with all qubits independently initialized in states uniformly sampled from $\{\lvert 0\rangle,\lvert 1\rangle,\lvert 2\rangle\}$.
\textbf{d}--\textbf{f}, Readout errors $1-\mathrm{MF}_0$, $1-\mathrm{MF}_1$, and $1-\mathrm{MF}_2$ for the $\lvert 0\rangle$, $\lvert 1\rangle$, and $\lvert 2\rangle$ states, respectively.
\textbf{g},\textbf{h}, Readout pulse length (\textbf{g}) and resonator ring-down time after the readout pulse (\textbf{h}) for all $18$ check qubits.
The coupler between $q(X;6)$ and $q(L;8)$ is non-functional, so $q(X;6)$ is not read out during QEC cycles and only $17$ check qubits enter the syndrome and leakage statistics.
\textbf{i}, Pauli error of the dynamical decoupling sequences applied to the $18$ data qubits during check-qubit readout.}
\label{fig:calibration_readout}
\end{figure}

\subsubsection{Readout}
\label{sec:readout}

Within the fixed $800$-ns readout layer of each QEC cycle, the available time must accommodate both the measurement pulse and the subsequent resonator ring-down.
Since frequency-multiplexed readout resonators exhibit different decay rates, a uniform measurement-pulse duration imposes a trade-off between sufficient signal integration and complete photon depletion. Shorter pulses limit the available integration time, whereas longer pulses leave insufficient time for photon depletion in slowly decaying resonators, potentially causing qubit dephasing during subsequent operations.

We therefore determine, for each check qubit, the shortest resonator ring-down time $\tau_i^{\min}$ at which the residual readout photons no longer perturb the following operations.
To this end, we apply a readout pulse, wait for a variable delay, and then execute one QEC cycle. We take $\tau_i^{\min}$ as the shortest delay at which the detection-event probability of that cycle is statistically consistent with the baseline measured without a preceding readout (the resulting values are shown in Fig.~\ref{fig:calibration_readout}\textbf{h}).
Each check qubit is then assigned the readout pulse length compatible with its ring-down time, $t_i=800\,\text{ns}-\tau_i^{\min}$ (Fig.~\ref{fig:calibration_readout}\textbf{g}). Across the $17$ measured check qubits (excluding $q(X;6)$, which is not read out during QEC cycles), $t_i$ ranges from $370$ to $690$~ns and $\tau_i^{\min}$ from $110$ to $430$~ns.
Tailoring $t_i$ to each qubit requires no hardware modification because
the readout pulses are synthesized independently for each resonator, and all check qubits still complete their readout within a common $800$-ns layer.

Readout power is optimized separately.
While higher readout power improves the signal-to-noise ratio, it can increase measurement-induced transitions to the $\lvert 2\rangle$ state.
We therefore apply a train of readout pulses to each qubit, monitor the $\lvert 2\rangle$ population as a function of pulse number, and estimate the per-pulse excitation rate.
Since the optimal power depends on the specific parameters of each qubit--resonator pair (e.g., the resonator linewidth $\kappa$ and the dispersive shift $\chi$), we calibrate it individually for each qubit to minimize the excitation rate while maintaining a sufficient signal-to-noise ratio for the chosen integration time.

The qubit frequencies for simultaneous readout and the corresponding readout pulse frequencies are shown in Fig.~\ref{fig:calibration_readout}\textbf{a} and \textbf{b}, respectively.
For each qubit being measured, we shift its frequency from the idle point to the readout point, which is chosen to optimize the dispersive readout contrast while suppressing both the coupler-mediated residual interaction with neighboring qubits and the stray crosstalk arising from their physical layout.
To maximize the signal-to-noise ratio within the integration window of each qubit, the demodulated readout trace is weighted by an individually calibrated matched filter rather than a uniform boxcar window, suppressing noise from the ring-up and ring-down tails.
The filtered quadratures are then classified with a three-state discriminator, giving the three-state readout errors shown in Fig.~\ref{fig:calibration_readout}\textbf{c} (mean $7.06\%$ across all $36$ qubits, or $7.10\%$ excluding $q(X;6)$).
The corresponding assignment errors for $\lvert 0\rangle$, $\lvert 1\rangle$, and $\lvert 2\rangle$ are shown in Fig.~\ref{fig:calibration_readout}\textbf{d}, \textbf{e}, and \textbf{f}, respectively.
In the experiment, we discard shots in which any qubit is assigned to $\lvert 2\rangle$ (Sec.~\ref{sec:rejection}).
Accordingly, our Pauli noise model approximates the readout of the retained shots as two-state readout within the computational subspace.
Assuming that roughly half of the assignment errors for $\lvert 0\rangle$ and $\lvert 1\rangle$ are misclassifications into $\lvert 2\rangle$, we estimate the effective readout error of each qubit as $(e_0+e_1)/4$, where $e_0$ and $e_1$ denote the $\lvert 0\rangle$ and $\lvert 1\rangle$ assignment errors (Fig.~\ref{fig:calibration_readout}\textbf{d},\textbf{e}). Averaging over the $17$ measured check qubits and the $18$ data qubits yields $p_{\rm M}=2.53\%$ and $p_{\rm F}=3.04\%$, respectively (Methods of the main text).

\subsubsection{Dynamical decoupling}
\label{sec:dd}

During the $800$-ns check-qubit readout window, a Carr--Purcell dynamical decoupling (DD) sequence consisting of equally spaced $\pi$ pulses is applied to each idle data qubit to suppress low-frequency noise.
Residual interactions with the check qubits and readout-pulse crosstalk can induce additional frequency shifts and dephasing.
We therefore calibrate the DD sequences \emph{in situ} under check-qubit readout conditions.

The optimal DD pulses differ slightly from the standard $\pi$ pulses used elsewhere in the circuit. We adjust both the pulse amplitude and the drive frequency under readout conditions. The DD pulse amplitude is calibrated by preparing the data qubit in $\lvert 0\rangle$, sweeping the amplitude around the standard $\pi$-pulse value, and selecting the local maximum of the $\lvert 0\rangle$ return probability after the $N_{\mathrm{DD}}$-pulse DD sequence.
To calibrate the DD drive frequency and the residual $Z$ phase accumulated over the DD block, we prepare a superposition state with an initial $\pi/2$ pulse before the block and sweep the phase of a final $\pi/2$ analysis pulse.
We compensate for the resulting residual $Z$ phase with virtual-$Z$ gates. 

To quantify the residual DD error under operational conditions, we perform interleaved XEB with the DD block inserted between random single-qubit gates while simultaneously applying the check-qubit readout pulses (Fig.~\ref{fig:calibration_readout}\textbf{i}).
For each data qubit, we sweep the number of $\pi$ pulses ($N_{\mathrm{DD}}\in\{2,4,\ldots,14\}$, so that an ideal sequence of same-axis $\pi$ pulses reduces to the identity up to a global phase) and adopt the configuration that minimizes the interleaved XEB error.
Since the readout-induced dephasing depends on the state of the coupled check qubits, the XEB error is averaged over several randomly initialized check-qubit states.
From the XEB decay, we obtain a mean Pauli error of $2.57\%$ over the $18$ data qubits for the optimized DD block (range $1.57\%$--$5.33\%$; Fig.~\ref{fig:calibration_readout}\textbf{i}), which serves as the DD error in the noise model.

\FloatBarrier
\subsection{Leakage rejection}
\label{sec:rejection}

Leakage out of the computational subspace produces long-lived errors that can persist across QEC cycles and are not captured by the decoder's Pauli error model.
To suppress the effect of leakage errors, we perform three-state readout, which distinguishes $\lvert 0\rangle$, $\lvert 1\rangle$ and $\lvert 2\rangle$, and discard every shot in which any of the $17$ measured check qubits is assigned to $\lvert 2\rangle$ in any cycle, or any of the $18$ data qubits is assigned to $\lvert 2\rangle$ in the final readout.
Check-qubit leakage is therefore monitored in every cycle, while data-qubit leakage can only be detected if it persists until the final readout.

For the $Z$-reference experiment starting from $\lvert 0000\rangle_{\rm L}$ (Fig.~3 of the main text), the retained fraction of experimental shots decreases from $29.5\%$ after one QEC cycle to $0.38\%$ after six cycles, with a similar decrease from $28.0\%$ to $0.32\%$ for the $X$-reference (Tab.~\ref{tab:retained}).
This decline reflects the accumulation of $\lvert 2\rangle$ assignments across qubits and cycles.
In the $Z$-reference ($X$-reference) experiments, the per-qubit $\lvert 2\rangle$ assignment fraction averaged across the $17$ measured check qubits grows from $3.5\%$ ($3.9\%$) in the one-cycle circuit to $11.1\%$ ($11.2\%$) in the final cycle of the six-cycle circuit, whereas the corresponding average across the $18$ data qubits (measured at the end of the respective circuits) grows from $3.3\%$ ($3.2\%$) to $6.8\%$ ($6.5\%$).
We note that the nonzero $\lvert 2\rangle$ fraction observed after one cycle is consistent with the false-$\lvert 2\rangle$ assignment expected from the three-state readout errors (Fig.~\ref{fig:calibration_readout}\textbf{d},\textbf{e}), indicating that it largely reflects readout misassignment rather than genuine leakage alone.
Assuming that this misassignment baseline remains approximately constant across cycles, the subsequent per-cycle increase in the $\lvert 2\rangle$ fraction provides an estimate of the net physical leakage rate.
Notably, check qubits exhibit a higher net leakage rate than data qubits ($\approx 1.5\%$ versus $\approx 0.7\%$ per cycle, calculated from the increase over the five additional cycles).
One possible contributing factor is that, for most CZ pairs, the check qubit operates at a higher frequency than its data-qubit partner, making it more susceptible to leakage into $\lvert 2\rangle$ via the $\lvert 11\rangle\leftrightarrow\lvert 20\rangle$ interaction. Moreover, repeated mid-circuit readout of each check qubit can induce additional transitions to $\lvert 2\rangle$.

All reported experimental logical fidelities are conditioned on leakage rejection, with the corresponding retained fractions summarized in Tabs.~\ref{tab:retained} and~\ref{tab:retained_note2}.

\begin{table}[t]
\centering
\renewcommand{\arraystretch}{1.35}
\setlength{\tabcolsep}{4pt}
\small
\begin{tabular}{c|cc|ccc|c}
\hline \hline
Number of & \multicolumn{2}{c|}{Logical memory} & \multicolumn{3}{c|}{Reference experiment} & IRB \\
QEC cycles & $Z$ & $X$ & $Z$ & $X$ & M & $Z$ \\
\hline
1 & $29.5\%$ & $29.1\%$ & $29.5\%$ & $28.0\%$ & ---      & ---      \\
2 & $11.0\%$ & $11.2\%$ & $12.8\%$ & $11.8\%$ & $12.6\%$ & $12.7\%$ \\
3 & $4.67\%$ & $4.83\%$ & $5.35\%$ & $4.82\%$ & $5.11\%$ & $5.08\%$ \\
4 & $1.94\%$ & $1.86\%$ & $2.12\%$ & $1.98\%$ & $2.15\%$ & $2.10\%$ \\
5 & $0.83\%$ & $0.83\%$ & $0.92\%$ & $0.90\%$ & $0.84\%$ & $0.81\%$ \\
6 & $0.32\%$ & $0.32\%$ & $0.38\%$ & $0.32\%$ & $0.32\%$ & $0.33\%$ \\
\hline \hline
\end{tabular}
\caption{\textbf{Retained data fraction after leakage rejection for multi-cycle experiments versus the number of executed QEC cycles.} 
``Logical memory'' is the memory experiment in Fig.~2 of the main text.
``Reference experiment'' denotes the three reference experiments in Fig.~3 of the main text.
The results for $Z$- and $X$-bases are listed separately.
``IRB'' denotes the interleaved randomized benchmarking experiment in Fig.~3 of the main text, and the retained fraction is averaged over the $20$ random sequences.}
\label{tab:retained}
\end{table}

\begin{table}[!htbp]
\centering
\renewcommand{\arraystretch}{1.35}
\setlength{\tabcolsep}{5pt}
\begin{tabular}{l|c|c}
\hline \hline
Experiment & State preparations & Retained fraction \\
\hline
$\Auto(x)$       & $32$ & $20.6\%$ ($19.5\%$--$22.4\%$) \\
$\Auto(x^2)$     & $32$ & $20.9\%$ ($19.9\%$--$22.4\%$) \\
Fold-$H$         & $32$ & $21.2\%$ ($20.5\%$--$22.3\%$) \\
Reference        & $32$ & $21.5\%$ ($20.7\%$--$22.7\%$) \\
\hline
GHZ, $Z$       & $1$  & $31.4\%$ \\
GHZ, $X$       & $1$  & $31.5\%$ \\
Bell, $Z$      & $1$  & $30.0\%$ \\
Bell, $X$      & $1$  & $30.0\%$ \\
\hline \hline
\end{tabular}
\caption{\textbf{Retained data fraction after leakage rejection for single-cycle experiments.}
The upper rows correspond to the automorphism and fold-$H$ gate benchmarks and their reference experiment (Fig.~4 of the main text).
Each of these experiments is benchmarked using all $16$ logical $Z$-basis and $16$ logical $X$-basis input states, giving $32$ state preparations per experiment.
The quoted value is the mean retention over all $32$ preparations, with the range given in parentheses.
The lower rows correspond to the logical GHZ and Bell state preparations (Fig.~5 of the main text), measured in the $Z$ and $X$ bases.}
\label{tab:retained_note2}
\end{table}

\clearpage
\bibliography{qldpc}